\documentclass[11pt]{article}
\pdfoutput=1

\usepackage[preprint]{acl}

\usepackage{times}
\usepackage{latexsym}

\usepackage{booktabs}
\usepackage{tabularx}
\usepackage{placeins}
\usepackage{xspace}

\usepackage[breakable,skins]{tcolorbox}
\tcbuselibrary{breakable,skins}
\usepackage{fvextra}

\newtcolorbox{promptbox}[1][]{%
  breakable,
  enhanced,
  width=\linewidth,
  colback=gray!6,
  colframe=gray!35,
  boxrule=0.4pt,
  arc=2pt,
  left=5pt, right=5pt, top=4pt, bottom=4pt,
  fonttitle=\bfseries\footnotesize,
  title={#1},
  before upper={%
    \footnotesize
    \RecustomVerbatimEnvironment{verbatim}{Verbatim}{%
      breaklines=true,
      breakanywhere=true,
      breakautoindent=true,
      breakindent=0pt,
      breaksymbolleft={},
      breaksymbolright={}
    }%
  },
}

\usepackage{enumitem}

\usepackage[T1]{fontenc}

\usepackage[utf8]{inputenc}

\usepackage{microtype}

\usepackage{inconsolata}

\usepackage{graphicx}
\usepackage{tikz}            
\usetikzlibrary{positioning,calc,arrows.meta}

\usepackage{colortbl}   
\usepackage{fontawesome5}    

\makeatletter
\renewenvironment{abstract}%
  {\begin{center}\large\textbf{\abstractname}\end{center}%
    \begin{list}{}%
      {\setlength{\rightmargin}{0.6cm}%
       \setlength{\leftmargin}{0.6cm}%
       \setlength{\topsep}{4pt}%
       \setlength{\partopsep}{0pt}%
       \setlength{\parsep}{0pt}}%
      \item[]\ignorespaces%
      \@setsize\normalsize{12pt}\xpt\@xpt
  }%
  {\unskip\end{list}}
\makeatother

\newcommand{\DATANAME}{CROPS\xspace}

\newcommand{\WEBPAGE}{https://vectorial-ai.github.io/cross-platform-population-simulation/}
\newcommand{\CODEURL}{https://github.com/Vectorial-AI/cross-platform-population-simulation}
\newcommand{\DATAURL}{https://www.runvectorial.com/research-data}

\definecolor{cropsink}{HTML}{003262}   
\definecolor{cropsrule}{HTML}{B9C6D4}
\definecolor{cropswash}{HTML}{F4F7FA}

\newtcbox{\cropsbox}{enhanced, nobeforeafter, box align=base,
  tcbox width=minimum center, width=2.2cm,
  arc=2.5pt, boxrule=0.6pt, colframe=cropsrule, colback=cropswash,
  left=6pt, right=6pt, top=2.5pt, bottom=2.5pt, boxsep=0pt}
  
\newcommand{\cropsbadge}[3]{%
  \begingroup\hypersetup{pdfborder={0 0 0}}%
  \href{#3}{\cropsbox{\color{cropsink}\small\textbf{#1\hspace{0.45em}#2}%
    \vphantom{\faGlobe\faGithub\faDatabase Wg}}}%
  \endgroup}

\title{CROss Domain Platform Simulation (CROPS): Holistic Simulation of Human Populations Across Platforms}

\author{
  \textbf{Anaant Raj\textsuperscript{1}},
  \textbf{Ayush Raj\textsuperscript{2}},
  \textbf{Lin-Chiun Wang\textsuperscript{2}},
\\
  \textbf{David M. Chan\textsuperscript{2}},
  \textbf{Serina Chang\textsuperscript{2}},
  \textbf{Taranveer Singh\textsuperscript{1}}
\\
\\
  \textsuperscript{1}Vectorial AI,
  \textsuperscript{2}University of California, Berkeley
\\
  \small{
    \texttt{\{anaant,\,taran\}@runvectorial.com} \quad
    \texttt{\{ayushraj,\,linchiunwang,\,davidchan,\,serinac\}@berkeley.edu}
  }
\\
  \small{
    \textbf{Correspondence:}
    \href{mailto:anaant@runvectorial.com}{anaant@runvectorial.com},
    \href{mailto:taran@runvectorial.com}{taran@runvectorial.com},
    \href{mailto:serinac@berkeley.edu}{serinac@berkeley.edu}
  }
}

\makeatletter
\AtBeginDocument{
\let\@oldmaketitle\@maketitle
\renewcommand{\@maketitle}{\@oldmaketitle
  \vspace{-14pt}
  \begin{center}
    \cropsbadge{\faGlobe}{Webpage}{\WEBPAGE}\hspace{1.1em}
    \cropsbadge{\faGithub}{Code}{\CODEURL}\hspace{1.1em}
    \cropsbadge{\faDatabase}{Data}{\DATAURL}
  \end{center}
  \vspace{4pt}
  \includegraphics[width=\linewidth,trim={0 0 0 0.57cm},clip]{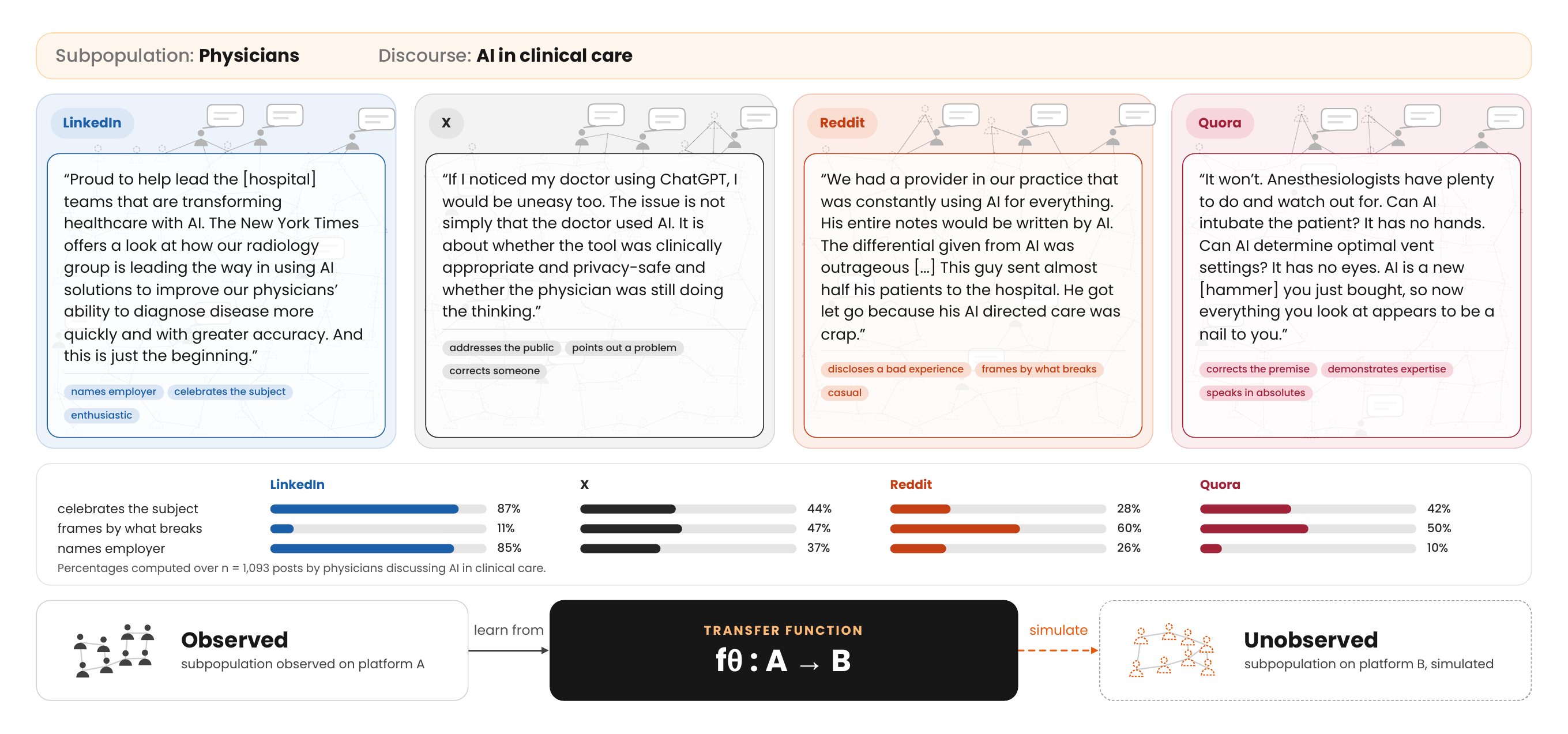}
  \begingroup
  \captionsetup{hypcap=false}
  \captionof{figure}{The same subpopulation discusses the same topic differently across platforms. Here, for example, posts from physicians discussing AI in clinical care on LinkedIn, X, Reddit, and Quora demonstrate differences in framing, self-presentation, and writing style. \DATANAME enables us to study these differences and learn cross-platform transfer functions that simulate a subpopulation's behavior on an unobserved platform.}
  \label{fig:teaser}
  \endgroup
  \vspace{5pt}
 }
}
\makeatother

\renewcommand{\sectionautorefname}{Section}
\renewcommand{\subsectionautorefname}{Section}
\renewcommand{\subsubsectionautorefname}{Section}
\renewcommand{\appendixautorefname}{Appendix}

\NewCommandCopy{\cropsOriginalAutoref}{\autoref}
\ExplSyntaxOn
\RenewDocumentCommand{\autoref}{s m}
  {
    \group_begin:
    \regex_match:nnT { \A app: } { #2 }
      {
        \cs_set_eq:NN \sectionautorefname \appendixautorefname
        \cs_set_eq:NN \subsectionautorefname \appendixautorefname
        \cs_set_eq:NN \subsubsectionautorefname \appendixautorefname
        \cs_set_eq:NN \paragraphautorefname \appendixautorefname
        \cs_set_eq:NN \subparagraphautorefname \appendixautorefname
      }
    \IfBooleanTF{#1}
      { \cropsOriginalAutoref*{#2} }
      { \cropsOriginalAutoref{#2} }
    \group_end:
  }
\ExplSyntaxOff

\begin{document}
\maketitle

\begin{abstract}
To model populations more holistically, we introduce \DATANAME, a cross-platform simulation dataset that links what 29 professional groups say, and how they say it, across four platforms: LinkedIn, Reddit, X, and Quora. \DATANAME contains 4.46M posts covering \textasciitilde 4,500 topics. Using \DATANAME, we examine how the same group's behavior differs across platforms through different behavioral lenses and platform dynamics. We further explore a benefit of cross-platform modeling: the opportunity to learn how behaviors \textit{transfer} across platforms, so that, given a group's behavior on a source platform, a simulator can generate its behavior on an unobserved target platform. Using \DATANAME, we benchmark a series of LLM methods on this cross-platform task, showing that the strongest method generates posts 70\% closer to the target platform's posts than the original source posts are. \footnote{Repository, dataset release, and webpage: \autoref{app:artifact-release}.}

\end{abstract}

\section{Introduction}
User simulation offers a powerful tool for studying human behavior and developing systems that respond to people's needs. 
Recent advances in large language models (LLMs) have generated growing interest in building these simulators, with models that can generate rich, open-ended behavior conditioned on descriptions or observations of individuals and groups \cite{park2022social,santurkar2023whose,moon2024anthology,binz2025centaur}.

However, most existing work develops and evaluates user simulations within a single domain or task. This setting-specific focus overlooks a fundamental feature of human behavior: the same person participates in many contexts, where their behavior may reflect both stable underlying characteristics and norms specific to the setting. 
When studying a group through a single platform, researchers risk interpreting patterns specific to that setting as general characteristics of the group. 
Furthermore, some platforms may be easier or harder to simulate, and strong performance within one platform may not generalize to other platforms \citep{suh2026signatures}.
Cross-domain data is therefore important for both assessing a simulator's scope and training generalizable simulators.

Despite these motivations, modeling behaviors across domains remains challenging, in part because observing the same individual across platforms is difficult.
In this work, we propose an alternative approach: to link behaviors at the \textit{subpopulation-level} and to analyze how the same subpopulation varies across platforms. We introduce \DATANAME{} (\textbf{CRO}ss-Platform \textbf{P}opulation \textbf{S}imulation), a behavioral dataset spanning four platforms (LinkedIn, Reddit, X, and Quora) and 29 professional subpopulations.
\DATANAME{} contains 4.46M posts, which we augment by developing vocabularies of \textit{topics} and \textit{aspects} that are shared across platforms, so that researchers can compare what is discussed and how, and test simulators conditioned on varying inputs. 

\DATANAME{} also enables a secondary task of \textit{cross-domain transfer}, i.e. simulating a subpopulation's behavior on a target platform, given only observations from a source platform. 
This is useful when data on a subpopulation are available on the source platform but scarce on the target platform; for example, if the target platform recently expanded to a new country or user base.
We benchmark LLM-based transfer methods, including prompting, activation steering, and parameter-efficient fine-tuning (PEFT), on subpopulations held out from training. We find that PEFT methods achieve better target matching but retain little of the source content, whereas prompting and steering preserve more content but match the target platform poorly.
Our primary contributions can be summarized as follows:
\begin{enumerate}[noitemsep,topsep=2pt]
    \item We introduce \DATANAME, a new cross-domain behavioral dataset spanning four platforms, 29 subpopulations, and 4.46M posts, along with shared vocabularies of topics and aspects, 
    \item We analyze our dataset, revealing core subpopulation concerns across platforms alongside systematic differences in behavior and style, 
    \item We demonstrate the potential use of \DATANAME for cross-platform transfer, benchmarking a variety of LLM-based methods including prompting, activation steering, and PEFT.
\end{enumerate}

\section{Related Work}
\label{sec:related}

\paragraph{User simulation.}
Large language models have been used to simulate individuals and populations in many settings \cite{aher2023using,horton2023llm,park2023generative,park2024thousand,moon2024anthology,park2022social,yang2024oasis}. Models conditioned on demographics can approximate how subgroups answer surveys \citep{argyle2023out}, but the approximation breaks in patterned ways \citep{santurkar2023whose}. Simulated populations are less varied than real ones and swing with the prompt \citep{bisbee2024synthetic}; they misrepresent demographic groups \citep{wang2025misportray}; persona steering does not hold \citep{liu2024evaluating}; and individual behavioral sequences remain hard to reproduce \citep{li2025digitaltwin}. Almost all of these evaluations stay inside the domain the simulator was built from, even though a simulator can carry that domain's view of a group into whatever it is used for next \citep{suh2026signatures}. We test the other case, comparing the same professional subpopulations across four platforms.

\paragraph{Cross-platform behavior.}
People present themselves differently to different audiences \citep{goffman1959}, and the impression-management moves catalogued by \citet{jones1982} supply our behavioral codebook (\autoref{app:codebook}). What a writer expects of an audience depends on who can see a post, how long it lasts, and who they imagine is reading \citep{boyd2010networked,treem2013affordances,marwick2011}. Named professional settings reward announcements of achievement and signals of affiliation \citep{hogan2010,vandijck2013identity}; pseudonymous ones make it easier to admit difficulty, complain and criticize \citep{suler2004,dechoudhury2014}; and public posts skew positive \citep{waterloo2018}. Studies comparing platforms directly find differences in disclosure and self-presentation \citep{jaidka2018,zhong2017hats,ottoni2014pins} and in framing and toxicity \citep{phadke2020hate,singh2024toxic}, while \citet{avalle2024persistent} finds interaction patterns that persist. The difficulty is that platform-level comparisons mix the platform with who shows up and what they choose to discuss, and matched-user studies cover few platforms and few behaviors. We hold profession and topic fixed across four platforms and measure traits, aspects, behavior and style, in the person--situation terms of \citet{mischel1995}.

\paragraph{Transfer learning and domain adaptation.}
Predicting a subpopulation's behavior on a platform where it was never observed is a domain adaptation problem: the population is shared and the behavioral distributions are not \citep{pan2010survey,bendavid2010theory}. Post by post it also resembles text style transfer, which rewrites style and keeps meaning \citep{shen2017style,jin2022style}. A language model can be adapted through learned input representations \citep{lester2021powerscaleparameterefficientprompt}, parameter-efficient weight updates \citep{houlsby2019parameter,hu2021loralowrankadaptationlarge}, interventions on its representations \citep{wu2024reftrepresentationfinetuninglanguage}, or activation steering at inference \citep{turner2024steeringlanguagemodelsactivation}. We compare these on matched subpopulation--topic cells and score both target fidelity and source preservation \citep{pillutla2021mauve}, which are distinct and can pull against each other (\autoref{sec:transfer}).
\section{Constructing a Cross-Domain Dataset}
\label{sec:dataset}

\begin{figure*}[t]
  \centering
  \includegraphics[width=\textwidth]{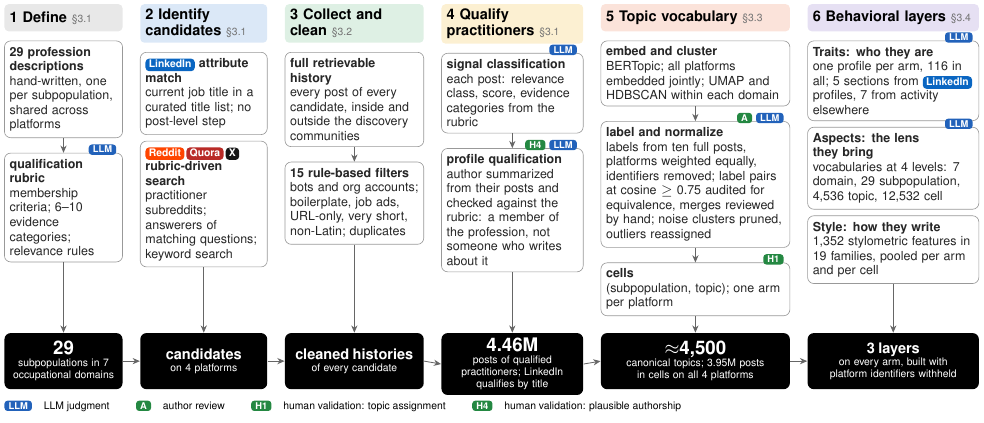}
  \caption{Dataset construction. The bottom row gives the output of each
  stage; blue tags mark steps that rely on LLM judgment and green tags mark
  author review and human validation. Human validation setups and results for the candidate membership, topics, and aspect, metrics and inter-annotator agreement can be found at Appendix~\ref{app:human-eval}).}
  \vspace{-1em}
  \label{fig:dataset}
\end{figure*}

Studying cross-platform transfer requires observing the same subpopulation
on different platforms. 
In this work, we focus on professional subpopulations, as a profession supplies both a stable identity
recoverable on every platform and a shared body of concerns that can be held
fixed. 
We further augment the posts with topics, so that we can analyze \textit{how} a subpopulation's language varies, controlling for \textit{what} they are discussing.
The unit of comparison is a \textit{cell}: one
profession discussing one topic, observed on each platform, such as
physicians writing about AI in clinical care on LinkedIn, Reddit, Quora and
X. 
Construction proceeds in six stages (\autoref{fig:dataset}).

\subsection{Practitioners and Their Posts}
\label{sec:practitioners}

We study 29 professional subpopulations in seven occupational domains
(\autoref{tab:subpopulations}), assigned following the O*NET
classification \citep{onet-soc}, chosen for substantial presence on at least
two platforms, spread across domains with distinct concerns, and variation in
how directly identity shows in language, from vocabulary (ML engineers) to
organizational position (CTOs). In order to find members of a professional subpopulation (``practitioners''), we first create a subpopulation description and qualification rubric that is derived based on job title, the profession's skills, and expertise. A membership criteria, 6 to 10 categories of evidence, and relevance rules (Appendix \autoref{app:subpop-descriptions}) is then derived. The rubric is reviewed and edited by the authors (\autoref{app:subpop-descriptions}).  

The description and rubric are shared across platforms, but retrieval steps differ.
On LinkedIn, we identify practitioners by comparing a user's declared
job title to the rubric.
On Reddit, Quora and X, an LLM classifies each post against the
rubric and then judges whether the author is a member of the profession rather
than someone who writes about it; non-qualifying authors are removed. 
The asymmetry is deliberate: authors declare their professional identity on
LinkedIn; on the other three platforms we infer it from their writing, and
applying one convention to all would introduce its biases into every
platform-specific sample
(we provide specific retrieval rules, tools and prompts in \autoref{app:identification} and
\autoref{app:practitioner-id}).

For every qualified practitioner we collect all retrievable posts and
comments, including activity outside the communities used for discovery, and
apply 15 rule-based filters (\autoref{app:filters}). The cleaned corpus contains
4.46M posts and comments, referred to as posts throughout, from 29
subpopulations on four platforms, with counts by platform-specific sample in
\autoref{tab:subpopulations}.
Artifact licenses, intended uses, and access conditions are discussed in
\autoref{app:artifact-use}.

\subsection{Topics and Cells}
\label{sec:topics}

Even with comparable populations, a platform difference may reflect what is
discussed rather than how. A shared topic vocabulary holds the subject
constant. We induce topics with BERTopic \citep{grootendorst2022}, embedding
posts from all four platforms jointly so that clusters reflect shared subjects
rather than platform-specific framing, and clustering within each occupational
domain so that adjacent professions do not share cluster structure. An LLM
labels each cluster with platform identifiers removed; labels naming the same
subject are merged after LLM audit on post content and hand review, and
clusters whose name matches a curated list of noise patterns (boilerplate,
deleted posts, single-word replies, bot and spam templates) are pruned
(settings and stability: \autoref{app:topic-construction}). The vocabulary
contains 4,536 canonical topics (4,270 distinct labels; 210 recur in more
than one domain). 

Of 4.46M posts, 3.95M fall in cells present on all four platforms, and 1,299
cells have at least $m=25$ posts on each, the threshold used throughout
\autoref{sec:measurement}; 89.8\% of topics with at least 50 posts occur on
all four platforms. Not every topic appears on every platform; we treat such
absences as observations about where professional identity is performed
rather than as missing data.

\subsection{Behavioral Layers}
\label{sec:layers}

Above the cells the dataset carries three layers that describe each
subpopulation on each platform, built with platform identifiers
withheld from the model so that a layer describes the community rather than the platform. 

\paragraph{Traits.}
A trait profile describes the latent dispositions that translate into a subpopulation's observed behavior on a platform: the values, concerns, and stances behind the opinions they post. We observe the subpopulations' posts under different stimuli (situations) and then use a text-grad style learning harness (\autoref{app:traits}) to systematically learn the traits that explain their behavior on every platform, yielding one profile per platform-specific sample, 116 in all.

\paragraph{Aspects.}
An aspect is a property that many different subjects can have more or less of,
the lens a writer brings to a subject rather than the subject itself
\citep{pontiki2014semeval}: for physicians on AI in clinical
care, clinical effectiveness, human oversight and workflow integration are
aspects. Vocabularies are induced by LLM after TnT-LLM \citep{tntllm} at four
levels, domain, subpopulation, topic and cell (7, 29, 4,536 and 12,532
vocabularies), and posts are scored against them (\autoref{app:aspects}).

\paragraph{Style.}
Style is how the subpopulation writes, measured independently of what it
writes about. Each post is described by 1,352 stylometric features in 19
families, among them most-frequent-word rankings on platform-balanced
frequency \citep{burrows2002delta} and register lexicons after
\citet{biber1988}, pooled per platform-specific sample and per cell (full inventory:
\autoref{app:s4}).

\newif\ifdraftnum
\draftnumfalse
\newcommand{\pv}[1]{\ifdraftnum\textcolor{red}{#1}\else #1\fi}
\providecommand{\orange}[1]{\textcolor{orange}{#1}}
\newcommand{\pLR}{LinkedIn/Reddit}
\newcommand{\pLQ}{LinkedIn/Quora}
\newcommand{\pLX}{LinkedIn/X}
\newcommand{\pRQ}{Reddit/Quora}
\newcommand{\pRX}{Reddit/X}
\newcommand{\pQX}{Quora/X}

\newcommand{\accAllMax}{0.890}
\newcommand{\accAllMin}{0.742}
\newcommand{\accClnMax}{0.880}
\newcommand{\accClnMin}{0.766}
\newcommand{\accLQCln}{0.880}
\newcommand{\accLQMat}{0.870}
\newcommand{\accLQRaw}{0.890}
\newcommand{\accLQStr}{0.881}
\newcommand{\accLQSty}{0.855}
\newcommand{\accLRCln}{0.857}
\newcommand{\accLRMat}{0.849}
\newcommand{\accLRRaw}{0.874}
\newcommand{\accLRStr}{0.861}
\newcommand{\accLRSty}{0.862}
\newcommand{\accLXCln}{0.769}
\newcommand{\accLXMat}{0.742}
\newcommand{\accLXRaw}{0.853}
\newcommand{\accLXStr}{0.776}
\newcommand{\accLXSty}{0.749}
\newcommand{\accMatMax}{0.870}
\newcommand{\accMatMin}{0.742}
\newcommand{\accQXCln}{0.853}
\newcommand{\accQXMat}{0.804}
\newcommand{\accQXRaw}{0.871}
\newcommand{\accQXStr}{0.856}
\newcommand{\accQXSty}{0.840}
\newcommand{\accRQCln}{0.817}
\newcommand{\accRQMat}{0.785}
\newcommand{\accRQRaw}{0.828}
\newcommand{\accRQStr}{0.821}
\newcommand{\accRQSty}{0.821}
\newcommand{\accRXCln}{0.766}
\newcommand{\accRXMat}{0.752}
\newcommand{\accRXRaw}{0.814}
\newcommand{\accRXStr}{0.767}
\newcommand{\accRXSty}{0.771}
\newcommand{\accRawMax}{0.890}
\newcommand{\accRawMin}{0.814}
\newcommand{\accStrMax}{0.881}
\newcommand{\accStrMin}{0.767}
\newcommand{\accStyMax}{0.862}
\newcommand{\accStyMin}{0.749}
\newcommand{\alldLQ}{\pv{1.270}}
\newcommand{\alldLR}{\pv{1.298}}
\newcommand{\alldLX}{\pv{0.887}}
\newcommand{\alldQX}{\pv{1.115}}
\newcommand{\alldRQ}{\pv{0.922}}
\newcommand{\alldRX}{\pv{1.077}}
\newcommand{\auditAccDiffMax}{0.021}
\newcommand{\auditCvDiffMax}{0.005}
\newcommand{\auditDupMax}{2.2}
\newcommand{\auditNShuffles}{8}
\newcommand{\auditNoDupDiff}{0.004}
\newcommand{\auditNullHi}{0.513}
\newcommand{\auditNullLo}{0.495}
\newcommand{\authorCap}{5}
\newcommand{\burHiLQ}{\pv{1.447}}
\newcommand{\burHiLR}{\pv{1.488}}
\newcommand{\burHiLX}{\pv{0.951}}
\newcommand{\burHiQX}{\pv{1.155}}
\newcommand{\burHiRQ}{\pv{0.975}}
\newcommand{\burHiRX}{\pv{1.148}}
\newcommand{\burLQ}{\pv{1.385}}
\newcommand{\burLR}{\pv{1.377}}
\newcommand{\burLX}{\pv{0.890}}
\newcommand{\burLoLQ}{\pv{1.326}}
\newcommand{\burLoLR}{\pv{1.263}}
\newcommand{\burLoLX}{\pv{0.831}}
\newcommand{\burLoQX}{\pv{1.088}}
\newcommand{\burLoRQ}{\pv{0.884}}
\newcommand{\burLoRX}{\pv{0.992}}
\newcommand{\burQX}{\pv{1.123}}
\newcommand{\burRQ}{\pv{0.929}}
\newcommand{\burRX}{\pv{1.072}}
\newcommand{\ciHalfCos}{\pv{0.0025}}
\newcommand{\ciHalfJsd}{\pv{0.0023}}
\newcommand{\ciHalfMax}{0.009}
\newcommand{\ciHalfMmd}{\pv{0.0011}}
\newcommand{\ciHiLQCln}{0.885}
\newcommand{\ciHiLQMat}{0.877}
\newcommand{\ciHiLQRaw}{0.895}
\newcommand{\ciHiLQStr}{0.886}
\newcommand{\ciHiLQSty}{0.861}
\newcommand{\ciHiLRCln}{0.863}
\newcommand{\ciHiLRMat}{0.856}
\newcommand{\ciHiLRRaw}{0.880}
\newcommand{\ciHiLRStr}{0.867}
\newcommand{\ciHiLRSty}{0.867}
\newcommand{\ciHiLXCln}{0.777}
\newcommand{\ciHiLXMat}{0.752}
\newcommand{\ciHiLXRaw}{0.860}
\newcommand{\ciHiLXStr}{0.784}
\newcommand{\ciHiLXSty}{0.758}
\newcommand{\ciHiQXCln}{0.858}
\newcommand{\ciHiQXMat}{0.812}
\newcommand{\ciHiQXRaw}{0.876}
\newcommand{\ciHiQXStr}{0.860}
\newcommand{\ciHiQXSty}{0.846}
\newcommand{\ciHiRQCln}{0.823}
\newcommand{\ciHiRQMat}{0.792}
\newcommand{\ciHiRQRaw}{0.833}
\newcommand{\ciHiRQStr}{0.827}
\newcommand{\ciHiRQSty}{0.827}
\newcommand{\ciHiRXCln}{0.772}
\newcommand{\ciHiRXMat}{0.760}
\newcommand{\ciHiRXRaw}{0.821}
\newcommand{\ciHiRXStr}{0.774}
\newcommand{\ciHiRXSty}{0.778}
\newcommand{\ciLoLQCln}{0.874}
\newcommand{\ciLoLQMat}{0.861}
\newcommand{\ciLoLQRaw}{0.884}
\newcommand{\ciLoLQStr}{0.874}
\newcommand{\ciLoLQSty}{0.847}
\newcommand{\ciLoLRCln}{0.851}
\newcommand{\ciLoLRMat}{0.842}
\newcommand{\ciLoLRRaw}{0.868}
\newcommand{\ciLoLRStr}{0.855}
\newcommand{\ciLoLRSty}{0.856}
\newcommand{\ciLoLXCln}{0.760}
\newcommand{\ciLoLXMat}{0.734}
\newcommand{\ciLoLXRaw}{0.846}
\newcommand{\ciLoLXStr}{0.767}
\newcommand{\ciLoLXSty}{0.740}
\newcommand{\ciLoQXCln}{0.847}
\newcommand{\ciLoQXMat}{0.795}
\newcommand{\ciLoQXRaw}{0.866}
\newcommand{\ciLoQXStr}{0.850}
\newcommand{\ciLoQXSty}{0.834}
\newcommand{\ciLoRQCln}{0.811}
\newcommand{\ciLoRQMat}{0.778}
\newcommand{\ciLoRQRaw}{0.823}
\newcommand{\ciLoRQStr}{0.816}
\newcommand{\ciLoRQSty}{0.816}
\newcommand{\ciLoRXCln}{0.760}
\newcommand{\ciLoRXMat}{0.745}
\newcommand{\ciLoRXRaw}{0.808}
\newcommand{\ciLoRXStr}{0.761}
\newcommand{\ciLoRXSty}{0.765}
\newcommand{\cosCrossLQ}{\pv{0.1837}}
\newcommand{\cosCrossLR}{\pv{0.1550}}
\newcommand{\cosCrossLX}{\pv{0.1259}}
\newcommand{\cosCrossQX}{\pv{0.1590}}
\newcommand{\cosCrossRQ}{\pv{0.1388}}
\newcommand{\cosCrossRX}{\pv{0.1106}}
\newcommand{\cosExHiLQ}{\pv{0.0957}}
\newcommand{\cosExHiLR}{\pv{0.0719}}
\newcommand{\cosExHiLX}{\pv{0.0439}}
\newcommand{\cosExHiQX}{\pv{0.0803}}
\newcommand{\cosExHiRQ}{\pv{0.0607}}
\newcommand{\cosExHiRX}{\pv{0.0406}}
\newcommand{\cosExLQ}{\pv{0.0932}}
\newcommand{\cosExLR}{\pv{0.0699}}
\newcommand{\cosExLX}{\pv{0.0424}}
\newcommand{\cosExLoLQ}{\pv{0.0906}}
\newcommand{\cosExLoLR}{\pv{0.0679}}
\newcommand{\cosExLoLX}{\pv{0.0408}}
\newcommand{\cosExLoQX}{\pv{0.0757}}
\newcommand{\cosExLoRQ}{\pv{0.0571}}
\newcommand{\cosExLoRX}{\pv{0.0376}}
\newcommand{\cosExQX}{\pv{0.0781}}
\newcommand{\cosExRQ}{\pv{0.0587}}
\newcommand{\cosExRX}{\pv{0.0392}}
\newcommand{\cosFloorLQ}{\pv{0.0905}}
\newcommand{\cosFloorLR}{\pv{0.0850}}
\newcommand{\cosFloorLX}{\pv{0.0835}}
\newcommand{\cosFloorQX}{\pv{0.0809}}
\newcommand{\cosFloorRQ}{\pv{0.0802}}
\newcommand{\cosFloorRX}{\pv{0.0714}}
\newcommand{\cosRatioLQ}{\pv{2.03}}
\newcommand{\cosRatioLR}{\pv{1.82}}
\newcommand{\cosRatioLX}{\pv{1.51}}
\newcommand{\cosRatioMax}{\pv{2.03}}
\newcommand{\cosRatioMin}{\pv{1.51}}
\newcommand{\cosRatioQX}{\pv{1.96}}
\newcommand{\cosRatioRQ}{\pv{1.73}}
\newcommand{\cosRatioRX}{\pv{1.55}}
\newcommand{\cosShareMin}{\pv{96.6}}
\newcommand{\cosdLQ}{\pv{1.312}}
\newcommand{\cosdLR}{\pv{1.217}}
\newcommand{\cosdLX}{\pv{0.652}}
\newcommand{\cosdQX}{\pv{1.086}}
\newcommand{\cosdRQ}{\pv{0.794}}
\newcommand{\cosdRX}{\pv{0.968}}
\newcommand{\covFourFifty}{476}
\newcommand{\covFourHundred}{161}
\newcommand{\covFourTen}{3{,}469}
\newcommand{\covFourTwentyFive}{1{,}299}
\newcommand{\covPairLQ}{1{,}514}
\newcommand{\covPairLR}{2{,}270}
\newcommand{\covPairLX}{2{,}487}
\newcommand{\covPairQX}{5{,}159}
\newcommand{\covPairRQ}{5{,}463}
\newcommand{\covPairRX}{6{,}884}
\newcommand{\covPostsFourFifty}{0.71}
\newcommand{\covPostsFourHundred}{0.38}
\newcommand{\covPostsFourTen}{2.18}
\newcommand{\covPostsFourTwentyFive}{1.26}
\newcommand{\covPostsTwoFifty}{3.24}
\newcommand{\covPostsTwoHundred}{2.36}
\newcommand{\covPostsTwoTen}{4.29}
\newcommand{\covPostsTwoTwentyFive}{3.88}
\newcommand{\covThreeFifty}{2{,}503}
\newcommand{\covThreeHundred}{936}
\newcommand{\covThreeTen}{9{,}848}
\newcommand{\covThreeTwentyFive}{5{,}166}
\newcommand{\covTwoFifty}{5{,}718}
\newcommand{\covTwoHundred}{2{,}721}
\newcommand{\covTwoTen}{14{,}023}
\newcommand{\covTwoTwentyFive}{9{,}548}
\newcommand{\dropMatLQ}{0.010}
\newcommand{\dropMatLR}{0.008}
\newcommand{\dropMatLX}{0.027}
\newcommand{\dropMatQX}{0.049}
\newcommand{\dropMatRQ}{0.032}
\newcommand{\dropMatRX}{0.014}
\newcommand{\dropStrLQ}{0.009}
\newcommand{\dropStrLR}{0.013}
\newcommand{\dropStrLX}{0.077}
\newcommand{\dropStrLowMax}{0.013}
\newcommand{\dropStrQX}{0.015}
\newcommand{\dropStrRQ}{0.007}
\newcommand{\dropStrRX}{0.047}
\newcommand{\epsCellIncProf}{\pv{0.090}}
\newcommand{\epsCellIncTopic}{\pv{0.469}}
\newcommand{\epsCellPlat}{\pv{0.193}}
\newcommand{\epsCellProf}{\pv{0.070}}
\newcommand{\epsCellTopic}{\pv{0.496}}
\newcommand{\epsPostIncProf}{\pv{0.006}}
\newcommand{\epsPostIncTopic}{\pv{0.044}}
\newcommand{\epsPostPlat}{\pv{0.022}}
\newcommand{\epsPostProf}{\pv{0.005}}
\newcommand{\epsPostTopic}{\pv{0.048}}
\newcommand{\idChance}{\pv{0.238}}
\newcommand{\idTopAll}{\pv{0.312}}
\newcommand{\idTopGram}{\pv{0.327}}
\newcommand{\idTopMfw}{\pv{0.299}}
\newcommand{\jsdCrossLQ}{\pv{0.3932}}
\newcommand{\jsdCrossLR}{\pv{0.4073}}
\newcommand{\jsdCrossLX}{\pv{0.4291}}
\newcommand{\jsdCrossQX}{\pv{0.3956}}
\newcommand{\jsdCrossRQ}{\pv{0.3445}}
\newcommand{\jsdCrossRX}{\pv{0.3914}}
\newcommand{\jsdExHiLQ}{\pv{0.0622}}
\newcommand{\jsdExHiLR}{\pv{0.0624}}
\newcommand{\jsdExHiLX}{\pv{0.0447}}
\newcommand{\jsdExHiQX}{\pv{0.0520}}
\newcommand{\jsdExHiRQ}{\pv{0.0416}}
\newcommand{\jsdExHiRX}{\pv{0.0411}}
\newcommand{\jsdExLQ}{\pv{0.0598}}
\newcommand{\jsdExLR}{\pv{0.0601}}
\newcommand{\jsdExLX}{\pv{0.0430}}
\newcommand{\jsdExLoLQ}{\pv{0.0577}}
\newcommand{\jsdExLoLR}{\pv{0.0578}}
\newcommand{\jsdExLoLX}{\pv{0.0414}}
\newcommand{\jsdExLoQX}{\pv{0.0493}}
\newcommand{\jsdExLoRQ}{\pv{0.0393}}
\newcommand{\jsdExLoRX}{\pv{0.0381}}
\newcommand{\jsdExQX}{\pv{0.0505}}
\newcommand{\jsdExRQ}{\pv{0.0404}}
\newcommand{\jsdExRX}{\pv{0.0397}}
\newcommand{\jsdFloorLQ}{\pv{0.3334}}
\newcommand{\jsdFloorLR}{\pv{0.3471}}
\newcommand{\jsdFloorLX}{\pv{0.3861}}
\newcommand{\jsdFloorQX}{\pv{0.3450}}
\newcommand{\jsdFloorRQ}{\pv{0.3040}}
\newcommand{\jsdFloorRX}{\pv{0.3516}}
\newcommand{\jsdRatioLQ}{\pv{1.18}}
\newcommand{\jsdRatioLR}{\pv{1.17}}
\newcommand{\jsdRatioLX}{\pv{1.11}}
\newcommand{\jsdRatioMax}{\pv{1.18}}
\newcommand{\jsdRatioMin}{\pv{1.11}}
\newcommand{\jsdRatioQX}{\pv{1.15}}
\newcommand{\jsdRatioRQ}{\pv{1.13}}
\newcommand{\jsdRatioRX}{\pv{1.11}}
\newcommand{\jsdShareMin}{\pv{95.2}}
\newcommand{\mMin}{25}
\newcommand{\mixAllFour}{89.8}
\newcommand{\mixAllFourN}{4{,}043}
\newcommand{\mixDomL}{9}
\newcommand{\mixDomN}{145}
\newcommand{\mixDomQ}{19}
\newcommand{\mixDomR}{6}
\newcommand{\mixDomX}{111}
\newcommand{\mixMedTop}{0.586}
\newcommand{\mixNoDom}{96.8}
\newcommand{\mixNoDomN}{4{,}355}
\newcommand{\mixSingle}{2}
\newcommand{\mixTopics}{4{,}500}
\newcommand{\mmdCrossLQ}{\pv{0.0910}}
\newcommand{\mmdCrossLR}{\pv{0.0770}}
\newcommand{\mmdCrossLX}{\pv{0.0666}}
\newcommand{\mmdCrossQX}{\pv{0.0714}}
\newcommand{\mmdCrossRQ}{\pv{0.0615}}
\newcommand{\mmdCrossRX}{\pv{0.0503}}
\newcommand{\mmdExHiLQ}{\pv{0.0414}}
\newcommand{\mmdExHiLR}{\pv{0.0320}}
\newcommand{\mmdExHiLX}{\pv{0.0206}}
\newcommand{\mmdExHiQX}{\pv{0.0301}}
\newcommand{\mmdExHiRQ}{\pv{0.0222}}
\newcommand{\mmdExHiRX}{\pv{0.0151}}
\newcommand{\mmdExLQ}{\pv{0.0402}}
\newcommand{\mmdExLR}{\pv{0.0310}}
\newcommand{\mmdExLX}{\pv{0.0197}}
\newcommand{\mmdExLoLQ}{\pv{0.0392}}
\newcommand{\mmdExLoLR}{\pv{0.0299}}
\newcommand{\mmdExLoLX}{\pv{0.0189}}
\newcommand{\mmdExLoQX}{\pv{0.0286}}
\newcommand{\mmdExLoRQ}{\pv{0.0208}}
\newcommand{\mmdExLoRX}{\pv{0.0140}}
\newcommand{\mmdExQX}{\pv{0.0293}}
\newcommand{\mmdExRQ}{\pv{0.0214}}
\newcommand{\mmdExRX}{\pv{0.0146}}
\newcommand{\mmdFloorLQ}{\pv{0.0508}}
\newcommand{\mmdFloorLR}{\pv{0.0460}}
\newcommand{\mmdFloorLX}{\pv{0.0469}}
\newcommand{\mmdFloorQX}{\pv{0.0421}}
\newcommand{\mmdFloorRQ}{\pv{0.0400}}
\newcommand{\mmdFloorRX}{\pv{0.0357}}
\newcommand{\mmdRatioLQ}{\pv{1.79}}
\newcommand{\mmdRatioLR}{\pv{1.67}}
\newcommand{\mmdRatioLX}{\pv{1.42}}
\newcommand{\mmdRatioMax}{\pv{1.79}}
\newcommand{\mmdRatioMin}{\pv{1.41}}
\newcommand{\mmdRatioQX}{\pv{1.70}}
\newcommand{\mmdRatioRQ}{\pv{1.54}}
\newcommand{\mmdRatioRX}{\pv{1.41}}
\newcommand{\mmdShareMin}{\pv{97.2}}
\newcommand{\nCellsCls}{18{,}080}
\newcommand{\nCellsLQCln}{1{,}417}
\newcommand{\nCellsLQMat}{1{,}337}
\newcommand{\nCellsLQRaw}{1{,}417}
\newcommand{\nCellsLQStr}{1{,}417}
\newcommand{\nCellsLQSty}{1{,}417}
\newcommand{\nCellsLRCln}{1{,}482}
\newcommand{\nCellsLRMat}{1{,}430}
\newcommand{\nCellsLRRaw}{1{,}482}
\newcommand{\nCellsLRStr}{1{,}482}
\newcommand{\nCellsLRSty}{1{,}482}
\newcommand{\nCellsLXCln}{1{,}485}
\newcommand{\nCellsLXMat}{1{,}393}
\newcommand{\nCellsLXRaw}{1{,}485}
\newcommand{\nCellsLXStr}{1{,}485}
\newcommand{\nCellsLXSty}{1{,}485}
\newcommand{\nCellsQXCln}{1{,}479}
\newcommand{\nCellsQXMat}{1{,}340}
\newcommand{\nCellsQXRaw}{1{,}479}
\newcommand{\nCellsQXStr}{1{,}479}
\newcommand{\nCellsQXSty}{1{,}479}
\newcommand{\nCellsRQCln}{1{,}482}
\newcommand{\nCellsRQMat}{1{,}409}
\newcommand{\nCellsRQRaw}{1{,}482}
\newcommand{\nCellsRQStr}{1{,}482}
\newcommand{\nCellsRQSty}{1{,}482}
\newcommand{\nCellsRXCln}{1{,}483}
\newcommand{\nCellsRXMat}{1{,}449}
\newcommand{\nCellsRXRaw}{1{,}483}
\newcommand{\nCellsRXStr}{1{,}483}
\newcommand{\nCellsRXSty}{1{,}483}
\newcommand{\nCommonCells}{\pv{1{,}192}}
\newcommand{\nDupIds}{3{,}840}
\newcommand{\nFam}{19}
\newcommand{\nFeat}{1{,}352}
\newcommand{\nNonEn}{99{,}122}
\newcommand{\nPosts}{4{,}456{,}422}
\newcommand{\nPostsDedup}{4{,}452{,}582}
\newcommand{\nProf}{\pv{29}}
\newcommand{\nRowsCls}{3{,}764{,}804}
\newcommand{\nRt}{390{,}193}
\newcommand{\nSubpops}{29}
\newcommand{\nTemplate}{194{,}075}
\newcommand{\nTestLQCln}{27{,}346}
\newcommand{\nTestLQMat}{17{,}612}
\newcommand{\nTestLQRaw}{27{,}346}
\newcommand{\nTestLQStr}{27{,}346}
\newcommand{\nTestLQSty}{27{,}346}
\newcommand{\nTestLRCln}{31{,}732}
\newcommand{\nTestLRMat}{22{,}970}
\newcommand{\nTestLRRaw}{31{,}732}
\newcommand{\nTestLRStr}{31{,}732}
\newcommand{\nTestLRSty}{31{,}732}
\newcommand{\nTestLXCln}{31{,}715}
\newcommand{\nTestLXMat}{19{,}198}
\newcommand{\nTestLXRaw}{31{,}715}
\newcommand{\nTestLXStr}{31{,}715}
\newcommand{\nTestLXSty}{31{,}715}
\newcommand{\nTestQXCln}{31{,}226}
\newcommand{\nTestQXMat}{14{,}543}
\newcommand{\nTestQXRaw}{31{,}226}
\newcommand{\nTestQXStr}{31{,}226}
\newcommand{\nTestQXSty}{31{,}226}
\newcommand{\nTestRQCln}{32{,}827}
\newcommand{\nTestRQMat}{19{,}682}
\newcommand{\nTestRQRaw}{32{,}827}
\newcommand{\nTestRQStr}{32{,}827}
\newcommand{\nTestRQSty}{32{,}827}
\newcommand{\nTestRXCln}{33{,}065}
\newcommand{\nTestRXMat}{22{,}831}
\newcommand{\nTestRXRaw}{33{,}065}
\newcommand{\nTestRXStr}{33{,}065}
\newcommand{\nTestRXSty}{33{,}065}
\newcommand{\nTopicsAll}{4{,}500}
\newcommand{\nUnd}{25{,}678}
\newcommand{\omAudL}{\pv{0.0285}}
\newcommand{\omAudMax}{\pv{0.0285}}
\newcommand{\omAudMin}{\pv{0.0160}}
\newcommand{\omAudQ}{\pv{0.0213}}
\newcommand{\omAudR}{\pv{0.0190}}
\newcommand{\omAudX}{\pv{0.0160}}
\newcommand{\omPlat}{\pv{0.0176}}
\newcommand{\omPlatSig}{\pv{97}}
\newcommand{\pctExclCls}{15.5}
\newcommand{\pctExclStylo}{14.9}
\newcommand{\pctExclXStylo}{32.5}
\newcommand{\profRHiLQ}{\pv{0.910}}
\newcommand{\profRHiLR}{\pv{0.910}}
\newcommand{\profRHiLX}{\pv{0.880}}
\newcommand{\profRHiQX}{\pv{0.940}}
\newcommand{\profRHiRQ}{\pv{0.910}}
\newcommand{\profRHiRX}{\pv{0.880}}
\newcommand{\profRLQ}{\pv{0.690}}
\newcommand{\profRLR}{\pv{0.670}}
\newcommand{\profRLX}{\pv{0.500}}
\newcommand{\profRLoLQ}{\pv{0.270}}
\newcommand{\profRLoLR}{\pv{0.400}}
\newcommand{\profRLoLX}{\pv{0.090}}
\newcommand{\profRLoQX}{\pv{0.270}}
\newcommand{\profRLoRQ}{\pv{0.280}}
\newcommand{\profRLoRX}{\pv{0.360}}
\newcommand{\profRQX}{\pv{0.670}}
\newcommand{\profRRQ}{\pv{0.680}}
\newcommand{\profRRX}{\pv{0.670}}
\newcommand{\shareMin}{\pv{95.2}}
\newcommand{\signTopLQ}{\pv{1.00}}
\newcommand{\signTopLR}{\pv{1.00}}
\newcommand{\signTopLX}{\pv{1.00}}
\newcommand{\signTopQX}{\pv{1.00}}
\newcommand{\signTopRQ}{\pv{1.00}}
\newcommand{\signTopRX}{\pv{1.00}}
\newcommand{\styGapLQ}{-0.025}
\newcommand{\styGapLR}{0.005}
\newcommand{\styGapLX}{-0.020}
\newcommand{\styGapMax}{0.025}
\newcommand{\styGapQX}{-0.013}
\newcommand{\styGapRQ}{0.004}
\newcommand{\styGapRX}{0.005}
\newcommand{\topicsChance}{\pv{0.33}}
\newcommand{\topicsGtLQ}{\pv{0.69}}
\newcommand{\topicsGtLR}{\pv{0.75}}
\newcommand{\topicsGtLX}{\pv{0.54}}
\newcommand{\topicsGtQX}{\pv{0.70}}
\newcommand{\topicsGtRQ}{\pv{0.69}}
\newcommand{\topicsGtRX}{\pv{0.72}}

\newcommand{\bhN}{58,000}
\newcommand{\bhAchL}{49}
\newcommand{\boAchL}{20}
\newcommand{\bhAchR}{16}
\newcommand{\boAchR}{7}
\newcommand{\bhAchQ}{14}
\newcommand{\boAchQ}{8}
\newcommand{\bhAchX}{19}
\newcommand{\boAchX}{6}
\newcommand{\bhVirtL}{15}
\newcommand{\boVirtL}{30}
\newcommand{\bhVirtR}{3}
\newcommand{\boVirtR}{5}
\newcommand{\bhVirtQ}{7}
\newcommand{\boVirtQ}{9}
\newcommand{\bhVirtX}{7}
\newcommand{\boVirtX}{8}
\newcommand{\bhPraiseL}{14}
\newcommand{\boPraiseL}{7}
\newcommand{\bhPraiseR}{3}
\newcommand{\boPraiseR}{1}
\newcommand{\bhPraiseQ}{1}
\newcommand{\boPraiseQ}{1}
\newcommand{\bhPraiseX}{5}
\newcommand{\boPraiseX}{2}
\newcommand{\bhCredL}{13}
\newcommand{\boCredL}{10}
\newcommand{\bhCredR}{15}
\newcommand{\boCredR}{6}
\newcommand{\bhCredQ}{9}
\newcommand{\boCredQ}{7}
\newcommand{\bhCredX}{3}
\newcommand{\boCredX}{2}
\newcommand{\bhIdentL}{71}
\newcommand{\boIdentL}{27}
\newcommand{\bhIdentR}{25}
\newcommand{\boIdentR}{11}
\newcommand{\bhIdentQ}{19}
\newcommand{\boIdentQ}{13}
\newcommand{\bhIdentX}{29}
\newcommand{\boIdentX}{12}
\newcommand{\bhCtaL}{47}
\newcommand{\boCtaL}{21}
\newcommand{\bhCtaR}{8}
\newcommand{\boCtaR}{3}
\newcommand{\bhCtaQ}{5}
\newcommand{\boCtaQ}{3}
\newcommand{\bhCtaX}{20}
\newcommand{\boCtaX}{6}
\newcommand{\bhPosDisL}{54}
\newcommand{\boPosDisL}{20}
\newcommand{\bhPosDisR}{14}
\newcommand{\boPosDisR}{7}
\newcommand{\bhPosDisQ}{14}
\newcommand{\boPosDisQ}{11}
\newcommand{\bhPosDisX}{19}
\newcommand{\boPosDisX}{7}
\newcommand{\bhSuppL}{1}
\newcommand{\boSuppL}{0}
\newcommand{\bhSuppR}{23}
\newcommand{\boSuppR}{2}
\newcommand{\bhSuppQ}{2}
\newcommand{\boSuppQ}{1}
\newcommand{\bhSuppX}{3}
\newcommand{\boSuppX}{1}
\newcommand{\bhNegDisL}{6}
\newcommand{\boNegDisL}{12}
\newcommand{\bhNegDisR}{40}
\newcommand{\boNegDisR}{23}
\newcommand{\bhNegDisQ}{15}
\newcommand{\boNegDisQ}{16}
\newcommand{\bhNegDisX}{11}
\newcommand{\boNegDisX}{10}
\newcommand{\bhFailL}{1}
\newcommand{\boFailL}{2}
\newcommand{\bhFailR}{9}
\newcommand{\boFailR}{2}
\newcommand{\bhFailQ}{4}
\newcommand{\boFailQ}{2}
\newcommand{\bhFailX}{2}
\newcommand{\boFailX}{1}
\newcommand{\bhCritOrgL}{0}
\newcommand{\boCritOrgL}{2}
\newcommand{\bhCritOrgR}{7}
\newcommand{\boCritOrgR}{5}
\newcommand{\bhCritOrgQ}{2}
\newcommand{\boCritOrgQ}{3}
\newcommand{\bhCritOrgX}{1}
\newcommand{\boCritOrgX}{2}
\newcommand{\bhInnerL}{1}
\newcommand{\boInnerL}{3}
\newcommand{\bhInnerR}{4}
\newcommand{\boInnerR}{4}
\newcommand{\bhInnerQ}{4}
\newcommand{\boInnerQ}{5}
\newcommand{\bhInnerX}{3}
\newcommand{\boInnerX}{3}
\newcommand{\bhPushL}{6}
\newcommand{\boPushL}{34}
\newcommand{\bhPushR}{22}
\newcommand{\boPushR}{61}
\newcommand{\bhPushQ}{33}
\newcommand{\boPushQ}{74}
\newcommand{\bhPushX}{22}
\newcommand{\boPushX}{46}
\newcommand{\bhContraL}{2}
\newcommand{\boContraL}{13}
\newcommand{\bhContraR}{4}
\newcommand{\boContraR}{20}
\newcommand{\bhContraQ}{11}
\newcommand{\boContraQ}{39}
\newcommand{\bhContraX}{9}
\newcommand{\boContraX}{22}
\newcommand{\bhSkepL}{6}
\newcommand{\boSkepL}{26}
\newcommand{\bhSkepR}{38}
\newcommand{\boSkepR}{57}
\newcommand{\bhSkepQ}{23}
\newcommand{\boSkepQ}{39}
\newcommand{\bhSkepX}{26}
\newcommand{\boSkepX}{44}
\newcommand{\bhEndorseL}{87}
\newcommand{\boEndorseL}{58}
\newcommand{\bhEndorseR}{30}
\newcommand{\boEndorseR}{19}
\newcommand{\bhEndorseQ}{51}
\newcommand{\boEndorseQ}{20}
\newcommand{\bhEndorseX}{49}
\newcommand{\boEndorseX}{31}
\newcommand{\bhProbL}{10}
\newcommand{\boProbL}{42}
\newcommand{\bhProbR}{49}
\newcommand{\boProbR}{67}
\newcommand{\bhProbQ}{37}
\newcommand{\boProbQ}{68}
\newcommand{\bhProbX}{38}
\newcommand{\boProbX}{62}
\newcommand{\bhGainL}{85}
\newcommand{\boGainL}{56}
\newcommand{\bhGainR}{32}
\newcommand{\boGainR}{21}
\newcommand{\bhGainQ}{52}
\newcommand{\boGainQ}{23}
\newcommand{\bhGainX}{50}
\newcommand{\boGainX}{32}
\newcommand{\bhHedgeL}{4}
\newcommand{\boHedgeL}{11}
\newcommand{\bhHedgeR}{38}
\newcommand{\boHedgeR}{30}
\newcommand{\bhHedgeQ}{26}
\newcommand{\boHedgeQ}{24}
\newcommand{\bhHedgeX}{9}
\newcommand{\boHedgeX}{12}
\newcommand{\bhBoostL}{40}
\newcommand{\boBoostL}{65}
\newcommand{\bhBoostR}{17}
\newcommand{\boBoostR}{45}
\newcommand{\bhBoostQ}{38}
\newcommand{\boBoostQ}{61}
\newcommand{\bhBoostX}{42}
\newcommand{\boBoostX}{66}
\newcommand{\bhExerL}{35}
\newcommand{\boExerL}{68}
\newcommand{\bhExerR}{40}
\newcommand{\boExerR}{44}
\newcommand{\bhExerQ}{80}
\newcommand{\boExerQ}{64}
\newcommand{\bhExerX}{43}
\newcommand{\boExerX}{53}
\newcommand{\bhReaderL}{44}
\newcommand{\boReaderL}{51}
\newcommand{\bhReaderR}{36}
\newcommand{\boReaderR}{14}
\newcommand{\bhReaderQ}{54}
\newcommand{\boReaderQ}{20}
\newcommand{\bhReaderX}{32}
\newcommand{\boReaderX}{27}
\newcommand{\bhDialogL}{3}
\newcommand{\boDialogL}{4}
\newcommand{\bhDialogR}{33}
\newcommand{\boDialogR}{44}
\newcommand{\bhDialogQ}{19}
\newcommand{\boDialogQ}{38}
\newcommand{\bhDialogX}{8}
\newcommand{\boDialogX}{13}
\newcommand{\bhStoryL}{12}
\newcommand{\boStoryL}{5}
\newcommand{\bhStoryR}{20}
\newcommand{\boStoryR}{12}
\newcommand{\bhStoryQ}{13}
\newcommand{\boStoryQ}{13}
\newcommand{\bhStoryX}{11}
\newcommand{\boStoryX}{5}
\newcommand{\bhEnthL}{77}
\newcommand{\boEnthL}{44}
\newcommand{\bhEnthR}{14}
\newcommand{\boEnthR}{9}
\newcommand{\bhEnthQ}{14}
\newcommand{\boEnthQ}{10}
\newcommand{\bhEnthX}{32}
\newcommand{\boEnthX}{16}
\newcommand{\bhFrustL}{2}
\newcommand{\boFrustL}{11}
\newcommand{\bhFrustR}{16}
\newcommand{\boFrustR}{39}
\newcommand{\bhFrustQ}{10}
\newcommand{\boFrustQ}{37}
\newcommand{\bhFrustX}{13}
\newcommand{\boFrustX}{29}
\newcommand{\bhHumorL}{1}
\newcommand{\boHumorL}{2}
\newcommand{\bhHumorR}{4}
\newcommand{\boHumorR}{6}
\newcommand{\bhHumorQ}{3}
\newcommand{\boHumorQ}{5}
\newcommand{\bhHumorX}{5}
\newcommand{\boHumorX}{6}
\newcommand{\bhProfL}{1}
\newcommand{\boProfL}{4}
\newcommand{\bhProfR}{8}
\newcommand{\boProfR}{22}
\newcommand{\bhProfQ}{10}
\newcommand{\boProfQ}{29}
\newcommand{\bhProfX}{7}
\newcommand{\boProfX}{14}
\newcommand{\bhCasualL}{19}
\newcommand{\boCasualL}{19}
\newcommand{\bhCasualR}{70}
\newcommand{\boCasualR}{75}
\newcommand{\bhCasualQ}{26}
\newcommand{\boCasualQ}{35}
\newcommand{\bhCasualX}{46}
\newcommand{\boCasualX}{52}
\newcommand{\bhFrontL}{90}
\newcommand{\boFrontL}{67}
\newcommand{\bhFrontR}{45}
\newcommand{\boFrontR}{23}
\newcommand{\bhFrontQ}{35}
\newcommand{\boFrontQ}{29}
\newcommand{\bhFrontX}{49}
\newcommand{\boFrontX}{28}
\newcommand{\bhBackL}{12}
\newcommand{\boBackL}{41}
\newcommand{\bhBackR}{59}
\newcommand{\boBackR}{75}
\newcommand{\bhBackQ}{45}
\newcommand{\boBackQ}{81}
\newcommand{\bhBackX}{33}
\newcommand{\boBackX}{56}
\newcommand{\tvMeanLR}{0.35}
\newcommand{\tvCellLR}{0.35}
\newcommand{\tvCellsLR}{19}
\newcommand{\tvRegisterLR}{0.63}
\newcommand{\tvSelfPresentationLR}{0.55}
\newcommand{\tvFramingLR}{0.57}
\newcommand{\tvProblemVsOutcomeLR}{0.53}
\newcommand{\tvIdentityDisclosureLR}{0.46}
\newcommand{\tvExpertiseDisplayLR}{0.14}
\newcommand{\tvFormalityLR}{0.51}
\newcommand{\tvDisclosureValenceLR}{0.43}
\newcommand{\tvEpistemicStanceLR}{0.35}
\newcommand{\tvDiscourseCategoryLR}{0.40}
\newcommand{\tvMeanLQ}{0.34}
\newcommand{\tvCellLQ}{0.29}
\newcommand{\tvCellsLQ}{20}
\newcommand{\tvRegisterLQ}{0.63}
\newcommand{\tvSelfPresentationLQ}{0.56}
\newcommand{\tvFramingLQ}{0.36}
\newcommand{\tvProblemVsOutcomeLQ}{0.33}
\newcommand{\tvIdentityDisclosureLQ}{0.51}
\newcommand{\tvExpertiseDisplayLQ}{0.45}
\newcommand{\tvFormalityLQ}{0.17}
\newcommand{\tvDisclosureValenceLQ}{0.40}
\newcommand{\tvEpistemicStanceLQ}{0.25}
\newcommand{\tvDiscourseCategoryLQ}{0.51}
\newcommand{\tvMeanLX}{0.25}
\newcommand{\tvCellLX}{0.23}
\newcommand{\tvCellsLX}{55}
\newcommand{\tvRegisterLX}{0.45}
\newcommand{\tvSelfPresentationLX}{0.47}
\newcommand{\tvFramingLX}{0.38}
\newcommand{\tvProblemVsOutcomeLX}{0.36}
\newcommand{\tvIdentityDisclosureLX}{0.41}
\newcommand{\tvExpertiseDisplayLX}{0.19}
\newcommand{\tvFormalityLX}{0.29}
\newcommand{\tvDisclosureValenceLX}{0.36}
\newcommand{\tvEpistemicStanceLX}{0.10}
\newcommand{\tvDiscourseCategoryLX}{0.30}
\newcommand{\tvMeanRQ}{0.21}
\newcommand{\tvCellRQ}{0.31}
\newcommand{\tvCellsRQ}{41}
\newcommand{\tvRegisterRQ}{0.24}
\newcommand{\tvSelfPresentationRQ}{0.27}
\newcommand{\tvFramingRQ}{0.28}
\newcommand{\tvProblemVsOutcomeRQ}{0.21}
\newcommand{\tvIdentityDisclosureRQ}{0.07}
\newcommand{\tvExpertiseDisplayRQ}{0.40}
\newcommand{\tvFormalityRQ}{0.43}
\newcommand{\tvDisclosureValenceRQ}{0.27}
\newcommand{\tvEpistemicStanceRQ}{0.21}
\newcommand{\tvDiscourseCategoryRQ}{0.38}
\newcommand{\tvMeanRX}{0.19}
\newcommand{\tvCellRX}{0.27}
\newcommand{\tvCellsRX}{37}
\newcommand{\tvRegisterRX}{0.22}
\newcommand{\tvSelfPresentationRX}{0.22}
\newcommand{\tvFramingRX}{0.23}
\newcommand{\tvProblemVsOutcomeRX}{0.18}
\newcommand{\tvIdentityDisclosureRX}{0.07}
\newcommand{\tvExpertiseDisplayRX}{0.15}
\newcommand{\tvFormalityRX}{0.24}
\newcommand{\tvDisclosureValenceRX}{0.30}
\newcommand{\tvEpistemicStanceRX}{0.31}
\newcommand{\tvDiscourseCategoryRX}{0.36}
\newcommand{\tvMeanQX}{0.16}
\newcommand{\tvCellQX}{0.20}
\newcommand{\tvCellsQX}{34}
\newcommand{\tvRegisterQX}{0.26}
\newcommand{\tvSelfPresentationQX}{0.12}
\newcommand{\tvFramingQX}{0.08}
\newcommand{\tvProblemVsOutcomeQX}{0.07}
\newcommand{\tvIdentityDisclosureQX}{0.10}
\newcommand{\tvExpertiseDisplayQX}{0.37}
\newcommand{\tvFormalityQX}{0.22}
\newcommand{\tvDisclosureValenceQX}{0.09}
\newcommand{\tvEpistemicStanceQX}{0.18}
\newcommand{\tvDiscourseCategoryQX}{0.44}
\newcommand{\shiftCorrLR}{0.96}
\newcommand{\shiftCorrLQ}{0.95}
\newcommand{\shiftCorrLX}{0.93}
\newcommand{\shiftCorrRQ}{0.91}
\newcommand{\shiftCorrRX}{0.86}
\newcommand{\shiftCorrQX}{0.88}
\newcommand{\shiftSameSignLR}{nine of twelve}
\newcommand{\nOpinionPosts}{11,550}
\newcommand{\nCellsMin}{19}
\newcommand{\nCellsMax}{55}
\newcommand{\bhCatNewsL}{28}
\newcommand{\bhCatNewsR}{5}
\newcommand{\bhCatNewsQ}{5}
\newcommand{\bhCatNewsX}{25}
\newcommand{\bhCatCareerL}{23}
\newcommand{\bhCatCareerR}{14}
\newcommand{\bhCatCareerQ}{4}
\newcommand{\bhCatCareerX}{6}
\newcommand{\bhCatAdviceL}{14}
\newcommand{\bhCatAdviceR}{28}
\newcommand{\bhCatAdviceQ}{57}
\newcommand{\bhCatAdviceX}{16}
\newcommand{\bhCatCraftL}{10}
\newcommand{\bhCatCraftR}{19}
\newcommand{\bhCatCraftQ}{5}
\newcommand{\bhCatCraftX}{16}
\newcommand{\bhCatWorkL}{11}
\newcommand{\bhCatWorkR}{17}
\newcommand{\bhCatWorkQ}{9}
\newcommand{\bhCatWorkX}{8}
\newcommand{\bhCatIndustryL}{10}
\newcommand{\bhCatIndustryR}{6}
\newcommand{\bhCatIndustryQ}{14}
\newcommand{\bhCatIndustryX}{19}
\newcommand{\bhCatOtherL}{5}
\newcommand{\bhCatOtherR}{11}
\newcommand{\bhCatOtherQ}{6}
\newcommand{\bhCatOtherX}{10}

\newcommand{\dpAchL}{41}
\newcommand{\dpAchX}{10}
\newcommand{\dpAchR}{7}
\newcommand{\dpAchQ}{10}
\newcommand{\dpIdentL}{79}
\newcommand{\dpIdentX}{22}
\newcommand{\dpIdentR}{16}
\newcommand{\dpIdentQ}{13}
\newcommand{\dpEndorseL}{90}
\newcommand{\dpEndorseX}{40}
\newcommand{\dpEndorseR}{26}
\newcommand{\dpEndorseQ}{44}
\newcommand{\dpEnthL}{78}
\newcommand{\dpEnthX}{22}
\newcommand{\dpEnthR}{11}
\newcommand{\dpEnthQ}{11}
\newcommand{\dpNegDisL}{3}
\newcommand{\dpNegDisX}{7}
\newcommand{\dpNegDisR}{32}
\newcommand{\dpNegDisQ}{14}
\newcommand{\dpSuppL}{1}
\newcommand{\dpSuppX}{1}
\newcommand{\dpSuppR}{20}
\newcommand{\dpSuppQ}{2}
\newcommand{\dpHedgeL}{4}
\newcommand{\dpHedgeX}{8}
\newcommand{\dpHedgeR}{37}
\newcommand{\dpHedgeQ}{25}
\newcommand{\dpPushL}{4}
\newcommand{\dpPushX}{34}
\newcommand{\dpPushR}{27}
\newcommand{\dpPushQ}{40}
\newcommand{\dpBoostL}{30}
\newcommand{\dpBoostX}{48}
\newcommand{\dpBoostR}{20}
\newcommand{\dpBoostQ}{39}
\newcommand{\dpExerL}{34}
\newcommand{\dpExerX}{33}
\newcommand{\dpExerR}{36}
\newcommand{\dpExerQ}{73}
\newcommand{\dpCasualL}{8}
\newcommand{\dpCasualX}{39}
\newcommand{\dpCasualR}{74}
\newcommand{\dpCasualQ}{28}
\newcommand{\dpCritOrgL}{0}
\newcommand{\dpCritOrgX}{0}
\newcommand{\dpCritOrgR}{5}
\newcommand{\dpCritOrgQ}{1}
\newcommand{\dpSkepL}{4}
\newcommand{\dpSkepX}{30}
\newcommand{\dpSkepR}{38}
\newcommand{\dpSkepQ}{25}
\newcommand{\dpProbL}{9}
\newcommand{\dpProbX}{50}
\newcommand{\dpProbR}{47}
\newcommand{\dpProbQ}{46}
\newcommand{\dpCtaL}{38}
\newcommand{\dpCtaX}{15}
\newcommand{\dpCtaR}{2}
\newcommand{\dpCtaQ}{3}
\newcommand{\dpPosDisL}{59}
\newcommand{\dpPosDisX}{13}
\newcommand{\dpPosDisR}{11}
\newcommand{\dpPosDisQ}{12}
\newcommand{\clAchL}{49}
\newcommand{\clAchX}{19}
\newcommand{\clAchR}{20}
\newcommand{\clAchQ}{8}
\newcommand{\clIdentL}{85}
\newcommand{\clIdentX}{37}
\newcommand{\clIdentR}{26}
\newcommand{\clIdentQ}{10}
\newcommand{\clEndorseL}{87}
\newcommand{\clEndorseX}{44}
\newcommand{\clEndorseR}{28}
\newcommand{\clEndorseQ}{42}
\newcommand{\clEnthL}{72}
\newcommand{\clEnthX}{23}
\newcommand{\clEnthR}{11}
\newcommand{\clEnthQ}{11}
\newcommand{\clNegDisL}{2}
\newcommand{\clNegDisX}{3}
\newcommand{\clNegDisR}{24}
\newcommand{\clNegDisQ}{10}
\newcommand{\clSuppL}{0}
\newcommand{\clSuppX}{1}
\newcommand{\clSuppR}{8}
\newcommand{\clSuppQ}{2}
\newcommand{\clHedgeL}{6}
\newcommand{\clHedgeX}{9}
\newcommand{\clHedgeR}{36}
\newcommand{\clHedgeQ}{24}
\newcommand{\clPushL}{6}
\newcommand{\clPushX}{23}
\newcommand{\clPushR}{51}
\newcommand{\clPushQ}{51}
\newcommand{\clBoostL}{39}
\newcommand{\clBoostX}{42}
\newcommand{\clBoostR}{31}
\newcommand{\clBoostQ}{45}
\newcommand{\clExerL}{56}
\newcommand{\clExerX}{68}
\newcommand{\clExerR}{68}
\newcommand{\clExerQ}{89}
\newcommand{\clCasualL}{2}
\newcommand{\clCasualX}{9}
\newcommand{\clCasualR}{46}
\newcommand{\clCasualQ}{18}
\newcommand{\clCritOrgL}{0}
\newcommand{\clCritOrgX}{2}
\newcommand{\clCritOrgR}{7}
\newcommand{\clCritOrgQ}{2}
\newcommand{\clSkepL}{7}
\newcommand{\clSkepX}{32}
\newcommand{\clSkepR}{49}
\newcommand{\clSkepQ}{39}
\newcommand{\clProbL}{11}
\newcommand{\clProbX}{47}
\newcommand{\clProbR}{60}
\newcommand{\clProbQ}{50}
\newcommand{\clCtaL}{51}
\newcommand{\clCtaX}{20}
\newcommand{\clCtaR}{12}
\newcommand{\clCtaQ}{2}
\newcommand{\clPosDisL}{54}
\newcommand{\clPosDisX}{14}
\newcommand{\clPosDisR}{18}
\newcommand{\clPosDisQ}{9}
\newcommand{\clNL}{555}
\newcommand{\clNX}{243}
\newcommand{\clNR}{184}
\newcommand{\clNQ}{111}
\newcommand{\clNdelta}{13}
\newcommand{\clNshared}{1}
\newcommand{\clNtotal}{1093}

\newcommand{\trNprofiles}{116}
\newcommand{\trPopAcc}{58}
\newcommand{\trPopMrr}{0.72}
\newcommand{\trPopChance}{3.4}
\newcommand{\trPopShuffled}{3}
\newcommand{\trPopAccLX}{47}
\newcommand{\trPopAccLR}{50}
\newcommand{\trPopAccLQ}{52}
\newcommand{\trPopAccXR}{66}
\newcommand{\trPopAccXQ}{66}
\newcommand{\trPopAccRQ}{69}
\newcommand{\trPlatAcc}{87}
\newcommand{\trPlatAccInferred}{83}
\newcommand{\trPlatAccL}{100}
\newcommand{\trPlatAccX}{79}
\newcommand{\trPlatAccR}{83}
\newcommand{\trPlatAccQ}{86}
\newcommand{\trCarried}{31}
\newcommand{\trCarriedLX}{28}
\newcommand{\trCarriedLR}{30}
\newcommand{\trCarriedLQ}{28}
\newcommand{\trCarriedXL}{29}
\newcommand{\trCarriedXR}{35}
\newcommand{\trCarriedXQ}{37}
\newcommand{\trCarriedRL}{27}
\newcommand{\trCarriedRX}{32}
\newcommand{\trCarriedRQ}{31}
\newcommand{\trCarriedQL}{30}
\newcommand{\trCarriedQX}{38}
\newcommand{\trCarriedQR}{33}
\newcommand{\trCarriedMin}{27}
\newcommand{\trCarriedMax}{38}
\newcommand{\trSecTopL}{Pain Points & Needs}
\newcommand{\trSecTopShareL}{38}
\newcommand{\trSecBottomL}{Organizational Leadership & Psychographic Profile}
\newcommand{\trSecBottomShareL}{20}
\newcommand{\trSecTopX}{Situational Triggers & Context}
\newcommand{\trSecTopShareX}{49}
\newcommand{\trSecBottomX}{Platform Control & Guidance Preference}
\newcommand{\trSecBottomShareX}{25}
\newcommand{\trSecTopR}{Situational Triggers & Context}
\newcommand{\trSecTopShareR}{39}
\newcommand{\trSecBottomR}{Commitment, Switching & Post-Decision Behavior}
\newcommand{\trSecBottomShareR}{25}
\newcommand{\trSecTopQ}{Situational Triggers & Context}
\newcommand{\trSecTopShareQ}{42}
\newcommand{\trSecBottomQ}{Information-Seeking & Evaluation Style}
\newcommand{\trSecBottomShareQ}{26}

\section{Analyzing Cross-Domain Differences}
\label{sec:measurement}

We use the dataset of \autoref{sec:dataset} to compare posts from
the same profession on the same subject and to characterize cross-platform
variation. Cross-platform differences may arise from three sources:
user composition, subject matter, or platform-specific conditions. We use the subpopulation definitions (\autoref{sec:practitioners})
and topic vocabulary (\autoref{sec:topics}) to compare posts within matched
profession--topic cells, reducing variation attributable to professional
composition and subject matter and allowing us to characterize residual
cross-platform differences.

\autoref{sec:platforms} compares the platforms in aggregate, averaging over
the 29 professions. \autoref{sec:divergence} then holds profession and topic
fixed and asks whether the same shift recurs in every profession.
Comparisons are made across the 29 subpopulations inside cells with at
least $m=\mMin$ posts on both sides, the threshold of
\autoref{sec:topics}; self-presentation is labeled with the codebook of
\autoref{app:codebook}, and style and traits are the layers of
\autoref{sec:layers}. One case is worked through in
\autoref{app:cases}: physicians across the four platforms, and physicians
on a single topic.

\subsection{Platform-Level Differences Across Professions}
\label{sec:platforms}

\begin{figure*}[t]
\centering
\includegraphics[width=\textwidth]{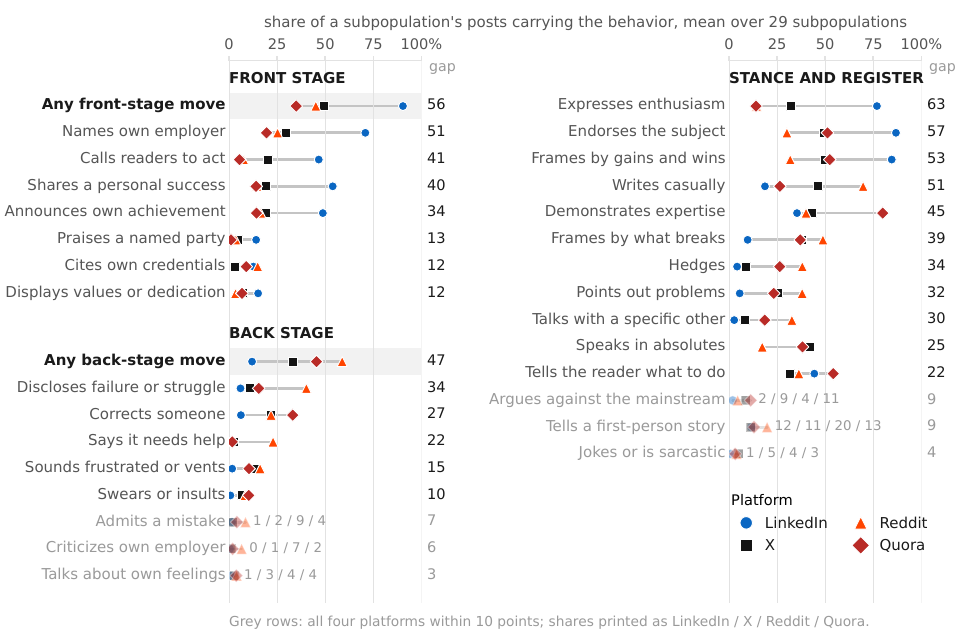}
\caption{What holds and what shifts across platforms: the 29 behaviors of
the codebook (\autoref{app:codebook}), grouped as front stage, where a writer
presents themselves to a visible professional audience, back stage, where
they disclose difficulty or ask for help, and stance and register, each group
sorted by its platform gap. A marker is the share of a subpopulation's posts
carrying the behavior on that platform, averaged over the 29 subpopulations
(\bhN{} posts, 500 per subpopulation and platform, labeled with the platform
withheld); the grey line spans the four platforms and the number at the right
is that span in points. Grey rows are within ten points on all four
platforms, so their shares are printed in the order LinkedIn / X / Reddit /
Quora; the two shaded rows are the share of posts with any front-stage or any
back-stage move. 95\% author-bootstrap intervals on the shares have
half-widths under one point and are not drawn.}
\label{fig:behavior_all}
\end{figure*}

We first examine whether professional discourse varies across platforms and
identify the dimensions of greatest variation. Specifically, we compare three
dimensions of written discourse across the 29 professions: subject matter,
self-presentation, and writing style. We read self-presentation through
Goffman's \citeyearpar{goffman1959} distinction between the \emph{front
stage}, where a writer presents themselves to a visible professional
audience, and the \emph{back stage}, where they disclose difficulty or ask
for help. \autoref{fig:behavior_all} reports every behavior of the codebook
on all four platforms.  

\paragraph{Subject.} Posts from the same profession address different
subjects across platforms. News is the largest category on both LinkedIn and
X, which pair it with hiring and with industry commentary respectively;
advice accounts for the majority of posts on Quora; and craft, tools and
workplace experience take a larger share on Reddit than on any other
platform (\autoref{tab:discourse} and \autoref{fig:discourse}). This holds
even though \mixAllFour\% of topics with at least 50 posts occur on all four
platforms.

\paragraph{Self-presentation.} We also examine how discourse varies with
platform-specific identity and visibility mechanisms. LinkedIn's emphasis on
visible names, employers and professional histories is consistent with
front-stage self-presentation, whereas Reddit's pseudonymity is more
consistent with the back stage. \bhFrontL\% of LinkedIn posts carry at least
one front-stage move: announcing an achievement, naming an employer,
endorsing the subject or expressing enthusiasm. Reddit posts instead disclose
failure or struggle (\bhNegDisR\% versus \bhNegDisL\% on LinkedIn), hedge
(\bhHedgeR\% versus \bhHedgeL\%) and ask for help (\bhSuppR\% versus
\bhSuppL\%) far more often, and express enthusiasm far less (\bhEnthR\%
versus \bhEnthL\%). Quora posts demonstrate expertise rather than claiming it
(\bhExerQ\% of posts, nearly twice the share on any other platform) and
correct other writers most often (\bhPushQ\%). X posts speak in absolutes
most often, though by a narrow margin over LinkedIn (\bhBoostX\% versus
\bhBoostL\%).

\paragraph{Style.} Writing style also varies across platforms. From
function-word, punctuation and surface-count features alone, a classifier
identifies the platform of posts from held-out authors within matched cells
with accuracy of \accStyMin{} to \accStyMax{} (chance $=0.5$;
\autoref{tab:c2st}), and reaches \accClnMin{} to \accClnMax{} on cleaned
text. Within the \nFeat{} stylometric features of \autoref{sec:layers},
Burrows' Delta over the most frequent words places LinkedIn closest to X and
furthest from Quora and Reddit (\autoref{fig:style}). Behavioral differences
are greatest between LinkedIn and Reddit (\autoref{tab:robust}).

\subsection{The Same Shift in Every Profession}
\label{sec:divergence}

We now hold the subpopulation and topic fixed, studying how the same profession's discourse differs across platforms. To assess whether these shifts recur across
professions, we compare profession-level profiles of changes in the twelve
behaviors with the largest platform gaps and assess the consistency of
change directions across all 29 professions.

\paragraph{Shared shifts across professions.} Behavioral shifts between
platforms are highly consistent across professions: for LinkedIn--Reddit,
change directions agree across all 29 professions on \shiftSameSignLR{}
behaviors. The Pearson correlation between profession-level shift profiles is
\shiftCorrLR{} for this comparison, and the minimum across the six platform
pairs is \shiftCorrRX{} (\autoref{tab:robust}).

\paragraph{Robustness to post format.} Self-presentation differences persist
when the comparison is restricted to opinions. Across \nOpinionPosts{}
opinion posts, endorsement is more frequent on LinkedIn than Reddit
(\boEndorseL\% versus \boEndorseR\%), whereas hedging is more frequent
on Reddit (\boHedgeR\% versus \boHedgeL\% on LinkedIn;
\autoref{tab:opinion}).

\paragraph{Subpopulations across platforms.} Across the seven occupational
domains, the relative prevalence of subjects and behaviors varies by
platform within the same profession, with recurring patterns across
professions. For physicians and lawyers, prominent features include
professional milestones and affiliations on LinkedIn, disclosures of
difficulties on Reddit, and demonstrated expertise on Quora
(\autoref{tab:subpops}). Despite these differences,
professional concerns remain consistent: all 29 subpopulations have 4--9
themes shared across their four trait profiles. These include patient
outcomes for physicians and evidence before adoption for CTOs
(\autoref{tab:subpops}; \autoref{app:traits}). \autoref{app:cases} works one
case through in full: physicians across the four platforms, and physicians on
the single topic \emph{AI in clinical care}, where the same evaluative lenses
appear on every platform and only the behavior changes.

\begin{figure*}[t]
    \centering
    \includegraphics[width=1\linewidth]{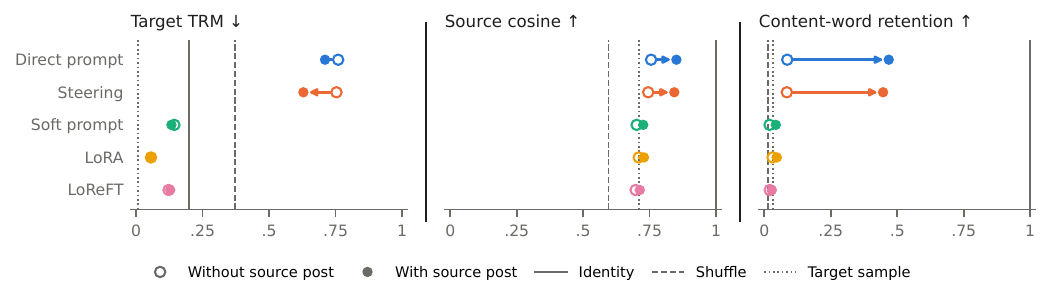}
    \caption{Transfer-function comparison for LinkedIn-to-Reddit generation on the two held-out subpopulations (4 test cells). Each row is a method's mean over its training variants.}
    \label{fig:all-methods-results}
    \vspace{-1em}
\end{figure*}

\section{Cross-Domain Transfer} 
\label{sec:transfer}
\label{sec:transfer_definition}

Cross-domain transfer addresses a practical limitation of behavioral simulation: observations of a subpopulation may be abundant in one setting but sparse or unavailable in the setting we wish to simulate. For example, a researcher may have extensive observations of physicians discussing AI on LinkedIn but limited data on how they discuss the same topic on Reddit. Transferring between these settings could support simulations of under-observed communities and exploratory evaluation of systems intended for a different platform. Simply reusing source-platform behavior, however, risks carrying over patterns of framing and self-presentation that do not match the target setting. \DATANAME{} enables us to investigate whether these regularities support transfer by providing observations of the same subpopulations across four platforms, organized into matched subpopulation--topic cells and augmented with shared aspect vocabularies. This structure allows us to learn cross-platform mappings, or ``transfer functions'' from subpopulations observed on both platforms, then test whether they generalize to held-out subpopulations using source-platform observations for generation and authentic target-platform posts for evaluation.

Formally, we define a transfer function which is a generative distribution for posts from a target platform $(\text{tgt})$ given a context $\mathcal{C}$:

\begin{equation}
    \hat{x}^{\mathrm{(tgt)}} \sim p_{\theta}(\mathcal{C})
\end{equation}

We define four transfer variants in which the context $\mathcal{C}$ changes. Contexts could consist of different potential pieces of information, including an audience $\mathcal{A}$, domain $d$, topic $t$, source post $x^{\mathrm{(src)}}$, aspect $a$, and trait $tr$. \noindent \texttt{target\_lm} conditions training on
$\mathcal{C}=(\mathcal{A},d,t)$; the \texttt{\_paired},
\texttt{\_aspect}, and \texttt{\_trait} variants additionally
condition on $x^{\mathrm{(src)}}$, $(x^{\mathrm{(src)}},a)$,
and $(x^{\mathrm{(src)}},tr)$, respectively. Ideally, the generated posts should preserve the content of the source post while matching the distribution of authentic target-platform posts from the same audience and topic.

\begin{figure*}[t]
\centering
\includegraphics[width=\textwidth]{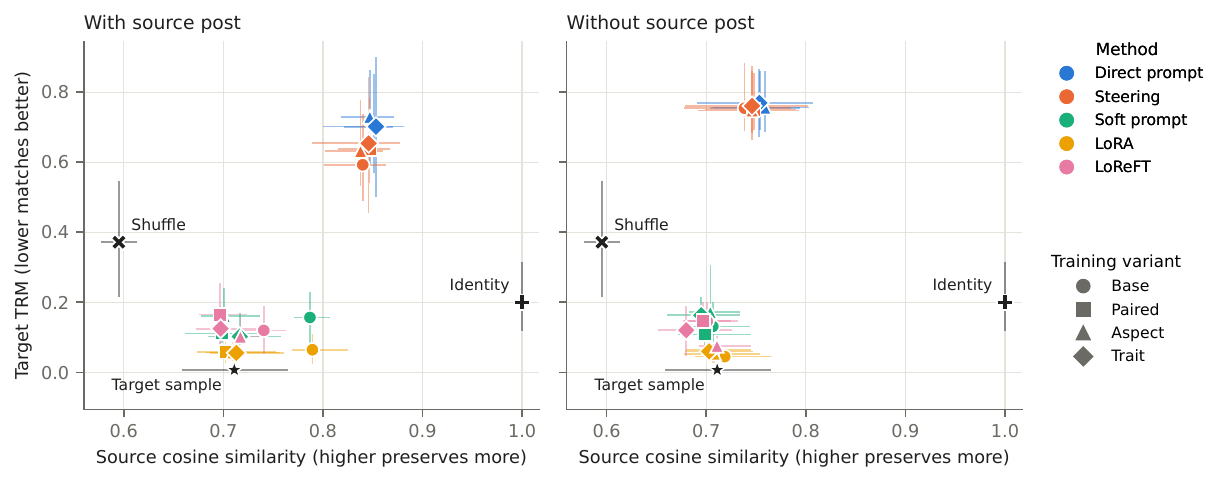}
\caption{Target TRM against source cosine similarity for LinkedIn-to-Reddit transfer on the two held-out subpopulations (4 test cells). Color indicates the method and marker shape the training variant.}
\label{fig:tradeoff_pilot}
\vspace{-1em}
\end{figure*}

\begin{figure*}[t]
\centering
\includegraphics[width=\textwidth]{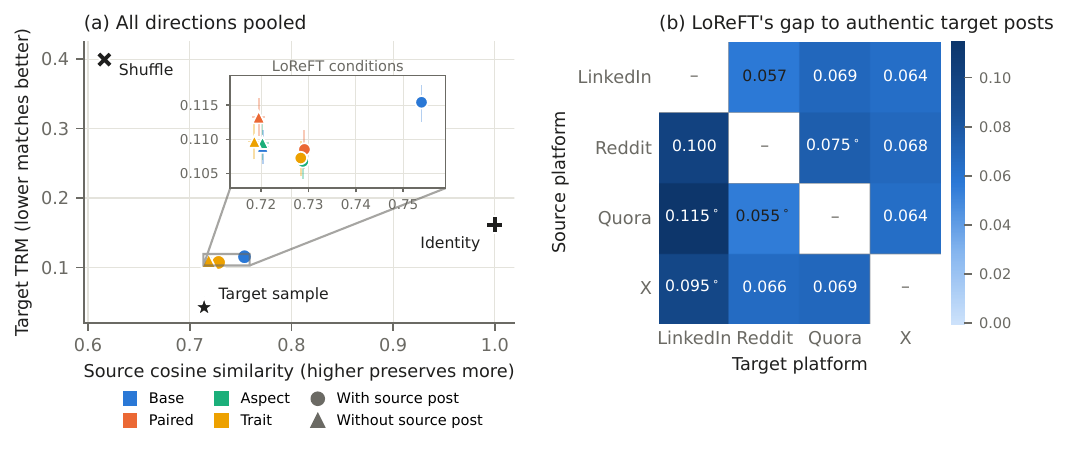}
\caption{LoReFT on the full four-platform corpus, six held-out subpopulations. (a) Target TRM against source cosine similarity. (b) For each source and target platform, the target TRM of LoReFT's outputs (Base variant, with the source post) minus the target TRM of Target sample.}
\vspace{-1em}
\label{fig:scale}
\end{figure*}

\subsection{Transfer Methods}
\label{sec:transfer_architectures}

The variants above specify what information the transfer function receives.
We compare methods that use this information at different points in generation below. Exact prompts in \autoref{app:transfer-function-prompts}.

\paragraph{Controls.}  We use three control methods: \textit{Identity}, where the source post remains unchanged, \textit{Target Sample}, where we sample an authentic target-platform post from the corresponding cell and \textit{Shuffle Control}  where we sample an authentic target-platform post from a different topic cell.

\paragraph{Direct prompting.} 
We use zero-shot prompting, where only the audience, topic, platforms, and source post are provided.

\paragraph{Model adaptation.}
With the base-model weights frozen, we learn continuous input embeddings for soft prompt tuning \citep{lester2021powerscaleparameterefficientprompt}, low-rank weight updates for low-rank adaptation (LoRA) \citep{hu2021loralowrankadaptationlarge}, and low-rank interventions in the residual stream for low-rank representation fine-tuning (LoReFT) \citep{wu2024reftrepresentationfinetuninglanguage}. For additive activation steering \citep{turner2024steeringlanguagemodelsactivation}, we estimate the difference between mean target- and source-platform activations from authentic training posts and add this direction at selected transformer layers during generation. The shared model configuration, training objectives, and method-specific implementation details are given in \autoref{app:transfer-function-training-details}.

\subsection{Results}
\label{sec:transfer_results}
\label{sec:method_comparison}
\label{sec:scale}

There is no one-to-one correspondence between authentic source-platform posts and authentic target-platform posts. We therefore evaluate target-platform matching by comparing pools of generated and authentic target-platform posts within each subpopulation--topic cell, using the Triangle-Rank Metric (TRM) \cite{chan2024distribution}, a metric similar to MAUVE scores \cite{pillutla2021mauve} for conditional generation tasks, where lower values indicate a closer match. During training, a source post is drawn at random from the same subpopulation and topic on another platform. During inference, each output is generated from a held-out source post, supplied to the model or withheld, and source preservation is measured as the output's cosine similarity to that post and the fraction of its content words retained. All embedding-based results use cosine distance in the 512-dimensional EmbeddingGemma-300M space \citep{vera2025embeddinggemmapowerfullightweighttext}.

\paragraph{Which methods balance target matching and source preservation?} We compare all methods on LinkedIn-to-Reddit transfer using a 960-post subset of six subpopulations, four used for training and two held out for testing, with two topics each. Every method is run under all four training variants and generates four candidates per source post. In practical applications of transfer functions, a source post may not always be available when generating for a new platform, so we evaluate every method both with and without the source post at inference. Sampling, training, and selection details are in \autoref{app:method-comparison}.

\autoref{fig:all-methods-results} and \autoref{fig:tradeoff_pilot} show how well different methods are able to match the target distribution and preserve the source post. With the source post, LoRA reduces target TRM by 70\% relative to Identity. Soft prompt tuning, LoRA, and LoReFT match authentic Reddit posts more closely than direct prompting and steering in every variant and inference condition. However, most of their outputs are no closer to the source post than the target sample. Direct prompting and steering retain more source post content, but their outputs are further from authentic Reddit posts than the unchanged LinkedIn post (\autoref{tab:method_comparison}).

\paragraph{Do these methods scale?} We next train LoReFT on a larger subset of the four-platform corpus. We randomly draw 75,000 posts from the corpus, balanced across subpopulations and platforms, and split the 29 drawn subpopulations into 23 used for training and six held out entirely. We train one adapter per variant on posts from all four platforms and test it on every pair of source and target platforms. Because the 75,000-post sample contains few target posts for some held-out cells, we draw the evaluation references from the full corpus, using up to 256 posts per cell. Training and selection settings match the previous experiment.

\autoref{fig:scale} shows that the pattern holds at scale and on held-out subpopulations. Detailed values are in \autoref{tab:scale}. LoReFT matches the target distribution more closely than Identity and Shuffle, yet stays only slightly closer to the source post than the target sample. Across directions, its outputs are never further from the target than the unchanged source post, and the gap to authentic posts is largest when the target platform is LinkedIn (\autoref{fig:scale}b).

\paragraph{How does supplied context affect transfer performance?} For the trained methods, supplying the source post raises source similarity by a small amount. In the four-platform experiment, with the source post supplied, the Paired, Aspect, and Trait variants match the target more closely than Base and are indistinguishable from one another. All share the same training source post, so the gain likely comes from training with a source post, not from aspects or traits. The generated posts also stay less similar to the source, possibly because the training pairs share topics but are not rewrites.

\paragraph{Where does the transfer function fail?} Transfer performance is similar across held-out subpopulations, with the largest gap from authentic target posts occurring when LinkedIn is the target. For transfer from X to LinkedIn in every variant, and from Quora to LinkedIn for Base with the source post, the outputs are no closer to authentic LinkedIn posts than the unchanged source.

\section{Conclusion}

We introduce \DATANAME, a dataset linking 29 professional subpopulations across four platforms, with shared vocabularies to understand how differently they discuss a topic using their traits, aspect usage, and style. Our analysis shows that core professional concerns persist across platforms, while self-presentation, framing, and writing style vary systematically, with similar shifts across subpopulations. We explored cross-platform transfer as a practical application, showing that learned transfer functions better approximate target-platform behavior, but existing methods struggle to preserve source content while matching target distributions. Studying the same subpopulation across platforms moves simulation toward holistic behavioral coverage, important for user research, product development, and social science. CROPS aims to support simulators to generalize beyond a single platform.

\section*{Limitations}
Our cross-platform comparisons are observational and do not identify causal effects of platform design. Matching by profession and topic reduces variation in measured composition and subject matter, but platform use and posting remain self-selected. Differences in user characteristics, audiences, and communicative contexts may therefore contribute to the reported contrasts. Moreover, the cells align professional groups without linking the same individuals across platforms. Shared directions of change consequently describe aggregate discourse patterns and cannot establish how a particular practitioner would behave after moving to another platform.

The corpus is also conditional on public expression and observable professional identity. Practitioner identification requires either declared occupational information or sufficient evidence in posting activity (\autoref{sec:practitioners}), so the observations cannot represent practitioners who remain silent, communicate privately, or do not reveal their occupation. The human checks of \autoref{app:human-eval} were run by four internal annotators on 50 to 70 items each, so their estimates carry wide confidence intervals, and they judge the pipeline's own output: they bound precision, not recall. Self-presentation further limits inference from the recorded text: an expressed concern need not be a stable disposition, and an unexpressed trait need not be absent. Accordingly, consistency across trait profiles supports claims about recurring expressions of professional identity, without establishing psychological stability or offline behavior.

Topic matching imposes a further boundary on interpretation. Within-cell analyses characterize how discourse differs when a profession discusses a shared subject; they do not capture the full contribution of differences in which subjects are discussed or whether discussion occurs at all. These participation and topic-selection patterns may themselves be associated with platform-specific conditions. Consequently, results for shared cells describe variation conditional on topical overlap and should be interpreted alongside the broader differences in subject matter reported in \autoref{sec:measurement}.

The transfer benchmark has no observed counterpart showing how the author of a source post would express the same content on the target platform (\autoref{sec:transfer}). It therefore evaluates generated and authentic posts as distributions within matched cells. Different source--target mappings can yield the same target distribution, so distributional agreement does not determine whether an individual output preserves the source's meaning or viewpoint. Source-similarity measures assess content preservation but cannot resolve which target expression a particular author would have produced. This ambiguity is inherent to transfer from unpaired observations.

Finally, the simulation task concerns individual posts under observed platform conditions. It does not model reciprocal interaction, social networks, or changes in behavior after exposure to generated content. Generalization to held-out professions consequently tests transfer among observed platforms, without establishing how populations would respond to new platform rules, interventions, or changes in community norms. Such responses require evidence about behavioral dynamics and feedback that is outside the static post-generation formulation.

\section*{Acknowledgments}

Authors, as part of their affiliation with UC Berkeley, were supported in part by the National Science Foundation, US Department of War, and/or the Berkeley Artificial Intelligence Research (BAIR) industrial alliance program. This material is based upon work supported by the Defense Advanced Research Projects Agency and the Air Force Research Laboratory, contract number(s): FA8650-23-C-7316. Any opinions, findings and conclusions, or recommendations expressed in this material are those of the author(s) and do not necessarily reflect the views of AFRL or DARPA.

\bibliography{custom}

\clearpage
\appendix
\renewcommand{\thefigure}{\thesection.\arabic{figure}}
\renewcommand{\thetable}{\thesection.\arabic{table}}

\makeatletter
\@addtoreset{figure}{section}
\@addtoreset{table}{section}
\makeatother

\section*{Appendix}

The appendix is organized as follows:
\begin{itemize}[noitemsep,topsep=2pt]
    \item \autoref{app:subpops} discusses subpopulation construction, including occupational domains, qualification rubrics, and practitioner identification on each platform.
    \item \autoref{app:practitioner-id} provides prompt templates for practitioner identification and activity summaries, with references to subreddit and job-title lists.
    \item \autoref{app:topic-construction} describes the embedding and label-normalization procedures used to construct the shared topic vocabulary.
    \item \autoref{app:human-eval} reports the human checks of topic assignment, aspect naming, and practitioner qualification.
    \item \autoref{app:transfer-function} gives details of the transfer-function prompts, training settings, and evaluation procedures, along with supplementary results for both experiments.
    \item \autoref{app:trait-extraction} describes how the trait profiles are built and shows one released profile pair.
    \item \autoref{app:s4} presents supplementary cross-platform analyses and describes the behavioral codebook, label-validation procedures, trait alignment, and aspect vocabularies.
    \item \autoref{app:robust} summarizes robustness checks for platform classification and divergence, along with filtering rules and cell-coverage statistics.
    \item \autoref{app:ai} discloses the use of AI in the preparation of this manuscript.
    \item \autoref{app:artifact-use} discusses artifact licenses, intended research uses, and source access conditions.
    \item \autoref{app:risks} discusses potential risks of the dataset and transfer models.
\end{itemize}

\section{Subpopulation Construction}
\label{app:subpops}

This appendix gives the full procedure behind \autoref{sec:practitioners}: how
the 29 subpopulations and seven domains were defined, how each
subpopulation's description and qualification rubric were written, and how
candidate practitioners were identified on each platform. Prompt templates
for every LLM step are in \autoref{app:practitioner-id}.

\subsection{Subpopulations and Domains}
\label{app:subpop-list}

\autoref{tab:subpopulations} lists the 29 subpopulations by domain with
their post counts on each platform.
\begin{table*}[t]
\centering\footnotesize
\setlength{\tabcolsep}{5pt}
\begin{tabular}{@{}llrrrrrr@{}}
\toprule
Domain & Subpopulation & LinkedIn & X & Reddit & Quora & All posts & Cells \\
\midrule
Business & E-commerce merchant & 7,866 & 66,494 & 46,581 & 46,281 & 167,222 & 36 \\
 & Restaurant owner & 15,864 & 63,014 & 36,625 & 31,698 & 147,201 & 44 \\
 & Startup founder & 220,873 & 69,762 & 89,755 & 41,277 & 421,667 & 237 \\
 & Venture capitalist & 18,572 & 42,365 & 63,122 & 13,349 & 137,408 & 34 \\
Education & Instructional designer & 15,500 & 52,257 & 38,659 & 22,181 & 128,597 & 52 \\
 & K-12 teacher & 7,213 & 64,220 & 44,068 & 54,885 & 170,386 & 41 \\
 & Professor & 5,468 & 73,849 & 40,514 & 49,912 & 169,743 & 28 \\
 & Teaching or research assistant & 22,958 & 51,013 & 29,129 & 11,257 & 114,357 & 35 \\
Finance & Accountant (CPA) & 4,003 & 64,855 & 17,753 & 43,180 & 129,791 & 9 \\
 & B2B sales & 21,436 & 53,050 & 37,978 & 29,070 & 141,534 & 48 \\
 & Financial advisor & 31,463 & 57,168 & 43,366 & 30,702 & 162,699 & 83 \\
 & Real estate agent & 1,992 & 30,996 & 25,833 & 21,867 & 80,688 & 10 \\
Healthcare & Dermatologist & 4,616 & 34,711 & 37,313 & 37,115 & 113,755 & 14 \\
 & Family caregiver & 5,669 & 15,528 & 19,807 & 20,108 & 61,112 & 11 \\
 & Physician & 23,342 & 29,983 & 64,015 & 98,125 & 215,465 & 69 \\
 & Registered nurse & 11,315 & 63,268 & 37,512 & 39,568 & 151,663 & 45 \\
 & Therapist & 6,238 & 55,911 & 37,391 & 40,873 & 140,413 & 35 \\
Marketing & Content creator & 7,404 & 67,159 & 44,037 & 54,290 & 172,890 & 49 \\
 & Growth marketer & 7,509 & 39,157 & 26,397 & 35,679 & 108,742 & 35 \\
 & Marketing manager & 20,837 & 76,388 & 64,343 & 31,015 & 192,583 & 48 \\
 & Social media manager & 2,481 & 54,144 & 24,711 & 2,676 & 84,012 & 3 \\
Services & First responder & 2,498 & 58,405 & 39,040 & 64,843 & 164,786 & 5 \\
 & Lawyer & 4,960 & 64,880 & 33,644 & 49,730 & 153,214 & 10 \\
Technology & Business analyst & 2,463 & 65,933 & 38,800 & 8,412 & 115,608 & 5 \\
 & CTO & 25,945 & 67,049 & 44,883 & 49,459 & 187,336 & 96 \\
 & Full-stack engineer & 11,735 & 55,452 & 47,215 & 34,434 & 148,836 & 44 \\
 & ML engineer & 7,733 & 57,492 & 48,385 & 12,353 & 125,963 & 14 \\
 & Product manager & 25,764 & 29,101 & 62,211 & 52,275 & 169,351 & 69 \\
 & UX designer & 45,226 & 30,485 & 86,338 & 17,351 & 179,400 & 90 \\
\midrule
\multicolumn{2}{@{}l}{All} & & & & & 4,456,422 & 1299 \\
\bottomrule
\end{tabular}
\caption{The 29 subpopulations by occupational domain: posts (including comments) in each platform-specific sample after cleaning, the total, and the number of (subpopulation, topic) cells with at least $m=25$ posts on every platform. "Teaching or research assistant" is the TA/RA subpopulation.}
\label{tab:subpopulations}
\end{table*}

The seven domains are Technology and Engineering, Education and EdTech,
Finance and Investing, Business and Entrepreneurship, Professional Services,
Marketing and Growth, and Healthcare. A domain groups subpopulations by the author's
occupation, not by post content; assignments follow the U.S. Department of
Labor's O*NET occupational classification \citep{onet-soc}, relabeled for
readability. Domains stratify topic modeling (\autoref{sec:topics}) and the sampling of
the human checks (\autoref{app:human-eval}); no modeling step depends on
them.

Subpopulations were selected on three criteria. First, a substantial
presence on at least two platforms, with enough discourse to support
cross-platform comparison. Second, spread across domains with distinct
concerns and rhetorical norms, so that platform-conditioned variation can be
tested across professional cultures rather than within one. Third, variation
in how directly professional identity is expressed in language, from roles
recoverable from technical vocabulary, such as ML engineers, to roles defined
mainly by organizational position, such as CTOs. Coverage is uneven by
design: some subpopulations are thin on particular platforms
(\autoref{tab:subpopulations}), and such absences are treated as observations
about where professional identity is performed rather than as missing data.

\subsection{Descriptions and Qualification Rubrics}
\label{app:subpop-descriptions}

For each subpopulation we author a structured natural-language description
of its members, drafted with an LLM and edited by hand, and held constant
across platforms. The description names the profession and the professional
concerns its members publicly engage with; for UX designers, for example,
design tools and the organizational reality of design work. These concerns
are named at the level of the professional domain, not at the level of the
4,536 canonical topics induced in \autoref{sec:topics}, so that the
description constrains who is retrieved without pre-selecting the topics on
which platform-specific samples are compared. The descriptions are available in the repository (\autoref{app:artifact-release}).

An LLM call converts each description into a \textit{qualification rubric}
(prompt in \autoref{app:rubric-generation}). The rubric states the
\textit{audience purpose}, a definition of the \textit{target population} and
its \textit{decision context}; 6 to 10 \textit{useful signal categories}, each an evidence bucket
with a definition, a rationale, example signals and a coverage target of 5 to
30 signals; guidance for each of four relevance classes (directly useful,
adjacent, general context only, noise); anti-over-inference rules, which
prevent generic signals from being read as decision-relevant; and 6 to 12
candidate segmentation dimensions along which the profession might be split.
One rubric is generated per subpopulation and shared across its Reddit, Quora
and X samples; LinkedIn does not use a rubric.

\subsection{Identification by Platform}
\label{app:identification}

Each platform exposes a different identity signal, so identification is
platform-specific; the description and rubric are shared and only the
retrieval and qualification steps differ.

\paragraph{LinkedIn.} Membership is established by attribute match. We
retrieve profiles whose current job title falls within a hand-specified list
drawn from the People Data Labs job-title taxonomy
\citep{peopledatalabs2024}, using Parallel.ai FindAll (title lists are released with the
dataset, \autoref{app:seed-lists}). Title match directly operationalizes who the
person is; no post-level classification is applied. An LLM summary of each
profile's posts is generated for downstream use (prompt in
\autoref{app:linkedin-summary}) and plays no role in selection.

\paragraph{Reddit.} Candidate communities are the union of hand-curated
subreddits whose membership consists of target practitioners and subreddits
returned by Parallel.ai agentic search over the subpopulation description,
which reads posts and comments in each candidate subreddit and returns a
verified list (subreddit lists are released with the dataset,
\autoref{app:seed-lists}). Authors
are sampled per community and their full Reddit histories retrieved,
including activity outside the discovery communities. A \textit{signal
classification} step (prompt in \autoref{app:signal-classification})
evaluates each post or comment against the rubric and assigns a relevance
class, a usefulness score in $[0,1]$, a confidence score and the evidence
categories it supports. A \textit{profile qualification} step (prompt in
\autoref{app:profile-qualification}) then synthesizes the classified
signals of each author into a behavioral portrait
and decides whether the author is a member of the profession rather than
someone who writes about it, recording the decision and its reason with the
profile.

\paragraph{Quora.} Discovery is question-first. The rubric generates one
practitioner-phrased search query per evidence category; answerers of
matching questions are candidates and their full answer histories are
retrieved. Signal classification uses Quora-specific rules: answer length is
not evidence, first-person experience outranks third-person advice,
promotional answers are uninformative regardless of topic fit, a stated
credential is a claim rather than evidence, and the question is context only
and does not credit the author with its relevance. Profile qualification
follows the Reddit procedure.

\paragraph{X.} Discovery is keyword-first. The rubric generates one search
term per evidence category; matching authors' full tweet histories are
retrieved. Signal classification uses X-specific rules: a single sentence
stating a preference or experience is directly useful, verbatim retweets
carry no author evidence, replies are judged on the author's added text only,
and hashtag-only, emoji-only and one-word replies, promotional threads and
engagement bait are noise. Profile qualification follows the Reddit
procedure.

The asymmetry is deliberate. LinkedIn exposes identity as a declared
attribute; Reddit, Quora and X expose it only through what people write.
Applying one platform's identification convention to the others would import
that platform's biases into every platform-specific sample.

\paragraph{Models.} The practitioner pipeline (description drafting, rubric
generation, signal classification, profile summarization and qualification,
and trait generation) runs on \texttt{claude-sonnet-4-6}. Retrieval on all
four platforms uses Parallel.ai (FindAll for LinkedIn profiles, agentic search
for Reddit communities). Topic naming uses \texttt{claude-sonnet-5-5} and
topic normalization \texttt{claude-sonnet-4-6}
(\autoref{app:topic-construction}); aspect vocabularies are induced with
\texttt{gpt-5.6-terra} and scored with \texttt{gpt-5.6-luna}
(\autoref{app:aspects}); the behavioral codebook and the trait alignment of
\autoref{sec:measurement} use \texttt{gpt-5.6-luna}.

\subsection{Corpus Cleaning}
\label{app:filters}

This subsection details the corpus filtering described in \autoref{sec:practitioners}.
Every qualified practitioner's retrievable posts and comments are pooled
(6,541,653 rows) and passed through fifteen rule-based filters in a fixed
order; a row removed by one filter is not counted by a later one. The filters
are: (1) bot and automoderator text; (2) URL-only items (under ten characters
once links are stripped); (3) items under ten words; (4) non-English text by
FastText language identification; (5) milestone boilerplate (short
non-comment posts matching anniversary, promotion and certification
templates); (6) organizational posts (company-page items on LinkedIn);
(7) exact duplicates by normalized text hash; (8) near duplicates by the
first 100 normalized characters; (9) link-title items (a URL with under 40
characters of text); (10) engagement-only replies (15 words or fewer matching
thanks, congratulations and agreement templates); (11) job postings (under
200 words matching hiring templates); (12) posts from a blocked list of
subreddits; (13) deleted or removed Reddit items; (14) spam templates (under
100 words); and (15) repetitive text by the Gopher repetition heuristics. The
cleaned corpus holds 4,456,422 rows, 68.1\% of the input. Filter rules and
pattern lists are in \texttt{preprocessing\_comprehensive.py} in the release.
Additional filters used for the stylometric, classifier and divergence
analyses are described in \autoref{app:robust}.

\subsection{Dataset Particulars}
\label{app:particulars}

The release consists of the corpus table, the canonical topic map, the three
behavioral layers (traits, aspects, style), the behavioral labels of
\autoref{sec:measurement} and the trait alignment of \autoref{app:traits}.
\autoref{tab:release-files} lists the files with the unit of each and the
keys that join them; every derived file joins back to the corpus table on
\texttt{post\_id}, on the subpopulation name and platform, or on the
canonical topic. Tables~\ref{tab:schema-corpus} to~\ref{tab:schema-labels}
give the fields of each file and \autoref{tab:schema-style} the stylometric
feature families.

\newcolumntype{F}{>{\raggedright\arraybackslash\ttfamily}p{0.27\textwidth}}
\newcolumntype{T}{>{\raggedright\arraybackslash}p{0.10\textwidth}}
\newcolumntype{D}{>{\raggedright\arraybackslash}p{0.56\textwidth}}
\newcommand{\schemagroup}[1]{\multicolumn{3}{@{}l}{\emph{#1}} \\}

\begin{table*}[t]
\centering\footnotesize
\setlength{\tabcolsep}{4pt}
\begin{tabular}{@{}>{\raggedright\arraybackslash}p{0.30\textwidth}>{\raggedright\arraybackslash}p{0.06\textwidth}>{\raggedright\arraybackslash}p{0.22\textwidth}>{\raggedleft\arraybackslash}p{0.10\textwidth}>{\raggedright\arraybackslash}p{0.24\textwidth}@{}}
\toprule
File & Format & One row or record per & Count & Joins on \\
\midrule
\texttt{final\_\allowbreak{}dataset\_\allowbreak{}v4.csv} (\autoref{tab:schema-corpus}) & CSV & post or comment & 4,456,422 & \texttt{post\_id}; \texttt{profile\_id}; \texttt{audience\_type}, \texttt{platform}; \texttt{domain}, \texttt{canonical\_topic} \\
\texttt{canonical\_\allowbreak{}topic\_\allowbreak{}map\_\allowbreak{}v4.json} (\autoref{tab:schema-traits}) & JSON & BERTopic cluster & 4,549 (4,536 topics) & \texttt{domain}, \texttt{cluster\_id} \\
\texttt{traits/\allowbreak{}\{slug\}.json} (\autoref{tab:schema-traits}) & JSON & subpopulation and platform & 116 & \texttt{slug} \\
\texttt{s4\_\allowbreak{}tables/\allowbreak{}trait\_\allowbreak{}alignment.json} (\autoref{tab:schema-traits}) & JSON & subpopulation & 29 & \texttt{audience\_type} \\
\texttt{aspects\_\allowbreak{}v4/\allowbreak{}by\_\allowbreak{}domain}, \texttt{by\_\allowbreak{}audience}, \texttt{by\_\allowbreak{}topic}, \texttt{by\_\allowbreak{}audience\_\allowbreak{}topic} (\autoref{tab:schema-aspects}) & JSON & domain, subpopulation, topic or cell & 7, 29, 4,536, 12,532 & \texttt{domain}; \texttt{audience\_type}; \texttt{canonical\_topic} \\
\texttt{aspects\_\allowbreak{}v4/\allowbreak{}vocabulary\_\allowbreak{}payload\_\allowbreak{}v4.json} (\autoref{tab:schema-aspects}) & JSON & all four levels in one file & 1 & as above \\
\texttt{aspects\_\allowbreak{}v4/\allowbreak{}pass3\_\allowbreak{}audience\_\allowbreak{}attributions\_\allowbreak{}v4.csv} (\autoref{tab:schema-aspects}) & CSV & scored post & 1,105,146 & \texttt{post\_id} \\
\texttt{stylo\_\allowbreak{}deltas.json} (\autoref{tab:schema-labels}, \autoref{tab:schema-style}) & JSON & subpopulation and platform pair & 174 pairs, 348 directions & \texttt{audience\_type}, \texttt{platform} \\
\texttt{posttype\_\allowbreak{}v4/\allowbreak{}posttype\_\allowbreak{}sample\_\allowbreak{}key.csv} (\autoref{tab:schema-labels}) & CSV & labeled post & 58,000 & \texttt{sample\_id}, \texttt{post\_id} \\
\texttt{posttype\_\allowbreak{}v4/\allowbreak{}posttype\_\allowbreak{}labels\_\allowbreak{}wide\_\allowbreak{}v2.csv}, \texttt{posttype\_\allowbreak{}labels\_\allowbreak{}wide.csv} (\autoref{tab:schema-labels}) & CSV & labeled post & 58,000 each & \texttt{sample\_id} \\
\texttt{behaviour\_\allowbreak{}codebook\_\allowbreak{}v2.md}, \texttt{behaviour\_\allowbreak{}schema\_\allowbreak{}v2.json} & text, JSON & codebook and its value sets & & \\
\bottomrule
\end{tabular}
\caption{Files in the release, the unit of each, and the keys that join them.}
\label{tab:release-files}
\end{table*}

\begin{table*}[t]
\centering\footnotesize
\setlength{\tabcolsep}{4pt}
\begin{tabular}{@{}FTD@{}}
\toprule
\normalfont Field & Type & Description \\
\midrule
post\_id & string & Platform-native identifier of the post; join key. \\
audience\_room\_name & string & Subpopulation and platform of the sample the post came from. \\
audience\_type & string & Subpopulation (29 values; \autoref{tab:subpopulations}). \\
platform & string & \texttt{linkedin}, \texttt{reddit}, \texttt{quora} or \texttt{twitter}. \\
profile\_id & string & Author identifier, stable across the author's posts. \\
post\_text & string & Post or comment text as collected. \\
post\_date & string & ISO 8601 timestamp. \\
post\_url & string & Source URL. \\
post\_type & string & \texttt{post} or \texttt{comment}. \\
domain & string & Occupational domain (7 values). \\
corpus\_source & string & Build version the row entered in (\texttt{v4}). \\
slug & string & File-name form of \texttt{audience\_room\_name}; names the trait file. \\
canonical\_topic & string & Canonical topic after normalization; with \texttt{domain}, one of the 4,536 topics. \\
cluster\_id & integer & BERTopic cluster within the domain (\autoref{app:topic-construction}); key into the topic map. \\
n\_platforms & integer & Platforms (1 to 4) on which the post's (subpopulation, topic) cell has posts. \\
is\_bilateral, is\_trilateral, is\_quadrilateral & boolean & Whether the cell has posts on at least 2, 3 or all 4 platforms. \\
platform\_li\_count, platform\_rd\_count, platform\_qu\_count, platform\_tw\_count & number & Posts of the cell on LinkedIn, Reddit, Quora and X (integer values stored as floats). \\
\bottomrule
\end{tabular}
\caption{Corpus table (\texttt{final\_dataset\_v4.csv}): one row per post, 4,456,422 rows, 22 columns, in file order.}
\label{tab:schema-corpus}
\end{table*}

\begin{table*}[t]
\centering\footnotesize
\setlength{\tabcolsep}{4pt}
\begin{tabular}{@{}FTD@{}}
\toprule
\normalfont Field & Type & Description \\
\midrule
\schemagroup{Canonical topic map (\texttt{canonical\_topic\_map\_v4.json}: domain $\to$ cluster id $\to$ record; 4,549 records)}
domain & string & Occupational domain, repeated from the key. \\
source\_name & string & The LLM-assigned cluster name. \\
canonical\_topic & string & The topic the cluster resolves to after normalization; 4,536 distinct (domain, topic) pairs, 4,270 distinct labels. \\
merged & boolean & Whether the cluster was merged into another's canonical topic. \\
excluded & boolean & Whether the cluster was pruned as noise; pruned clusters are not listed, so the value is false for every record. \\
size & integer & Posts in the cluster. \\
confidence & string & Naming confidence: \texttt{high} (3,684), \texttt{medium} (784) or \texttt{low} (81). \\
\midrule
\schemagroup{Trait file (\texttt{traits/\{slug\}.json}; 116 files, one per subpopulation and platform)}
room\_name, room\_id, room\_source & string & Subpopulation and platform, identifier, and platform. \\
room\_group\_summary & string & One-paragraph summary of the subpopulation on that platform. \\
room\_traits\_json & list of sections & 5 sections on LinkedIn (skills and expertise; working style; motivations and values; pain points and needs; organizational leadership), 7 elsewhere (situational triggers; decision drivers; risk and trust; information-seeking style; emotional state; platform and guidance preference; commitment and switching). \\
room\_tribes\_json & object & Sub-group segmentation of the profiles (\texttt{tribes}, \texttt{totals}, \texttt{overlap\_notes}, \texttt{what\_did\_not\_fit}, model and prompt version); absent from 7 files; not used in this paper. \\
\midrule
\schemagroup{Each trait section}
title & string & Section name. \\
keywordTags & list of strings & Six short tags (five in each section of one LinkedIn profile); the units aligned and matched in \autoref{app:traits}. \\
descriptions & list of strings & Six behavioral descriptions, one paragraph each (five in the same profile). \\
confidenceScore & integer & Model confidence, 0 to 100. \\
confidenceReasoning & string & The stated basis of the confidence score. \\
behavioralImplications, decisionBiases, tensionAxis, positionOnAxis, internalVariability & string & LinkedIn sections only: how the trait shows in discourse, the heuristics it implies, the axis it sits on, the position on that axis, and within-sample variability. \\
\midrule
\schemagroup{Trait alignment (\texttt{s4\_tables/trait\_alignment.json}: subpopulation $\to$ record; 29 records)}
themes & list of objects & \{\texttt{theme}, \texttt{platforms}, \texttt{evidence}\}: a theme, the platforms whose profile expresses it, and per platform the verbatim tags cited as evidence; 8 to 13 themes per subpopulation. \\
constant\_disposition & string & One-paragraph statement of what the four profiles share. \\
platform\_only & object & One sentence per platform on the theme expressed only there. \\
n\_profiles & integer & Profiles aligned (4). \\
\bottomrule
\end{tabular}
\caption{The canonical topic map, the trait profile files and the trait alignment file.}
\label{tab:schema-traits}
\end{table*}

\begin{table*}[t]
\centering\footnotesize
\setlength{\tabcolsep}{4pt}
\begin{tabular}{@{}FTD@{}}
\toprule
\normalfont Field & Type & Description \\
\midrule
\schemagroup{Domain vocabulary (\texttt{by\_domain/\{domain\}.json}; 7 files, 801 aspects in all)}
domain & string & The domain. \\
n\_aspects, aspects & integer, list of objects & Number of aspects and the aspects, each \{\texttt{label}, \texttt{description}\}: a short label and the full-sentence evaluative dimension it abbreviates; 87 to 127 per domain. \\
\midrule
\schemagroup{Subpopulation, topic and cell vocabularies (\texttt{by\_audience}, \texttt{by\_topic/\{domain\}}, \texttt{by\_audience\_topic/\{subpopulation\}}; 29, 4,536 and 12,532 files)}
audience, topic, domain & string & The unit: \texttt{audience} in subpopulation files, \texttt{domain} and \texttt{topic} in topic files, \texttt{audience} and \texttt{topic} in cell files. \\
n\_posts & integer & Posts the vocabulary was induced from: at most 869 for a subpopulation or topic, 10 to 200 for a cell. \\
n\_dimensions, dimensions & integer, list of objects & Number of aspects and the aspects, each \{\texttt{label}, \texttt{description}\}; 14 to 18 per subpopulation, 8 to 20 per topic, 8 to 15 per cell. \\
compound\_flags & list of objects & \{\texttt{index}, \texttt{description}, \texttt{split\_into}\}: aspects whose description names a compound dimension and the parts it splits into. \\
\midrule
\schemagroup{Vocabulary payload (\texttt{vocabulary\_payload\_v4.json}; all four levels in one file)}
meta & object & Version, counts, and whether per-post scoring is complete (\texttt{pass3\_complete}, false in this release). \\
domains, audiences & object & Per domain and per subpopulation: \texttt{aspects} as above and four \texttt{*\_signature} fields. \\
audience\_x\_topic & object & Subpopulation $\to$ topic $\to$ \{\texttt{delta\_aspects} (not in the parent subpopulation vocabulary), \texttt{shared\_aspects}, \texttt{n\_posts}, \texttt{li\_signature}, \texttt{rd\_signature}\}; 12,532 cells. \\
*\_signature & null & Per-platform aspect rankings; null at every level in this release (scoring partial, \autoref{app:aspects}). \\
\midrule
\schemagroup{Post scoring (\texttt{pass3\_audience\_attributions\_v4.csv}; 1,105,146 rows)}
post\_id, audience\_type, domain, canonical\_topic, platform & string & As in the corpus table. \\
aspects\_present & list of strings & JSON list of the subpopulation-vocabulary aspects present in the post. \\
\bottomrule
\end{tabular}
\caption{Aspect vocabularies at the four levels, the single-file payload, and per-post aspect scores.}
\label{tab:schema-aspects}
\end{table*}

\begin{table*}[t]
\centering\footnotesize
\setlength{\tabcolsep}{4pt}
\begin{tabular}{@{}FTD@{}}
\toprule
\normalfont Field & Type & Description \\
\midrule
\schemagroup{Stylometric deltas (\texttt{stylo\_deltas.json})}
feature\_names, feature\_family & list of strings & The 1,352 features in order, and the family of each (\autoref{tab:schema-style}). \\
pairs & object & ``subpopulation\textbar{}platform\textasciitilde{}platform'' $\to$ \{\texttt{delta\_all}, \texttt{burrows\_delta\_mfw}, \texttt{cosine\_delta\_mfw}, \texttt{delta\_by\_family}, \texttt{jsd\_mfw}, \texttt{jsd\_wordlen}, \texttt{jsd\_chargram}, \texttt{n\_words\_source}, \texttt{n\_words\_target}\}; 174 unordered pairs. \\
z\_delta & object & ``subpopulation\textbar{}source->target'' $\to$ list of 1,352 target-minus-source $z$-scores; 348 ordered pairs. \\
\midrule
\schemagroup{Sample key (\texttt{posttype\_sample\_key.csv}; 58,000 rows, 500 per subpopulation and platform)}
sample\_id & string & Row identifier; join key for the label files. \\
post\_id, audience\_type, platform, domain, canonical\_topic, profile\_id & string & As in the corpus table. \\
post\_kind, n\_words, author\_rank & string, integer, integer & Post or comment; length in words; the author's position in the round-robin draw. \\
\midrule
\schemagroup{Behavioral labels (\texttt{posttype\_labels\_wide\_v2.csv}; one configuration, \texttt{luna\_a})}
<dimension>\_\_luna\_a & string & One column for each of the seventeen dimensions of \autoref{app:codebook} (\texttt{discourse\_category}, \texttt{self\_presentation}, \texttt{expertise\_display}, \texttt{identity\_disclosure}, \texttt{disclosure\_valence}, \texttt{disclosure\_domain}, \texttt{admits\_failure}, \texttt{criticizes\_own\_org}, \texttt{framing}, \texttt{problem\_vs\_outcome}, \texttt{epistemic\_stance}, \texttt{pushes\_back}, \texttt{address}, \texttt{call\_to\_action}, \texttt{register}, \texttt{profanity\_or\_insult}, \texttt{formality}); value sets in \texttt{behaviour\_schema\_v2.json}. \\
confidence\_\_luna\_a & string & \texttt{high}, \texttt{medium} or \texttt{low}. \\
\midrule
\schemagroup{Post-type labels (\texttt{posttype\_labels\_wide.csv}; three configurations, \texttt{luna\_a}, \texttt{luna\_b}, \texttt{sonnet}, as columns \texttt{<field>\_\_<config>})}
primary\_type, secondary\_type & string & One of \texttt{opinion}, \texttt{news\_info}, \texttt{question}, \texttt{answer\_advice}, \texttt{personal\_experience}, \texttt{promotion\_announcement}, \texttt{social\_reaction}, \texttt{other}; the secondary may be \texttt{none}. \\
sentiment & string & \texttt{positive}, \texttt{negative}, \texttt{neutral} or \texttt{mixed}. \\
self\_disclosure & string & \texttt{yes} or \texttt{no}. \\
confidence & string & \texttt{high}, \texttt{medium} or \texttt{low}. \\
\bottomrule
\end{tabular}
\caption{The stylometric delta file and the label files of \autoref{sec:measurement}: the sample key, the behavioral labels and the post-type labels used for the opinion-post check (\autoref{tab:opinion}).}
\label{tab:schema-labels}
\end{table*}

\begin{table*}[t]
\centering\footnotesize
\setlength{\tabcolsep}{4pt}
\begin{tabular}{@{}>{\ttfamily}p{0.13\textwidth}>{\raggedright\arraybackslash}p{0.58\textwidth}>{\raggedleft\arraybackslash}p{0.07\textwidth}>{\raggedright\arraybackslash}p{0.15\textwidth}@{}}
\toprule
\normalfont Family & Contents & Features & Reference \\
\midrule
fw & function words per 1,000 words & 512 & \citet{koppel2009} \\
chargram & most frequent character 3-grams & 200 & \\
chargram\_ap & affix- and punctuation-typed character 3-grams & 200 & \\
mfw & most frequent words, platform-balanced ranking & 150 & \citet{burrows2002delta} \\
posbg & most frequent part-of-speech bigrams & 60 & \\
pos & universal and Penn part-of-speech tag rates & 47 & \\
lex & register lexicons & 36 & \citet{biber1988} \\
grammar & grammatical rates (passives, clause types, tense, pronoun person) & 35 & \\
letter & letter frequencies & 26 & \\
wordlen & word-length distribution and mean & 15 & \\
punct & punctuation marks per 1,000 characters & 13 & \\
sent & sentence length, sentence types, lowercase starts & 13 & \\
habit & emoji, URL, hashtag, mention, line-break and retweet rates, length & 11 & \\
richness & lexical richness on 50-word segments (TTR, Yule's K, MTLD, \ldots) & 9 & \\
orth & social-media orthography (lengthening, capitals, digits) & 8 & \\
lex2 & netspeak, swearing, assent, filler, misspellings, British spellings & 7 & \\
readability & Flesch, Flesch--Kincaid, Fog, ARI, syllable rates & 6 & \\
layout & paragraphs and bullet lines per post & 2 & \\
diversity & moving-average type--token ratio & 2 & \\
\midrule
\normalfont & Total & 1,352 & \\
\bottomrule
\end{tabular}
\caption{The 19 stylometric feature families of \autoref{sec:layers}, as named in \texttt{feature\_family} of \texttt{stylo\_deltas.json}, which also holds Burrows' Delta, per-family Delta and per-feature $z$-score shifts for every subpopulation and platform pair.}
\label{tab:schema-style}
\end{table*}
\section{Practitioner Identification: Prompt Templates}
\label{app:practitioner-id}

Full prompt templates for the three qualification steps are described in \autoref{sec:practitioners}, qualification rubric generation, signal classification and profile qualification, and for the LinkedIn activity summary. Variable slots appear in \texttt{\{braces\}}; values are profession-specific and injected at runtime. LangSmith prompt names are noted parenthetically for reproducibility. The prompts use ``audience'' for what the paper calls a subpopulation.

\subsection{Qualification Rubric Generation}
\label{app:rubric-generation}

Generated once per profession from the hand-authored description. Shared
structure across Reddit, Quora, and X; LinkedIn does not use a rubric.

(\textit{LangSmith}: \nolinkurl{reddit_audience_lens_prompt},
\nolinkurl{quora_audience_lens_prompt},
\nolinkurl{twitter_audience_lens_prompt})

\begin{promptbox}[System Message]
You are creating a qualification rubric for classifying behavioral signals.
The rubric defines what kinds of public signals are useful for building and
evaluating a specific professional subpopulation. It will later be used to
classify raw signals into \texttt{directly\_useful}, \texttt{adjacent\_useful},
\texttt{general\_context\_only}, and \texttt{noise}, and to tag useful signals
into signal categories. Convert the client input into a structured, reviewable
rubric.
\end{promptbox}

\begin{promptbox}[User Message]
\texttt{CLIENT INPUT: \{client\_input\}}

\medskip
Create a rubric with the following fields:

\begin{verbatim}
{
  "audience_purpose": "",
  "target_audience_definition": "",
  "decision_context": "",
  "useful_signal_categories": [
    { "id": "", "name": "", "definition": "",
      "why_it_matters": "", "example_signals": [""],
      "coverage_target": 0 }
  ],
  "directly_useful_guidance": [""],
  "adjacent_useful_guidance": [""],
  "general_context_guidance": [""],
  "noise_guidance": [""],
  "anti_over_inference_rules": [""],
  "task_suitability": {
    "strong_for": [""], "medium_for": [""], "weak_for": [""]
  },
  "candidate_segmentation_dimensions": [""],
  "human_review_flags": [""]
}
\end{verbatim}

Create 6--10 \texttt{useful\_signal\_categories} as decision-relevant evidence
buckets, not audience segments. \texttt{coverage\_target}: 5--30 signals per
category. \texttt{candidate\_segmentation\_dimensions}: 6--12 snake\_case axes
the profession might split along. \texttt{anti\_over\_inference\_rules}: prevent
generic signals from being treated as decision-relevant; do not assume purchase
intent or preferences unless explicitly supported. Output only valid JSON.
\end{promptbox}

\subsection{Signal Classification}
\label{app:signal-classification}

Each post, comment, answer, or tweet is evaluated individually against the
qualification rubric. Reddit and X share one prompt structure; Quora has
additional platform-specific rules.

\subsubsection{Reddit and X}

(\textit{LangSmith}: \nolinkurl{reddit_signal_classify_prompt},
\nolinkurl{twitter_signal_classify_prompt})

\begin{promptbox}[System Message]
You are evaluating behavioral signals for building a high-quality audience and
extracting basic demographic dimensions. \texttt{\{jobs\}}
\end{promptbox}

\begin{promptbox}[User Message]
\texttt{AUDIENCE PURPOSE: \{audience\_purpose\}}\\
\texttt{TARGET AUDIENCE: \{target\_audience\_definition\}}\\
\texttt{DECISION CONTEXT: \{decision\_context\}}\\
\texttt{USEFUL SIGNAL CATEGORIES: \{useful\_signal\_categories\}}

\medskip
Classify each signal into exactly one class:
\begin{enumerate}[noitemsep,topsep=2pt]
  \item \texttt{directly\_useful} --- directly helps understand the author's
    behavior, attitude, motivation, or preference for this audience purpose.
  \item \texttt{adjacent\_useful} --- meaningful indirect context that can
    reasonably inform the author's likely behavior or preferences.
  \item \texttt{general\_context\_only} --- broad identity or lifestyle
    information without decision relevance.
  \item \texttt{noise} --- off-topic, vague, or no behavioral evidence.
\end{enumerate}

\texttt{DIRECTLY USEFUL: \{directly\_useful\_guidance\}}\\
\texttt{ADJACENT USEFUL: \{adjacent\_useful\_guidance\}}\\
\texttt{GENERAL CONTEXT ONLY: \{general\_context\_guidance\}}\\
\texttt{NOISE: \{noise\_guidance\}}\\
\texttt{ANTI-OVER-INFERENCE: \{anti\_over\_inference\_rules\}}

\medskip
\textbf{X-specific rules:} Tweets are short by design -- a single sentence
stating a preference or experience is \texttt{directly\_useful}. Verbatim
retweets carry no author evidence. Replies are judged on the author's added
text only. Hashtag-only, emoji-only, and one-word replies are \texttt{noise}.
Promotional threads and engagement bait are \texttt{noise}.

\medskip
\texttt{usefulness\_score}: 0.90--1.00 very strong direct; 0.70--0.89 strong
direct; 0.50--0.69 adjacent; 0.25--0.49 general context; 0.00--0.24 noise.\\
\texttt{confidence\_score}: 0.80--1.00 clear evidence; 0.50--0.79 indirect;
0.00--0.49 weak.

\begin{verbatim}
{ "signal_id": "", "profile_id": "",
  "signal_class": "directly_useful|adjacent_useful|
                   general_context_only|noise",
  "usefulness_score": 0.0, "confidence_score": 0.0,
  "useful_categories": [],
  "audience_fit_evidence": "explicit|inferred|absent",
  "audience_fit_details": "",
  "is_client_visible_evidence": true,
  "reason": "" }
\end{verbatim}

Return a JSON array with exactly one object per input signal, in order.
No markdown. Do not merge, skip, or reorder signals.
\end{promptbox}

\subsubsection{Quora}

(\textit{LangSmith}: \nolinkurl{quora_signal_classify_prompt})

Same schema and scoring as above, with the following additional rules applied
in the User Message:

\begin{promptbox}[Quora-Specific Rules]
\textbf{Length is not evidence.} A long generic explainer with no first-person
stake is \texttt{general\_context\_only} at best.

\textbf{First-person experience is the strongest Quora signal.} ``I use / I
bought / I switched / I stopped'' outranks confident third-person advice.

\textbf{Promotional answers are noise} regardless of topic fit.

\textbf{The author's stated credential is a claim, not evidence.} The answer
text must carry the evidence.

\textbf{The question is context only.} Do not credit the author with the
question's relevance.

\textbf{Pure definitional or encyclopedic answers} are
\texttt{general\_context\_only}.

Output: a JSON object \texttt{\{"results": [\ldots]\}} -- the object wrapper
is required; a bare array is not valid.
\end{promptbox}

\subsection{Profile Qualification}
\label{app:profile-qualification}

Runs once per candidate author after all signals are classified. Synthesizes
classified signals into a behavioral portrait and determines
\texttt{is\_audience\_member}. Shared template across Reddit, Quora, and X.

(\textit{LangSmith}: \nolinkurl{reddit_lens_profile_summary_prompt},
\nolinkurl{quora_lens_profile_summary_prompt},
\nolinkurl{twitter_lens_profile_summary_prompt})

\begin{promptbox}[System Message]
You are creating profile summaries for an audience simulation system. The
profile's signals have already been classified. Do NOT re-score individual
signals. Your tasks: (1)~create the right summaries from the right signal
groups; (2)~decide whether this person belongs to the target profession ---
separate from whether they happen to have useful signals.

\medskip
Write behavioral characteristics, not action logs. For every supported pattern:
What kind of person behaves this way? What repeatedly drives their decisions?
What do they optimize for? Each distinct supported characteristic gets its own
sentence.
\end{promptbox}

\begin{promptbox}[User Message]
\texttt{QUALIFICATION RUBRIC: \{audience\_lens\}}\\
\texttt{PROFILE INFO: \{profile\_info\}}\\
\texttt{CANDIDATE DIMENSIONS: \{candidate\_dimensions\}}

\medskip
\texttt{DIRECT\_AND\_ADJACENT\_SIGNALS} (use ONLY for
\texttt{audience\_relevant\_summary}):\\
\texttt{\{direct\_and\_adjacent\_signals\}}

\texttt{GENERAL\_CONTEXT\_SIGNALS} (use ONLY for
\texttt{general\_context\_summary}):\\
\texttt{\{general\_context\_signals\}}

\texttt{OUT\_OF\_LENS\_SIGNALS} (use ONLY for
\texttt{out\_of\_lens\_dimension\_summary} and
\texttt{profile\_dimension\_tags}; ignore true noise):\\
\texttt{\{out\_of\_lens\_context\_signals\}}

\texttt{PROFILE ATTRIBUTES: \{profile\_attributes\_block\}}

\medskip
\begin{verbatim}
{ "profile_id": "{profile_id}",
  "audience_lens_id": "{audience_lens_id}",
  "audience_relevant_summary": "",
  "demographic_summary": null,
  "general_context_summary": null,
  "out_of_lens_dimension_summary": null,
  "evidence_boundary_summary": "",
  "profile_dimension_tags": [],
  "is_audience_member": false,
  "audience_member_reason": "",
  <profile_attributes_schema> }
\end{verbatim}

\medskip
\textbf{Key field instructions:}

\texttt{audience\_relevant\_summary} --- behavioral portrait of recurring
characteristics. Each sentence = one distinct supported characteristic. Create
only if direct or adjacent signals are present. Never use classification
meta-language (``signal'', ``evidence'', ``posts show'').

\texttt{evidence\_boundary\_summary} --- state what should NOT be assumed. Flag
claims resting only on weak or adjacent evidence.

\texttt{is\_audience\_member} --- REQUIRED boolean. \texttt{true} ONLY if,
across ALL signal groups, this person is themselves a member of the target
profession. \texttt{false} if they are an outsider, if identity is unclear, or
if evidence is too thin. Having directly useful signals is NOT sufficient:
those signals must support that THIS person is the kind of practitioner the
profession is built from.

\texttt{audience\_member\_reason} --- REQUIRED short sentence citing identity
evidence or its absence. Do not restate the summaries.

\medskip
\textbf{Rules:} Be conservative. Do not mix signal groups across summaries.
Return \texttt{null} for empty fields. \texttt{is\_audience\_member} must be a
JSON boolean, never a string. Output only valid JSON.
\end{promptbox}

\subsection{LinkedIn Activity Summary}
\label{app:linkedin-summary}

LinkedIn membership is established upstream by job title attribute match via
Parallel.ai FindAll. This step generates a professional portrait for downstream
corpus use; it does not determine profession membership.

(\textit{LangSmith}: \nolinkurl{profile_posts_summary_prompt})

\begin{promptbox}[System Message]
You are an expert at analyzing LinkedIn posts and generating comprehensive
professional summaries. Always respond with valid JSON only.
\end{promptbox}

\begin{promptbox}[User Message]
Analyze the LinkedIn posts from \texttt{\{profile\_context\}}.

Posts (\texttt{\{total\_posts\}} in this batch):\\
\texttt{\{text\_for\_analysis\}}

\medskip
Generate:
\begin{enumerate}[noitemsep,topsep=2pt]
  \item A 5--8 sentence summary covering current role and company context,
    main topics and themes, posting style and tone, key expertise areas, and
    notable content patterns. Start with
    ``\texttt{\{profile\_name\}} is currently\ldots''
  \item 4--6 highlights (company stage, technical skills, content themes,
    career patterns).
  \item 10--15 keywords (skills, tools, frameworks, key themes, company names).
\end{enumerate}

\begin{verbatim}
{ "summary": "...",
  "highlights": ["..."],
  "keywords": ["..."] }
\end{verbatim}
\end{promptbox}

\subsection{Subreddit and Job Title Lists}
\label{app:seed-lists}

Subreddit sets and job title lists for all 29 professions are provided in the
supplementary materials. Each list represents the union of manual curation and,
for Reddit, Parallel.ai agentic discovery, as described in
\autoref{sec:practitioners}.

\section{Topic Vocabulary Construction}
\label{app:topic-construction}
\label{app:normalisation}

This appendix details the sentence of \autoref{sec:topics} that induces the
topic vocabulary.

\paragraph{Settings.} Posts are embedded with
\texttt{sentence-transformers/all-MiniLM-L6-v2}, reduced with UMAP
($n\_components=5$, $n\_neighbors=15$, cosine metric, seed 42) and clustered
with HDBSCAN within each of the seven occupational domains
(\texttt{min\_cluster\_size} 50, or 15 for the smallest domain, Professional
Services; \texttt{min\_samples} default). The pipeline is seeded (42) and
deterministic given the hardware.

\paragraph{Labeling.} Each cluster is named by claude-sonnet-5-5 from its
ten posts nearest the cluster centroid, shown with platform identifiers
removed.

\paragraph{Normalization.} Clusters that name the same subject are merged in
four passes: an LLM (claude-sonnet-4-6) proposes synonym pairs from the
cluster names of a domain in batches of 80; pairs pass an embedding-centroid
gate at cosine similarity $\geq 0.75$; the LLM confirms or rejects each
surviving pair on ten posts from each cluster; confirmed pairs are reviewed by
hand and merged by union-find. The 4,549 clusters resolve to 4,536 canonical
topics, 4,270 of them distinct labels (210 labels recur in more than one
domain, and a topic is defined within its domain).

\paragraph{Pruning.} Clusters whose LLM-assigned name, or for clusters under
5,000 posts whose naming rationale, matches a curated list of noise patterns
(261 name patterns and 39 rationale patterns: retweet-format and deleted-post
clusters, single-word and emoji-only replies, named-person congratulations,
duplicate promotional templates, job-board bots, URL-only and keyword-only
clusters, platform boilerplate) are removed from the vocabulary.
Language-cohesion clusters are kept.

\subsection{Topic Validation}
\label{app:topic-validation}

\paragraph{Stability.} On the largest domain of an earlier build of the
corpus (July 2026, 5,934 posts), the adjusted Rand index between the full
clustering and clusterings of nested 50, 70 and 90\% subsamples was 0.80 at
90\%; across random seeds 0.81 to 0.85; across UMAP dimensionalities 0.85 to
0.87. These values have not been recomputed on the released build. Of the
topics with at least 50 posts, 89.8\% occur on all four platforms.

\section{Human Validation}
\label{app:human-eval}

Three checks of the pipeline were run by four internal annotators, each
labeling the same items independently in a spreadsheet with written
instructions and without discussion until the sheets were returned. The items
are samples of the pipeline's own output, so for genuine items there is no
answer independent of the annotators; precision is pipeline output confirmed
by humans. Negatives were engineered where a wrong answer could be
constructed. Table~\ref{tab:human-eval} gives the agreement statistics; the
per-task results follow.

\begin{table}[t]
\centering\footnotesize
\setlength{\tabcolsep}{3.5pt}
\resizebox{\linewidth}{!}{%
\begin{tabular}{@{}lrrrrrr@{}}
\toprule
Check & Items & Fleiss $\kappa$ & Kripp.\ $\alpha$ & Gwet AC1 & Agree. & Unan. \\
\midrule
Topic assignment & 50 & 0.72 & 0.72 & 0.79 & 85\% & 39 \\
Aspect vs.\ topic & 70 & 0.74 & 0.74 & 0.82 & 87\% & 53 \\
Profile qualification & 50 & 0.64 & 0.64 & 0.82 & 85\% & 37 \\
\bottomrule
\end{tabular}%
}
\caption{Inter-annotator agreement on the three human checks, four annotators
on every item. Agreement is mean pairwise percent agreement; Unanimous is the
number of items on which all four agree. Krippendorff's $\alpha$ is nominal.}
\label{tab:human-eval}
\end{table}

\paragraph{Topic assignment.} Fifty post-topic pairs were sampled from the
corpus (posts only, no retweets, 60 to 30,000 characters, stratified by domain
in proportion to the eligible rows): 35 pairs as assigned by the pipeline, and
15 engineered negatives in which the post is shown with a topic that does not
occur in its own domain. Annotators saw the post text, its platform and the
topic, not the domain or subpopulation, and judged each pair YES (the topic is
the post's main subject or a substantial secondary one), NO (no meaningful
relationship) or BORDERLINE. The negatives were rejected by 15, 15, 14 and 13
of 15. On the 35 genuine pairs, strict precision (YES only) was 71, 69, 69 and
69\% per annotator, 69\% averaged (bootstrap 95\% CI 56 to 82\%), and 63\% by
majority vote (22 of 35; Wilson 95\% CI 46 to 77\%), which is the figure in
\S\ref{sec:topics}. Counting BORDERLINE with YES, the averaged figure is 75\%
and the majority figure 71\%. Eleven of the 50 pairs had any disagreement.

\paragraph{Aspect versus topic.} Seventy names were shown with no description
and no source: 35 aspects drawn from the 29 subpopulation vocabularies (one
per subpopulation, a second for six) and 35 canonical topics (five per domain,
each with at least 30 posts), drawn from the same two-to-four-word length
range as the aspects so that length could not separate them. Annotators
classified each name as ASPECT, TOPIC or UNSURE, with ASPECT defined as a
property that many different things can have more or less of and TOPIC as the
thing being discussed. Agreement with the pipeline's classification was 94,
83, 90 and 93\% per annotator, with UNSURE counted as a miss (0, 3, 2 and 1
UNSURE); on the decided names alone, 94, 87, 93 and 94\%. The majority label
matched the pipeline on 64 names, differed on 3 and was tied on 3. Misses ran
in both directions, more often an aspect taken for a topic than the reverse.

\paragraph{Profile qualification.} Fifty profiles were sampled (9 LinkedIn,
9 Reddit, 9 Quora, 8 X, spread across subpopulations; at least three eligible
posts each). For each, annotators saw the subpopulation, the platform, the
headline and job title where the platform has them, a profile description
(the person's own About section on LinkedIn, a model-written summary
elsewhere), the subreddits posted in on Reddit, and up to five of the person's
posts, and judged YES, NO or UNSURE: does this person belong to the
subpopulation shown? Thirty-five profiles were shown under their assigned
subpopulation and 15 under a wrong one, in three tiers of five: a profession
from another domain, a different profession in the same domain, and a
neighbouring profession in the same curated group (for example a marketing
manager shown as a growth marketer). Annotators confirmed 27, 28, 28 and 31 of
the 35 genuine assignments (77 to 89\%), marking 3 to 6 NO and 1 to 2 UNSURE.
Each annotator rejected 4 of the 5 other-domain negatives, but only 1 to 2 of
the same-domain and 0 to 2 of the neighbouring ones, and six of those ten were
accepted by all four: a dermatologist shown as a physician, a physician as a
registered nurse, a product manager and a UX designer shown as CTOs, and an
e-commerce merchant shown as a startup founder, twice. These pairs are
professions that overlap or nest, which the subpopulation definitions do not
separate; the result bounds how finely the labels distinguish neighbouring
professions rather than whether the qualification step admits
non-practitioners. Confirmation rates did not differ between profiles
described by their own About section (81\%) and by a model summary (82\%).

\section{Transfer Function Experimental Details}
\label{app:transfer-function}

\subsection{Prompts}
\label{app:transfer-function-prompts}

Every method receives the same rendered prompt for a given source post, variant, and inference condition. The methods differ only in how they adapt the model. Each prompt states the subpopulation, domain, topic, and target platform, adds the variant-specific context, includes the source post when it is supplied, and ends with a fixed instruction. Variable slots appear in \texttt{\{braces\}}.

\begin{promptbox}[Prompt structure]
\begin{verbatim}
Audience: {subpopulation}
Domain: {domain}
Topic: {topic}
Platform: {target platform}
{variant-specific context}
{source post} (when supplied)

Write a {target platform} post from this
audience about this topic.
\end{verbatim}
\end{promptbox}

The variants add the following context. During training, the source post is drawn at random from the same subpopulation and topic on another platform; at inference, it is the held-out post being transferred.
\begin{itemize}
\item \textbf{Base} adds nothing and is trained without a source post.
\item \textbf{Paired} is trained with the source post and adds nothing else.
\item \textbf{Aspect} is trained with the source post and adds the aspects annotated on that post, each with its classifier confidence, or a statement that none are present. Aspects of the target post are never shown.
\item \textbf{Trait} is trained with the source post and adds the behavioral profile of the subpopulation on the source platform. The target-platform profile is never shown.
\end{itemize}
When the source post is withheld at inference, its text is removed, while the Aspect and Trait variants keep their annotations. Base and Paired prompts are therefore identical at inference without the source post.

The two experiments render this structure with different headings, and X appears as ``Twitter'' in the four-platform prompts. In the first experiment, which we refer to as the method comparison (\autoref{sec:method_comparison}), the source post is always a LinkedIn post, and in the four-platform experiment (\autoref{sec:scale}), its platform is chosen at random among the three platforms other than the target. If a trait profile does not fit, it is shortened to every trait title, all keywords, and the first two complete descriptions of each trait. In both experiments, prompts are limited to 2,048 tokens; only 6 of the 50,352 four-platform training prompts exceeded the limit, and in each the source post's text was cut off to fit.

\subsection{Training Details}
\label{app:transfer-function-training-details}

All methods use Llama 3.1 8B Instruct \citep{grattafiori2024llama3herdmodels} with base-model weights quantized to 4 bits using NF4 with double quantization. For soft prompt tuning, LoRA, and LoReFT, we freeze the base-model weights and optimize only the adaptation parameters by conditional language modeling on authentic target-platform posts. For soft prompt tuning, we train one shared soft prompt and supply the transfer context through the textual prompt.

Trained methods use an effective batch of 8 examples, training seed 17, and a loss summed over completion tokens with the prompt masked. Each keeps the checkpoint with the lowest development loss and stops when that loss no longer decreases. Generation samples four candidates per source post with temperature 1.0 and top-p 0.95. \autoref{tab:hyperparameters} lists the method-specific settings.

\begin{table}[ht]
\centering
\small
\resizebox{\columnwidth}{!}{%
\begin{tabular}{lll}
\toprule
Method & Setting & Value \\
\midrule
Soft prompt & Virtual tokens & 16, initialized from sampled vocabulary \\
            & Learning rate & $3\times10^{-3}$, 10\% warmup \\
            & Epochs / patience & 20 / 4 \\
            & Trainable parameters & 65,536 \\
\midrule
LoRA & Rank / scaling / dropout & 16 / 32 / 0.05 \\
     & Target modules & All attention and MLP projections \\
     & Learning rate & $1\times10^{-4}$ \\
     & Epochs / patience & 12 / 3 \\
     & Trainable parameters & 41,943,040 \\
\midrule
LoReFT & Rank / layers & 4 / all 32 \\
       & Positions & First and last prompt token, tied per layer \\
       & Learning rate & $4\times10^{-3}$ \\
       & Epochs / patience & 12 / 3 \\
       & Trainable parameters & 1,048,704 \\
\midrule
Steering & Layer grid & $\{8, 16, 24\}$ \\
         & Strength grid & $\{0, 0.02, 0.05, 0.1\}$ \\
\bottomrule
\end{tabular}%
}
\caption{Method-specific settings. LoReFT uses the same settings in both experiments.}
\label{tab:hyperparameters}
\end{table}

\paragraph{Steering.}
Steering does not optimize a training loss. For each variant, it computes the mean hidden state over completion tokens for Reddit and for LinkedIn training posts at every layer, and takes their difference as the steering direction. At inference, the direction is normalized, scaled by the selected strength and by the mean activation norm at that layer, and added at the selected layer. The layer and strength are chosen by completion loss on the development posts, with strength 0 included so that steering can be switched off; the same choice is used with and without the source post. Every variant selected the largest strength in the grid, 0.1, at layer 16 (Base, Aspect) or 24 (Paired, Trait).

\subsection{Evaluation}
\label{app:transfer-function-evaluation}

A cell is one subpopulation and topic in one transfer direction. All embedding-based quantities use cosine distance in the 512-dimensional EmbeddingGemma-300M space \citep{vera2025embeddinggemmapowerfullightweighttext} with its clustering prompt.

\paragraph{Target matching.}
The Triangle-Rank Metric (TRM) \citep{chan2024distribution} compares a cell's pool of generated posts with its pool of authentic target posts. For every pair of authentic posts and every generated post, it ranks the distance between the two authentic posts against the two distances from the generated post to each of them. If the pools come from the same distribution, each of the three possible ranks occurs with probability one third. TRM sums the squared deviations of the observed rates from one third, in both directions between the pools, so 0 means the pools are indistinguishable and larger values mean they differ more. A cell is scored only when both pools contain at least four posts, and references are limited to 256 per cell by a deterministic hash.

\paragraph{Source preservation.}
Source cosine is the mean cosine similarity between each output and the source post it was generated from. Content-word retention is the share of the source post's content words, words of more than three letters that are not stopwords, that appear in the output. Both are computed against the source post whether or not it was supplied at inference.

\paragraph{References and intervals.}
Identity produces one output per source post, so its TRM is defined only in cells with at least 4 source posts. Every system in a comparison is averaged over the same cells, with each cell weighted equally. Intervals are 95\% percentile intervals from 500 bootstrap resamples of cells, and a difference is reported only when the intervals of the two systems do not overlap.

\subsection{Method Comparison (\autoref{sec:method_comparison})}
\label{app:method-comparison}

\paragraph{Data.}
E-commerce merchants, instructional designers, restaurant owners, and startup founders are used for training, and K-12 teachers and venture capitalists are held out for testing. For each subpopulation, two topics are selected by a seeded hash among topics that meet the eligibility criteria, and posts of 30 to 1,600 characters and at most 255 tokens are drawn by hash with fixed quotas: 42 training and 6 development posts per platform in each training cell, and 24 posts per platform in each test cell, for 960 posts in total. Every method is trained on the same 336 Reddit completions and selected on the same 48 development completions. Scoring uses the 96 LinkedIn source posts and 96 Reddit reference posts in the four test cells. Generation is limited to 255 new tokens.

\paragraph{Training runs.}
The Aspect and Trait variants of soft prompt tuning, LoRA, LoReFT, and steering were trained on 4 NVIDIA RTX PRO 6000 GPUs; all other systems were trained on 8 NVIDIA RTX A6000 GPUs. Direct prompting, whose prompts do not depend on training, was run on both, and its scores differ by at most 0.028 in TRM with overlapping intervals on every metric. The reference systems score identically in both evaluations on every reported metric.

\paragraph{Results.}
\autoref{tab:method_comparison} gives the per-variant values behind \autoref{fig:all-methods-results} and \autoref{fig:tradeoff_pilot}, and \autoref{tab:method_comparison_supp_with} and \autoref{tab:method_comparison_supp_without} give additional metrics. \autoref{tab:annotation_ablation} compares the Aspect and Trait variants trained with and without the source post.

\begin{table*}[t]
\centering
\small
\resizebox{\textwidth}{!}{%
\begin{tabular}{llrrrrrr}
\toprule
& & \multicolumn{3}{c}{With source post} & \multicolumn{3}{c}{Without source post} \\
\cmidrule(lr){3-5}\cmidrule(lr){6-8}
Method & Variant & Target TRM $\downarrow$ & Source cosine $\uparrow$ & Retention $\uparrow$ & Target TRM $\downarrow$ & Source cosine $\uparrow$ & Retention $\uparrow$ \\
\midrule
Direct prompt & Base / Paired & 0.700\,{\scriptsize[0.569, 0.852]} & 0.851\,{\scriptsize[0.821, 0.870]} & 0.496\,{\scriptsize[0.393, 0.594]} & 0.754\,{\scriptsize[0.691, 0.862]} & 0.754\,{\scriptsize[0.704, 0.795]} & 0.084\,{\scriptsize[0.061, 0.102]} \\
 & Aspect & 0.729\,{\scriptsize[0.596, 0.862]} & 0.847\,{\scriptsize[0.818, 0.871]} & 0.465\,{\scriptsize[0.376, 0.544]} & 0.756\,{\scriptsize[0.687, 0.860]} & 0.759\,{\scriptsize[0.707, 0.803]} & 0.093\,{\scriptsize[0.076, 0.114]} \\
 & Trait & 0.702\,{\scriptsize[0.500, 0.899]} & 0.853\,{\scriptsize[0.800, 0.881]} & 0.443\,{\scriptsize[0.359, 0.516]} & 0.769\,{\scriptsize[0.671, 0.867]} & 0.753\,{\scriptsize[0.691, 0.807]} & 0.082\,{\scriptsize[0.069, 0.092]} \\
\midrule
Soft prompt & Base & 0.157\,{\scriptsize[0.083, 0.231]} & 0.787\,{\scriptsize[0.771, 0.807]} & 0.100\,{\scriptsize[0.084, 0.122]} & 0.131\,{\scriptsize[0.087, 0.200]} & 0.707\,{\scriptsize[0.687, 0.743]} & 0.017\,{\scriptsize[0.013, 0.022]} \\
 & Paired & 0.111\,{\scriptsize[0.085, 0.139]} & 0.699\,{\scriptsize[0.662, 0.744]} & 0.026\,{\scriptsize[0.013, 0.038]} & 0.108\,{\scriptsize[0.066, 0.150]} & 0.699\,{\scriptsize[0.672, 0.745]} & 0.024\,{\scriptsize[0.017, 0.036]} \\
 & Aspect & 0.161\,{\scriptsize[0.097, 0.241]} & 0.701\,{\scriptsize[0.677, 0.736]} & 0.020\,{\scriptsize[0.015, 0.024]} & 0.172\,{\scriptsize[0.096, 0.307]} & 0.704\,{\scriptsize[0.683, 0.734]} & 0.018\,{\scriptsize[0.014, 0.024]} \\
 & Trait & 0.102\,{\scriptsize[0.049, 0.170]} & 0.717\,{\scriptsize[0.684, 0.758]} & 0.028\,{\scriptsize[0.018, 0.040]} & 0.163\,{\scriptsize[0.101, 0.215]} & 0.695\,{\scriptsize[0.660, 0.734]} & 0.020\,{\scriptsize[0.013, 0.028]} \\
\midrule
LoRA & Base & 0.065\,{\scriptsize[0.023, 0.111]} & 0.789\,{\scriptsize[0.769, 0.825]} & 0.085\,{\scriptsize[0.073, 0.101]} & 0.045\,{\scriptsize[0.025, 0.065]} & 0.719\,{\scriptsize[0.689, 0.765]} & 0.032\,{\scriptsize[0.024, 0.043]} \\
 & Paired & 0.059\,{\scriptsize[0.026, 0.086]} & 0.702\,{\scriptsize[0.673, 0.753]} & 0.036\,{\scriptsize[0.027, 0.052]} & 0.064\,{\scriptsize[0.028, 0.101]} & 0.706\,{\scriptsize[0.680, 0.745]} & 0.033\,{\scriptsize[0.024, 0.046]} \\
 & Aspect & 0.057\,{\scriptsize[0.032, 0.086]} & 0.710\,{\scriptsize[0.682, 0.756]} & 0.034\,{\scriptsize[0.023, 0.052]} & 0.053\,{\scriptsize[0.027, 0.081]} & 0.708\,{\scriptsize[0.678, 0.754]} & 0.027\,{\scriptsize[0.017, 0.042]} \\
 & Trait & 0.056\,{\scriptsize[0.026, 0.101]} & 0.713\,{\scriptsize[0.686, 0.761]} & 0.034\,{\scriptsize[0.026, 0.048]} & 0.060\,{\scriptsize[0.029, 0.091]} & 0.703\,{\scriptsize[0.678, 0.747]} & 0.033\,{\scriptsize[0.025, 0.045]} \\
\midrule
Steering & Base & 0.593\,{\scriptsize[0.488, 0.736]} & 0.840\,{\scriptsize[0.801, 0.864]} & 0.446\,{\scriptsize[0.331, 0.536]} & 0.754\,{\scriptsize[0.688, 0.882]} & 0.738\,{\scriptsize[0.678, 0.786]} & 0.084\,{\scriptsize[0.069, 0.099]} \\
 & Paired & 0.638\,{\scriptsize[0.542, 0.782]} & 0.847\,{\scriptsize[0.815, 0.867]} & 0.487\,{\scriptsize[0.376, 0.586]} & 0.750\,{\scriptsize[0.691, 0.854]} & 0.748\,{\scriptsize[0.699, 0.790]} & 0.085\,{\scriptsize[0.065, 0.102]} \\
 & Aspect & 0.632\,{\scriptsize[0.533, 0.779]} & 0.838\,{\scriptsize[0.802, 0.860]} & 0.435\,{\scriptsize[0.321, 0.526]} & 0.748\,{\scriptsize[0.684, 0.862]} & 0.746\,{\scriptsize[0.692, 0.793]} & 0.091\,{\scriptsize[0.074, 0.109]} \\
 & Trait & 0.654\,{\scriptsize[0.454, 0.844]} & 0.846\,{\scriptsize[0.789, 0.877]} & 0.419\,{\scriptsize[0.334, 0.503]} & 0.761\,{\scriptsize[0.662, 0.874]} & 0.746\,{\scriptsize[0.679, 0.802]} & 0.079\,{\scriptsize[0.067, 0.093]} \\
\midrule
LoReFT & Base & 0.120\,{\scriptsize[0.052, 0.190]} & 0.741\,{\scriptsize[0.719, 0.763]} & 0.039\,{\scriptsize[0.032, 0.047]} & 0.146\,{\scriptsize[0.091, 0.201]} & 0.701\,{\scriptsize[0.679, 0.732]} & 0.019\,{\scriptsize[0.015, 0.022]} \\
 & Paired & 0.165\,{\scriptsize[0.075, 0.254]} & 0.697\,{\scriptsize[0.676, 0.724]} & 0.022\,{\scriptsize[0.018, 0.025]} & 0.146\,{\scriptsize[0.092, 0.201]} & 0.697\,{\scriptsize[0.676, 0.725]} & 0.016\,{\scriptsize[0.012, 0.020]} \\
 & Aspect & 0.102\,{\scriptsize[0.044, 0.160]} & 0.717\,{\scriptsize[0.703, 0.745]} & 0.027\,{\scriptsize[0.021, 0.035]} & 0.075\,{\scriptsize[0.045, 0.105]} & 0.711\,{\scriptsize[0.692, 0.745]} & 0.022\,{\scriptsize[0.017, 0.031]} \\
 & Trait & 0.125\,{\scriptsize[0.061, 0.189]} & 0.697\,{\scriptsize[0.673, 0.732]} & 0.026\,{\scriptsize[0.020, 0.032]} & 0.120\,{\scriptsize[0.045, 0.190]} & 0.680\,{\scriptsize[0.651, 0.726]} & 0.024\,{\scriptsize[0.018, 0.036]} \\
\midrule
Identity & Reference & 0.200\,{\scriptsize[0.119, 0.314]} & 1.000\,{\scriptsize[1.000, 1.000]} & 1.000\,{\scriptsize[1.000, 1.000]} & 0.200\,{\scriptsize[0.119, 0.314]} & 1.000\,{\scriptsize[1.000, 1.000]} & 1.000\,{\scriptsize[1.000, 1.000]} \\
Shuffle & Reference & 0.372\,{\scriptsize[0.215, 0.546]} & 0.595\,{\scriptsize[0.577, 0.614]} & 0.015\,{\scriptsize[0.014, 0.016]} & 0.372\,{\scriptsize[0.215, 0.546]} & 0.595\,{\scriptsize[0.577, 0.614]} & 0.015\,{\scriptsize[0.014, 0.016]} \\
Target sample$^\dagger$ & Reference & 0.007\,{\scriptsize[0.006, 0.008]} & 0.711\,{\scriptsize[0.658, 0.765]} & 0.032\,{\scriptsize[0.020, 0.049]} & 0.007\,{\scriptsize[0.006, 0.008]} & 0.711\,{\scriptsize[0.658, 0.765]} & 0.032\,{\scriptsize[0.020, 0.049]} \\
\bottomrule
\end{tabular}%
}
\caption{Transfer-method comparison for LinkedIn-to-Reddit generation on the two held-out subpopulations. Values are means over the 4 test cells (2 subpopulations $\times$ 2 topics); brackets show 95\% intervals from 500 bootstrap resamples of cells.}
\label{tab:method_comparison}
\end{table*}

\begin{table*}[t]
\centering
\small
\resizebox{\textwidth}{!}{%
\begin{tabular}{llrrrrrrr}
\toprule
Method & Variant & Topic JSD $\downarrow$ & MMD$^2$ $\downarrow$ & Calib.\ gap $\downarrow$ & Feature cov.\ $\uparrow$ & Distinct-2 $\uparrow$ & Self-sim.\ $\downarrow$ & Length ratio \\
\midrule
Direct prompt & Base / Paired & 0.514 & 0.316 & 0.495 & 0.238 & 0.511 & 0.864 & 2.977 \\
 & Aspect & 0.499 & 0.326 & 0.547 & 0.238 & 0.522 & 0.866 & 3.042 \\
 & Trait & 0.500 & 0.292 & 0.581 & 0.202 & 0.541 & 0.848 & 3.149 \\
\midrule
Soft prompt & Base & 0.368 & 0.102 & 0.312 & 0.310 & 0.798 & 0.774 & 0.471 \\
 & Paired & 0.261 & 0.076 & 0.086 & 0.417 & 0.779 & 0.765 & 0.647 \\
 & Aspect & 0.271 & 0.090 & 0.063 & 0.345 & 0.802 & 0.794 & 0.478 \\
 & Trait & 0.207 & 0.060 & 0.065 & 0.417 & 0.759 & 0.773 & 0.710 \\
\midrule
LoRA & Base & 0.224 & 0.050 & 0.036 & 0.524 & 0.769 & 0.752 & 0.846 \\
 & Paired & 0.249 & 0.049 & 0.120 & 0.500 & 0.738 & 0.744 & 1.020 \\
 & Aspect & 0.214 & 0.048 & 0.130 & 0.464 & 0.741 & 0.751 & 0.987 \\
 & Trait & 0.212 & 0.045 & 0.156 & 0.369 & 0.748 & 0.749 & 1.006 \\
\midrule
Steering & Base & 0.495 & 0.275 & 0.143 & 0.274 & 0.523 & 0.854 & 2.803 \\
 & Paired & 0.487 & 0.297 & 0.349 & 0.214 & 0.525 & 0.859 & 2.925 \\
 & Aspect & 0.502 & 0.290 & 0.159 & 0.226 & 0.532 & 0.860 & 2.874 \\
 & Trait & 0.503 & 0.280 & 0.443 & 0.143 & 0.556 & 0.845 & 3.112 \\
\midrule
LoReFT & Base & 0.244 & 0.088 & 0.060 & 0.440 & 0.772 & 0.767 & 0.548 \\
 & Paired & 0.276 & 0.099 & 0.070 & 0.405 & 0.766 & 0.786 & 0.564 \\
 & Aspect & 0.235 & 0.068 & 0.049 & 0.381 & 0.757 & 0.772 & 0.650 \\
 & Trait & 0.279 & 0.075 & 0.096 & 0.357 & 0.744 & 0.760 & 0.768 \\
\midrule
Identity & Reference & 0.403 & 0.133 & 0.521 & 0.286 & 0.225 & 0.763 & 1.257 \\
Shuffle & Reference & 0.367 & 0.204 & 0.125 & 0.286 & 0.483 & 0.668 & 1.221 \\
Target sample$^\dagger$ & Reference & 0.011 & -0.027 & 0.034 & 0.702 & 0.219 & 0.752 & 1.047 \\
\bottomrule
\end{tabular}%
}
\caption{Additional metrics for LinkedIn-to-Reddit transfer with the source post supplied, averaged over the 4 test cells. Topic JSD: topic distance to authentic Reddit posts. MMD$^2$: embedding distance to authentic Reddit posts. Calib.\ gap: difference in how often a platform classifier labels generated and authentic posts as Reddit. Feature cov.: share of style features shifted toward Reddit as much as in authentic posts. Distinct-2: share of unique word pairs. Self-sim.: average similarity among generated posts. Length ratio: generated length over authentic length.}
\label{tab:method_comparison_supp_with}
\end{table*}

\begin{table*}[t]
\centering
\small
\resizebox{\textwidth}{!}{%
\begin{tabular}{llrrrrrrr}
\toprule
Method & Variant & Topic JSD $\downarrow$ & MMD$^2$ $\downarrow$ & Calib.\ gap $\downarrow$ & Feature cov.\ $\uparrow$ & Distinct-2 $\uparrow$ & Self-sim.\ $\downarrow$ & Length ratio \\
\midrule
Direct prompt & Base / Paired & 0.559 & 0.447 & 0.445 & 0.143 & 0.416 & 0.945 & 3.156 \\
 & Aspect & 0.560 & 0.439 & 0.461 & 0.226 & 0.462 & 0.936 & 3.202 \\
 & Trait & 0.539 & 0.420 & 0.552 & 0.107 & 0.466 & 0.921 & 3.272 \\
\midrule
Soft prompt & Base & 0.256 & 0.082 & 0.073 & 0.405 & 0.814 & 0.793 & 0.415 \\
 & Paired & 0.265 & 0.069 & 0.094 & 0.440 & 0.759 & 0.762 & 0.689 \\
 & Aspect & 0.251 & 0.089 & 0.060 & 0.369 & 0.801 & 0.800 & 0.484 \\
 & Trait & 0.281 & 0.092 & 0.104 & 0.405 & 0.789 & 0.779 & 0.536 \\
\midrule
LoRA & Base & 0.150 & 0.037 & 0.133 & 0.440 & 0.742 & 0.769 & 0.971 \\
 & Paired & 0.188 & 0.048 & 0.169 & 0.429 & 0.739 & 0.756 & 0.988 \\
 & Aspect & 0.182 & 0.042 & 0.117 & 0.488 & 0.755 & 0.756 & 0.891 \\
 & Trait & 0.203 & 0.049 & 0.138 & 0.429 & 0.750 & 0.746 & 1.009 \\
\midrule
Steering & Base & 0.559 & 0.438 & 0.148 & 0.226 & 0.437 & 0.941 & 3.039 \\
 & Paired & 0.559 & 0.440 & 0.349 & 0.214 & 0.438 & 0.943 & 3.073 \\
 & Aspect & 0.559 & 0.422 & 0.167 & 0.202 & 0.491 & 0.930 & 3.026 \\
 & Trait & 0.546 & 0.409 & 0.372 & 0.119 & 0.493 & 0.911 & 3.220 \\
\midrule
LoReFT & Base & 0.291 & 0.103 & 0.086 & 0.393 & 0.764 & 0.784 & 0.543 \\
 & Paired & 0.257 & 0.097 & 0.138 & 0.405 & 0.772 & 0.788 & 0.511 \\
 & Aspect & 0.193 & 0.058 & 0.086 & 0.357 & 0.760 & 0.766 & 0.674 \\
 & Trait & 0.258 & 0.081 & 0.120 & 0.369 & 0.726 & 0.745 & 0.899 \\
\midrule
Identity & Reference & 0.403 & 0.133 & 0.521 & 0.286 & 0.225 & 0.763 & 1.257 \\
Shuffle & Reference & 0.367 & 0.204 & 0.125 & 0.286 & 0.483 & 0.668 & 1.221 \\
Target sample$^\dagger$ & Reference & 0.011 & -0.027 & 0.034 & 0.702 & 0.219 & 0.752 & 1.047 \\
\bottomrule
\end{tabular}%
}
\caption{Additional metrics for LinkedIn-to-Reddit transfer without the source post at inference. Columns are defined as in \autoref{tab:method_comparison_supp_with}.}
\label{tab:method_comparison_supp_without}
\end{table*}

\begin{table*}[t]
\centering
\small
\resizebox{\textwidth}{!}{%
\begin{tabular}{llrrrrrr}
\toprule
& & \multicolumn{3}{c}{Trained on annotations only} & \multicolumn{3}{c}{Trained on annotations and source post} \\
\cmidrule(lr){3-5}\cmidrule(lr){6-8}
Method & Variant & Target TRM $\downarrow$ & Source cosine $\uparrow$ & Retention $\uparrow$ & Target TRM $\downarrow$ & Source cosine $\uparrow$ & Retention $\uparrow$ \\
\midrule
Soft prompt & Aspect & 0.162\,{\scriptsize[0.108, 0.216]} & 0.769\,{\scriptsize[0.749, 0.790]} & 0.083\,{\scriptsize[0.055, 0.118]} & 0.161\,{\scriptsize[0.097, 0.241]} & 0.701\,{\scriptsize[0.677, 0.736]} & 0.020\,{\scriptsize[0.015, 0.024]} \\
 & Trait & 0.109\,{\scriptsize[0.050, 0.190]} & 0.738\,{\scriptsize[0.713, 0.766]} & 0.047\,{\scriptsize[0.036, 0.062]} & 0.102\,{\scriptsize[0.049, 0.170]} & 0.717\,{\scriptsize[0.684, 0.758]} & 0.028\,{\scriptsize[0.018, 0.040]} \\
\midrule
LoRA & Aspect & 0.059\,{\scriptsize[0.017, 0.121]} & 0.772\,{\scriptsize[0.754, 0.806]} & 0.062\,{\scriptsize[0.051, 0.077]} & 0.057\,{\scriptsize[0.032, 0.086]} & 0.710\,{\scriptsize[0.682, 0.756]} & 0.034\,{\scriptsize[0.023, 0.052]} \\
 & Trait & 0.058\,{\scriptsize[0.025, 0.099]} & 0.726\,{\scriptsize[0.701, 0.765]} & 0.044\,{\scriptsize[0.032, 0.059]} & 0.056\,{\scriptsize[0.026, 0.101]} & 0.713\,{\scriptsize[0.686, 0.761]} & 0.034\,{\scriptsize[0.026, 0.048]} \\
\midrule
Steering & Aspect & 0.651\,{\scriptsize[0.555, 0.770]} & 0.837\,{\scriptsize[0.801, 0.863]} & 0.429\,{\scriptsize[0.313, 0.526]} & 0.632\,{\scriptsize[0.533, 0.779]} & 0.838\,{\scriptsize[0.802, 0.860]} & 0.435\,{\scriptsize[0.321, 0.526]} \\
 & Trait & 0.661\,{\scriptsize[0.449, 0.863]} & 0.848\,{\scriptsize[0.789, 0.879]} & 0.431\,{\scriptsize[0.341, 0.507]} & 0.654\,{\scriptsize[0.454, 0.844]} & 0.846\,{\scriptsize[0.789, 0.877]} & 0.419\,{\scriptsize[0.334, 0.503]} \\
\midrule
LoReFT & Aspect & 0.071\,{\scriptsize[0.020, 0.127]} & 0.763\,{\scriptsize[0.744, 0.787]} & 0.059\,{\scriptsize[0.051, 0.066]} & 0.102\,{\scriptsize[0.044, 0.160]} & 0.717\,{\scriptsize[0.703, 0.745]} & 0.027\,{\scriptsize[0.021, 0.035]} \\
 & Trait & 0.113\,{\scriptsize[0.073, 0.155]} & 0.714\,{\scriptsize[0.688, 0.748]} & 0.024\,{\scriptsize[0.017, 0.031]} & 0.125\,{\scriptsize[0.061, 0.189]} & 0.697\,{\scriptsize[0.673, 0.732]} & 0.026\,{\scriptsize[0.020, 0.032]} \\
\bottomrule
\end{tabular}%
}
\caption{Effect of training the Aspect and Trait variants with the paired source post, for LinkedIn-to-Reddit transfer on the same 4 test cells as \autoref{tab:method_comparison}, with the source post supplied at inference. Brackets show 95\% intervals from 500 bootstrap resamples of cells. Adding the source post to training lowers source preservation for soft prompt tuning (Aspect) and LoReFT (Aspect, retention) and does not change target matching for any method.}
\label{tab:annotation_ablation}
\end{table*}

\subsection{Four-Platform Experiment (\autoref{sec:scale})}
\label{app:training-scale}

\paragraph{Data and split.}
After removing 51,600 posts with a repeated identifier or repeated text, the corpus contains 4,404,822 posts. The 75,000-post sample is drawn from it by a seeded post-identifier hash, with equal quotas for every subpopulation and platform and unused capacity redistributed. The 29 subpopulations are split by a seeded hash into 23 for training and 6 held out. Within the training subpopulations, a post-identifier hash assigns 85\% of posts to optimization and 15\% to checkpoint selection. A training example requires an annotated source post from another platform in the same cell, which yields 42,896 optimization and 7,456 development examples. 9,095 samples longer than the 256-token completion budget are truncated. Every post from a held-out subpopulation in the sample serves as a source post for any target platform on which its cell has at least one sampled post.

\paragraph{Training.}
LoReFT uses the settings in \autoref{tab:hyperparameters} with a 2,304-token sequence limit, on 4 NVIDIA RTX PRO 6000 GPUs. All four variants selected their final epoch, so development loss was still decreasing when training stopped at 12 epochs. Generation is limited to 256 new tokens.

\paragraph{References.}
In the 75,000-post sample, two thirds of the scored held-out cells have fewer than eight target-platform posts. With so few references, the Target sample reference repeats the same posts within a cell, and its TRM then depends on floating-point ties between identical posts rather than on the distributions. We therefore draw each cell's references from all target-platform posts of that subpopulation and topic in the deduplicated corpus, limited to 256 by the deterministic hash of \autoref{app:transfer-function-evaluation}. The generated outputs are unchanged. \autoref{tab:reference_pools} compares the two reference pools. Rescoring the original pools with the same pipeline reproduces the original report to four decimal places for every system except Target sample.

\begin{table}[ht]
\centering
\small
\resizebox{\columnwidth}{!}{%
\begin{tabular}{lrr}
\toprule
& Sample references & Full-corpus references \\
\midrule
Scored cells & 2,227 & 8,322 \\
Median references per cell & 6 & 79 \\
Cells with fewer than 8 references & 66\% & 4\% \\
Target sample TRM & 0.157 & 0.042 \\
LoReFT TRM (Base, with source post) & 0.148 & 0.115 \\
\bottomrule
\end{tabular}%
}
\caption{Reference pools for the four-platform experiment. With references from the sample, authentic text (Target sample) scores no better than LoReFT; with full-corpus references, it scores best, as it should.}
\label{tab:reference_pools}
\end{table}

\paragraph{Aggregate results.}
\autoref{tab:scale} gives target TRM and source cosine similarity for each LoReFT variant and baseline, with and without the source post at inference.

\begin{table}[t]
\centering
\small
\resizebox{\linewidth}{!}{%
\begin{tabular}{lrrrr}
\toprule
& \multicolumn{2}{c}{With source post} & \multicolumn{2}{c}{Without source post} \\
\cmidrule(lr){2-3}\cmidrule(lr){4-5}
Variant & Target TRM $\downarrow$ & Source cosine $\uparrow$ & Target TRM $\downarrow$ & Source cosine $\uparrow$ \\
\midrule
Base & 0.115\,{\scriptsize[0.113, 0.118]} & 0.754\,{\scriptsize[0.753, 0.755]} & 0.109\,{\scriptsize[0.106, 0.111]} & 0.720\,{\scriptsize[0.719, 0.722]} \\
Paired & 0.109\,{\scriptsize[0.106, 0.111]} & 0.729\,{\scriptsize[0.728, 0.730]} & 0.113\,{\scriptsize[0.111, 0.116]} & 0.719\,{\scriptsize[0.718, 0.721]} \\
Aspect & 0.107\,{\scriptsize[0.104, 0.109]} & 0.729\,{\scriptsize[0.727, 0.730]} & 0.109\,{\scriptsize[0.107, 0.112]} & 0.720\,{\scriptsize[0.719, 0.722]} \\
Trait & 0.107\,{\scriptsize[0.105, 0.110]} & 0.728\,{\scriptsize[0.727, 0.730]} & 0.110\,{\scriptsize[0.107, 0.112]} & 0.719\,{\scriptsize[0.717, 0.720]} \\
\midrule
Identity & 0.162\,{\scriptsize[0.156, 0.168]} & 1.000\,{\scriptsize[1.000, 1.000]} & 0.162\,{\scriptsize[0.156, 0.168]} & 1.000\,{\scriptsize[1.000, 1.000]} \\
Shuffle & 0.399\,{\scriptsize[0.395, 0.403]} & 0.616\,{\scriptsize[0.615, 0.617]} & 0.399\,{\scriptsize[0.395, 0.403]} & 0.616\,{\scriptsize[0.615, 0.617]} \\
Target sample$^\dagger$ & 0.042\,{\scriptsize[0.041, 0.044]} & 0.714\,{\scriptsize[0.713, 0.716]} & 0.042\,{\scriptsize[0.041, 0.044]} & 0.714\,{\scriptsize[0.713, 0.716]} \\
\bottomrule
\end{tabular}%
}
\caption{LoReFT on the full four-platform corpus. Values are means over 8,322 subpopulation--topic--direction cells, covering 28,352 source posts with four candidates each; brackets show 95\% intervals from 500 bootstrap resamples of cells. Per-direction values are in \autoref{tab:scale_directions}.}
\label{tab:scale}
\end{table}

\paragraph{Results by direction, target platform, and subpopulation.}
\autoref{tab:scale_directions} gives target TRM for each direction, and \autoref{tab:scale_breakdown} gives the gap between LoReFT and Target sample for each target platform and held-out subpopulation.

\begin{table*}[t]
\centering
\small
\resizebox{\textwidth}{!}{%
\begin{tabular}{lrrrrrrrr}
\toprule
Direction & Cells & Base & Paired & Aspect & Trait & Identity & Shuffle & Target sample \\
\midrule
LinkedIn $\rightarrow$ Quora & 525 & 0.113\,{\tiny[0.101, 0.126]} & 0.110\,{\tiny[0.099, 0.120]} & 0.111\,{\tiny[0.101, 0.122]} & 0.112\,{\tiny[0.102, 0.121]} & 0.227\,{\tiny[0.200, 0.254]}$^{146}$ & 0.423 & 0.044 \\
LinkedIn $\rightarrow$ Reddit & 634 & 0.097\,{\tiny[0.088, 0.107]} & 0.108\,{\tiny[0.099, 0.117]} & 0.102\,{\tiny[0.093, 0.112]} & 0.097\,{\tiny[0.090, 0.105]} & 0.232\,{\tiny[0.210, 0.259]}$^{182}$ & 0.342 & 0.041 \\
LinkedIn $\rightarrow$ X & 684 & 0.099\,{\tiny[0.089, 0.109]} & 0.095\,{\tiny[0.088, 0.103]} & 0.090\,{\tiny[0.083, 0.099]} & 0.092\,{\tiny[0.084, 0.100]} & 0.142\,{\tiny[0.122, 0.163]}$^{194}$ & 0.377 & 0.036 \\
Quora $\rightarrow$ LinkedIn & 501 & 0.171\,{\tiny[0.157, 0.187]} & 0.138\,{\tiny[0.124, 0.151]} & 0.127\,{\tiny[0.117, 0.139]} & 0.127\,{\tiny[0.115, 0.140]} & 0.195\,{\tiny[0.174, 0.221]}$^{152}$ & 0.448 & 0.056 \\
Quora $\rightarrow$ Reddit & 806 & 0.093\,{\tiny[0.085, 0.101]} & 0.096\,{\tiny[0.089, 0.105]} & 0.096\,{\tiny[0.089, 0.103]} & 0.099\,{\tiny[0.090, 0.107]} & 0.107\,{\tiny[0.097, 0.120]}$^{238}$ & 0.343 & 0.038 \\
Quora $\rightarrow$ X & 731 & 0.101\,{\tiny[0.093, 0.109]} & 0.097\,{\tiny[0.088, 0.105]} & 0.094\,{\tiny[0.086, 0.101]} & 0.097\,{\tiny[0.088, 0.105]} & 0.140\,{\tiny[0.126, 0.155]}$^{205}$ & 0.385 & 0.036 \\
Reddit $\rightarrow$ LinkedIn & 596 & 0.155\,{\tiny[0.142, 0.168]} & 0.131\,{\tiny[0.120, 0.143]} & 0.132\,{\tiny[0.120, 0.144]} & 0.134\,{\tiny[0.123, 0.147]} & 0.234\,{\tiny[0.208, 0.262]}$^{155}$ & 0.464 & 0.055 \\
Reddit $\rightarrow$ Quora & 796 & 0.117\,{\tiny[0.109, 0.126]} & 0.113\,{\tiny[0.105, 0.123]} & 0.108\,{\tiny[0.100, 0.117]} & 0.108\,{\tiny[0.100, 0.116]} & 0.119\,{\tiny[0.105, 0.134]}$^{211}$ & 0.431 & 0.042 \\
Reddit $\rightarrow$ X & 841 & 0.105\,{\tiny[0.096, 0.116]} & 0.087\,{\tiny[0.081, 0.094]} & 0.089\,{\tiny[0.082, 0.095]} & 0.085\,{\tiny[0.079, 0.092]} & 0.161\,{\tiny[0.145, 0.178]}$^{218}$ & 0.382 & 0.037 \\
X $\rightarrow$ LinkedIn & 647 & 0.145\,{\tiny[0.134, 0.157]} & 0.142\,{\tiny[0.130, 0.154]} & 0.137\,{\tiny[0.127, 0.150]} & 0.144\,{\tiny[0.132, 0.157]} & 0.140\,{\tiny[0.120, 0.158]}$^{170}$ & 0.454 & 0.050 \\
X $\rightarrow$ Quora & 723 & 0.112\,{\tiny[0.102, 0.122]} & 0.109\,{\tiny[0.101, 0.117]} & 0.116\,{\tiny[0.107, 0.127]} & 0.114\,{\tiny[0.106, 0.125]} & 0.153\,{\tiny[0.136, 0.169]}$^{146}$ & 0.434 & 0.043 \\
X $\rightarrow$ Reddit & 838 & 0.106\,{\tiny[0.098, 0.114]} & 0.098\,{\tiny[0.091, 0.106]} & 0.099\,{\tiny[0.092, 0.106]} & 0.097\,{\tiny[0.090, 0.105]} & 0.146\,{\tiny[0.127, 0.164]}$^{192}$ & 0.353 & 0.040 \\
\bottomrule
\end{tabular}%
}
\caption{Target TRM by direction for the experiment in \autoref{sec:scale}. Cells are the subpopulation--topic cells scored in that direction. Base, Paired, Aspect, and Trait are LoReFT variants with the source post supplied. Brackets show 95\% intervals from 500 bootstrap resamples of cells. Identity is scored only in cells with at least four source posts; superscripts give that number of cells.}
\label{tab:scale_directions}
\end{table*}

\begin{table}[ht]
\centering
\small
\resizebox{\columnwidth}{!}{%
\begin{tabular}{lrr}
\toprule
& Cells & TRM gap to Target sample \\
\midrule
\multicolumn{3}{l}{\textit{Target platform}} \\
LinkedIn & 1,744 & 0.102\,{\scriptsize[0.096, 0.110]} \\
Reddit & 2,278 & 0.060\,{\scriptsize[0.054, 0.065]} \\
Quora & 2,044 & 0.071\,{\scriptsize[0.066, 0.077]} \\
X & 2,256 & 0.066\,{\scriptsize[0.060, 0.071]} \\
\midrule
\multicolumn{3}{l}{\textit{Held-out subpopulation}} \\
Content creators & 1,423 & 0.076\,{\scriptsize[0.070, 0.084]} \\
CTOs & 1,442 & 0.067\,{\scriptsize[0.060, 0.073]} \\
Family caregivers & 1,177 & 0.069\,{\scriptsize[0.062, 0.077]} \\
Financial advisors & 1,395 & 0.070\,{\scriptsize[0.063, 0.077]} \\
Growth marketers & 1,372 & 0.075\,{\scriptsize[0.068, 0.082]} \\
Venture capitalists & 1,513 & 0.079\,{\scriptsize[0.072, 0.086]} \\
\bottomrule
\end{tabular}%
}
\caption{Difference between the target TRM of LoReFT (Base variant, with the source post) and that of Target sample, by target platform and by held-out subpopulation. Brackets show 95\% intervals from 500 bootstrap resamples of cells.}
\label{tab:scale_breakdown}
\end{table}

\section{Trait Extraction}
\label{app:trait-extraction}

A trait profile (\autoref{sec:layers}) describes who a subpopulation is on a
platform: its dispositions, values, concerns and stances, written as text in
fixed sections so that every trait can be read, cited and edited. One profile
is built per platform-specific sample, 29 subpopulations on four platforms,
116 in all. A profile is a list of sections, five on LinkedIn and seven on
Reddit, Quora and X (\autoref{app:traits} names them); each section carries
six keyword tags, six descriptions of one paragraph each, a confidence score
from 0 to 100 and the model's stated reasoning for that score. Across the 116
profiles there are 4,519 tag units, each tag with its description; these are
the units that the alignment and the constancy measurement of
\autoref{app:traits} compare across platforms.

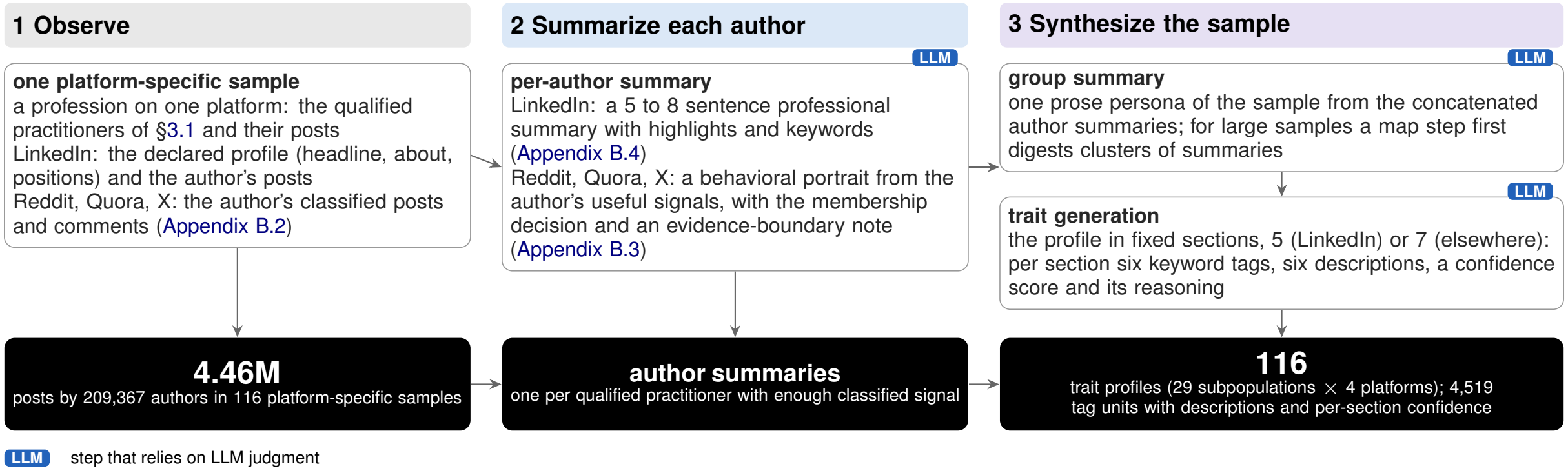
\begin{figure*}[t]
\centering
\definecolor{hdrGray}{RGB}{232,232,232}%
\definecolor{hdrBlue}{RGB}{219,232,247}%
\definecolor{hdrPurple}{RGB}{230,224,243}%
\definecolor{badgeLLM}{RGB}{34,98,186}%
\begin{tikzpicture}[
  font=\sffamily\fontsize{6}{7}\selectfont,
  execute at begin node={\hyphenpenalty=10000\exhyphenpenalty=10000\relax},
  >={Stealth[length=3.5pt,width=3pt]},
  hdr/.style={rounded corners=2pt, inner xsep=2.5pt, inner ysep=2.5pt, minimum height=0.46cm, anchor=north, align=left,
              font=\sffamily\fontsize{7}{7.5}\selectfont\bfseries},
  box/.style={draw=black!40, line width=0.3pt, rounded corners=3pt, fill=white, inner xsep=2.5pt, inner ysep=3pt,
              anchor=north, align=left, text=black!85},
  outbox/.style={fill=black, text=white, rounded corners=3pt, inner xsep=2.5pt, inner ysep=2.5pt, anchor=north, align=center,
              minimum height=0.95cm, font=\sffamily\fontsize{5}{5.8}\selectfont},
  badge/.style={font=\sffamily\fontsize{4.5}{4.5}\selectfont\bfseries, text=white, rounded corners=1.5pt, inner xsep=2pt,
                inner ysep=0.9pt, anchor=east},
  llm/.style={badge, fill=badgeLLM},
  flow/.style={->, line width=0.4pt, draw=black!60},
  c1/.style={text width=4.6cm}, c2/.style={text width=4.6cm}, c3/.style={text width=5.6cm},
  node distance=0.25cm,
]
\def\ttl#1{\textbf{#1}}
\def\big#1{{\fontsize{9}{9}\selectfont\bfseries #1}}
\def\med#1{{\fontsize{7}{7}\selectfont\bfseries #1}}
\def\leg{\sffamily\fontsize{5}{5}\selectfont}
\node[hdr, c1, fill=hdrGray]   (c1h) at (2.4,0)  {1 Observe};
\node[hdr, c2, fill=hdrBlue]   (c2h) at (7.5,0)  {2 Summarize each author};
\node[hdr, c3, fill=hdrPurple] (c3h) at (13.1,0) {3 Synthesize the sample};
\node[box, c1, below=0.15cm of c1h] (c1b1) {\ttl{one platform-specific sample}\\a profession on one platform: the qualified practitioners of \S\ref{sec:practitioners} and their posts\\LinkedIn: the declared profile (headline, about, positions) and the author's posts\\Reddit, Quora, X: the author's classified posts and comments (\autoref{app:signal-classification})};
\node[box, c2, below=0.15cm of c2h] (c2b1) {\ttl{per-author summary}\\LinkedIn: a 5 to 8 sentence professional summary with highlights and keywords (\autoref{app:linkedin-summary})\\Reddit, Quora, X: a behavioral portrait from the author's useful signals, with the membership decision and an evidence-boundary note (\autoref{app:profile-qualification})};
\node[llm] at ([xshift=-3pt,yshift=1.5pt]c2b1.north east) {LLM};
\node[box, c3, below=0.15cm of c3h] (c3b1) {\ttl{group summary}\\one prose persona of the sample from the concatenated author summaries; for large samples a map step first digests clusters of summaries};
\node[llm] at ([xshift=-3pt,yshift=1.5pt]c3b1.north east) {LLM};
\node[box, c3, below=of c3b1] (c3b2) {\ttl{trait generation}\\the profile in fixed sections, 5 (LinkedIn) or 7 (elsewhere): per section six keyword tags, six descriptions, a confidence score and its reasoning};
\node[llm] at ([xshift=-3pt,yshift=1.5pt]c3b2.north east) {LLM};
\draw[flow] (c3b1) -- (c3b2);
\draw[flow] (c1b1.east) -- (c2b1.west);
\draw[flow] (c2b1.east) -- (c3b1.west|-c2b1.east);
\path let \p1=(c1b1.south), \p2=(c2b1.south), \p3=(c3b2.south), \n1={min(\y1,\y2,\y3)-8pt} in coordinate (rowtop) at (0,\n1);
\node[outbox, c1] (c1o) at (c1h.north |- rowtop) {\big{4.46M}\\posts by 209,367 authors in 116 platform-specific samples};
\node[outbox, c2] (c2o) at (c2h.north |- rowtop) {\med{author summaries}\\one per qualified practitioner with enough classified signal};
\node[outbox, c3] (c3o) at (c3h.north |- rowtop) {\big{116}\\trait profiles (29 subpopulations $\times$ 4 platforms); 4,519 tag units with descriptions and per-section confidence};
\draw[flow] (c1b1.south) -- (c1o.north);
\draw[flow] (c2b1.south) -- (c2o.north);
\draw[flow] (c3b2.south) -- (c3o.north);
\draw[flow] (c1o.east) -- (c2o.west);
\draw[flow] (c2o.east) -- (c3o.west);
\node[llm, anchor=north west] (l1) at ([yshift=-0.18cm]c1o.south west) {LLM};
\node[font=\leg, anchor=base west] at ([xshift=2pt]l1.base east) {step that relies on LLM judgment};
\end{tikzpicture}%
\caption{Trait extraction. A platform-specific sample (1) is summarized one
author at a time (2) and then synthesized (3): a group-summary call writes one
persona of the sample from the author summaries, and a trait-generation call
writes the sectioned profile with six tags, six descriptions and a confidence
score per section. The bottom row gives the output of each stage.}
\label{fig:traits}
\end{figure*}

The profile is built in three steps (\autoref{fig:traits}), all on Claude
Sonnet 4.6. First, the sample is observed: the qualified practitioners of
\autoref{sec:practitioners} and their posts, which on LinkedIn are the
declared profile (headline, about, positions) and the author's posts, and on
Reddit, Quora and X the author's posts and comments as classified against the
rubric (\autoref{app:signal-classification}). Second, each author is
summarized: on LinkedIn into a professional summary with highlights and
keywords (\autoref{app:linkedin-summary}); on the other three platforms into
a behavioral portrait drawn from the author's useful signals, together with
the membership decision and a note on what the evidence does not support
(\autoref{app:profile-qualification}). Third, the sample is synthesized: a
group-summary call writes one prose persona of the sample from the
concatenated author summaries, with a map step that first digests clusters of
summaries when a sample is too large for one call, and a trait-generation
call then writes the sectioned profile from that material, scoring its own
confidence in each section. The released profile is the output of that call;
no profile is revised after generation, and a trait's evidence is the author
summaries it was written from rather than individual posts.

\begin{figure*}[p]
\centering
\includegraphics[width=\textwidth]{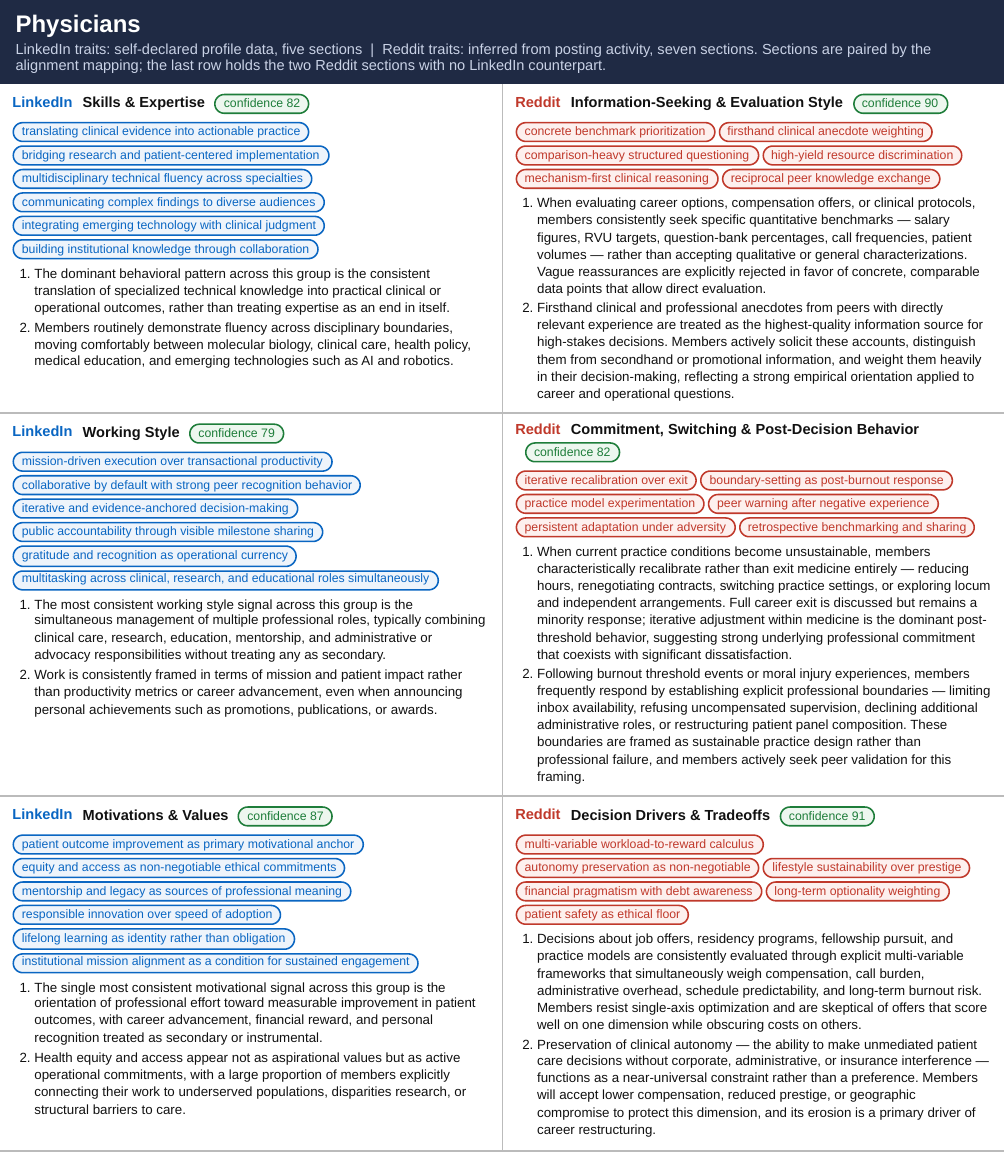}
\caption{One subpopulation's released trait profiles, physicians on LinkedIn and on Reddit, verbatim from the dataset
(part one of two; continued in \autoref{fig:trait-pair-b}). Each panel is one section: its title, the model's confidence
(0 to 100), its six keyword tags, and the first two of its six descriptions. The two instruments have different sections
(five self-declared on LinkedIn, seven activity-inferred on Reddit), so LinkedIn sections are placed beside the inferred
section they map to most often (\autoref{app:traits}); the two Reddit sections with no counterpart close the figure. Read
across: on LinkedIn the physicians are mission-driven, equity-minded and mentoring, and announce milestones in public; on
Reddit the same profession runs on a burnout baseline, weighs compensation and autonomy in explicit calculations, and
distrusts institutions; evidence-anchored decisions, patient outcomes as the ethical floor and administrative burden as the
recurring frustration appear on both, which is the constant core of \autoref{app:cases}.}
\label{fig:trait-pair}
\end{figure*}

Two properties of this procedure matter for how the profiles are read. The
two instruments differ: LinkedIn profiles summarize what practitioners
declare about themselves, the other three what they do in their posts, which
is why the sections differ and why \autoref{app:traits} aligns profiles by
meaning rather than by section. And the model knows which platform it is
summarizing: samples are built per platform, and the confidence reasoning
refers to the platform's own presentation (for LinkedIn, that self-presentation
overrepresents collaborative and public-facing expertise). The traits are
therefore a platform-aware reading of each sample, and the constancy results of
\autoref{app:traits} are measured on them as released. \autoref{fig:trait-pair}
shows one released profile pair, physicians on LinkedIn and on Reddit.

\begin{figure*}[p]
\centering
\includegraphics[width=\textwidth]{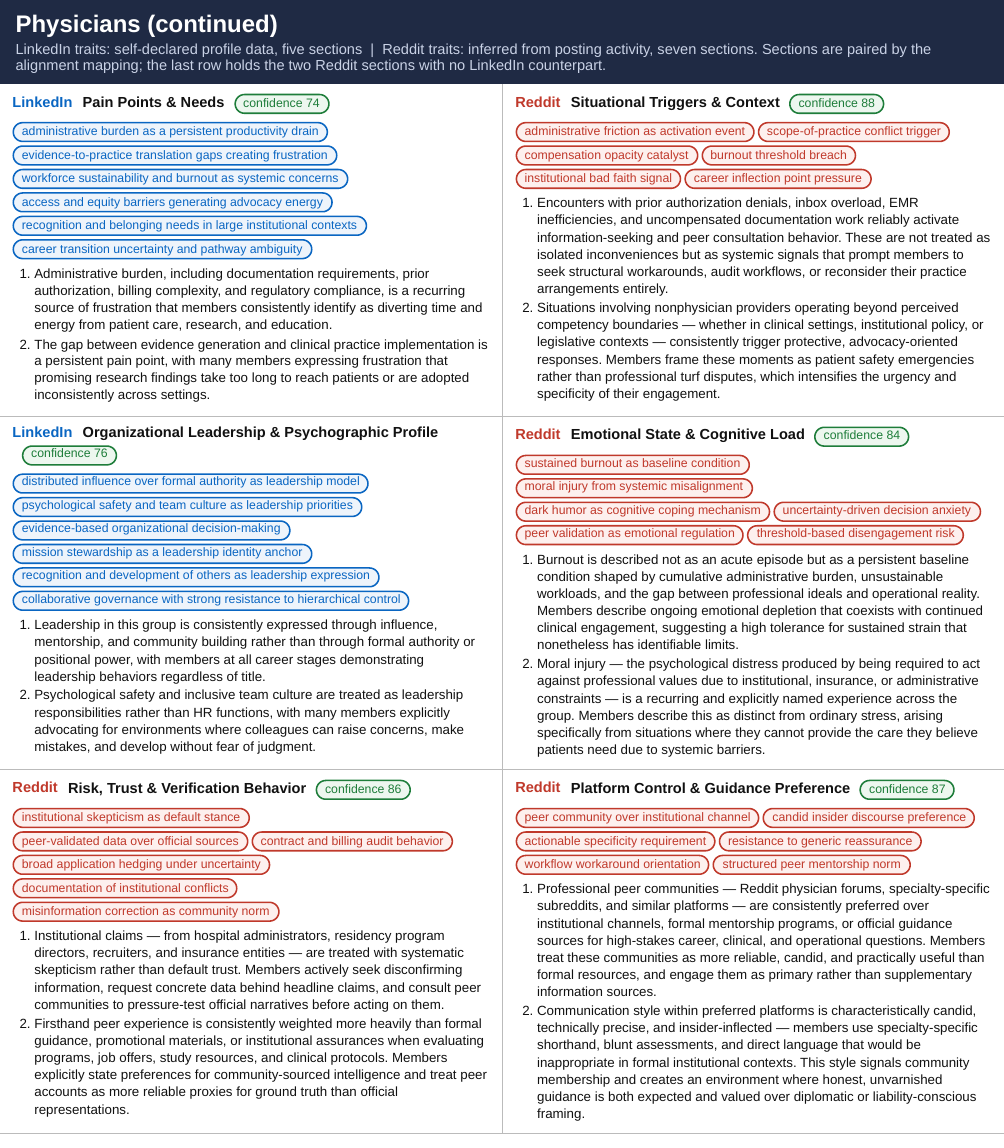}
\caption{Physicians on LinkedIn and Reddit, continued from \autoref{fig:trait-pair}: pain points beside situational
triggers, organizational leadership beside emotional state, and the two Reddit-only sections, risk and trust and platform
control.}
\label{fig:trait-pair-b}
\end{figure*}
\section{Supplementary Material for \autoref{sec:measurement}}
\label{app:s4}

\paragraph{Cells per pair.}
\begin{table}[t]
\centering\small
\begin{tabular}{lr}
\toprule
Pair & Cells ($m=\mMin$) \\
\midrule
\pRX & \covPairRX \\
\pRQ & \covPairRQ \\
\pQX & \covPairQX \\
\pLX & \covPairLX \\
\pLR & \covPairLR \\
\pLQ & \covPairLQ \\
\bottomrule
\end{tabular}
\caption{Cells with at least $m$ posts on both platforms of each pair. Every pair involving LinkedIn rests on fewer cells, and \pLQ{} is the thinnest.}
\label{tab:coverage}
\end{table}

\paragraph{Classifier two-sample test.}
For each pair we draw up to 100 posts per platform per cell and fit a logistic regression on TF-IDF unigrams and bigrams. Authors are assigned wholly to training or test, so author identity is unusable, and a within-cell shuffled-label control averages \auditNullLo{} to \auditNullHi{} over \auditNShuffles{} shuffles. Five conditions: \emph{raw} text; \emph{stripped} of URLs, mentions, hashtags and retweet markers; \emph{cleaned} of HTML entities, date strings and boilerplate; \emph{matched}, which also equalizes word-count distributions within each cell; and \emph{style}, which uses only function-word, punctuation and surface-count features. Stripping artefacts matters most for the pairs involving X (\pLX{} drops \dropStrLX{}, \pRX{} \dropStrRX{}, \pQX{} \dropStrQX{}; every pair without X at most \dropStrLowMax{}), and length matching costs \pQX{} and \pRQ{} most (\dropMatQX{} and \dropMatRQ{}). An independent re-run on a fresh sample and author split reproduces these accuracies to within \auditAccDiffMax{} (\autoref{app:robust}).
\begin{table}[t]
\centering\footnotesize
\resizebox{\columnwidth}{!}{%
\begin{tabular}{lccccc}
\toprule
Pair & Raw & Stripped & Cleaned & Matched & Style \\
\midrule
\pLR & \accLRRaw & \accLRStr & \accLRCln & \accLRMat & \accLRSty \\
\pLQ & \accLQRaw & \accLQStr & \accLQCln & \accLQMat & \accLQSty \\
\pLX & \accLXRaw & \accLXStr & \accLXCln & \accLXMat & \accLXSty \\
\pRQ & \accRQRaw & \accRQStr & \accRQCln & \accRQMat & \accRQSty \\
\pRX & \accRXRaw & \accRXStr & \accRXCln & \accRXMat & \accRXSty \\
\pQX & \accQXRaw & \accQXStr & \accQXCln & \accQXMat & \accQXSty \\
\bottomrule
\end{tabular}}
\caption{Accuracy of predicting platform for held-out authors within matched cells (chance $=0.5$; 95\% author-bootstrap half-width at most \ciHalfMax{}; test sets of \nTestQXMat{} to \nTestRXCln{} posts).}
\label{tab:c2st}
\end{table}

\paragraph{Divergence against a floor.}
For each pair and cell we compute unigram Jensen-Shannon divergence \citep{lin1991divergence}, cosine distance between mean sentence embeddings, and RBF-kernel maximum mean discrepancy \citep{gretton2012kernel} on the same embeddings (median-heuristic bandwidth), from up to 300 posts per platform. Each platform's sample is split into two author-disjoint halves, the statistic is computed between the halves and averaged over the two platforms (the floor); the cross-platform statistic uses platform-specific samples of that same size, and the excess is cross-platform minus floor. The main results use the \nCommonCells{} cells observed on all four platforms. Every pair diverges above its floor on every statistic: the cross-platform value exceeds the floor in at least \shareMin\% of cells and every interval excludes zero.
\begin{table}[t]
\centering\footnotesize
\resizebox{\columnwidth}{!}{%
\begin{tabular}{lccc}
\toprule
Pair & Unigram JSD & Embedding cosine & MMD \\
\midrule
\pLR & \jsdExLR{} (\jsdRatioLR) & \cosExLR{} (\cosRatioLR) & \mmdExLR{} (\mmdRatioLR) \\
\pLQ & \jsdExLQ{} (\jsdRatioLQ) & \cosExLQ{} (\cosRatioLQ) & \mmdExLQ{} (\mmdRatioLQ) \\
\pLX & \jsdExLX{} (\jsdRatioLX) & \cosExLX{} (\cosRatioLX) & \mmdExLX{} (\mmdRatioLX) \\
\pRQ & \jsdExRQ{} (\jsdRatioRQ) & \cosExRQ{} (\cosRatioRQ) & \mmdExRQ{} (\mmdRatioRQ) \\
\pRX & \jsdExRX{} (\jsdRatioRX) & \cosExRX{} (\cosRatioRX) & \mmdExRX{} (\mmdRatioRX) \\
\pQX & \jsdExQX{} (\jsdRatioQX) & \cosExQX{} (\cosRatioQX) & \mmdExQX{} (\mmdRatioQX) \\
\bottomrule
\end{tabular}}
\caption{Excess divergence over the within-platform floor (cross-platform ratio to the floor in parentheses) on the \nCommonCells{} common cells. 95\% bootstrap half-widths over cells are at most \ciHalfJsd{}, \ciHalfCos{} and \ciHalfMmd{} respectively.}
\label{tab:divergence}
\end{table}

\begin{figure}[!ht]
\centering
\includegraphics[width=\columnwidth]{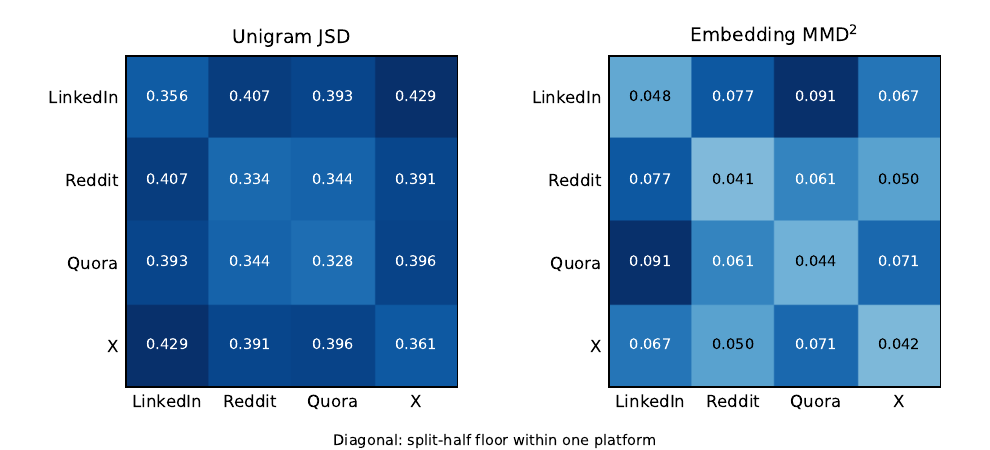}
\caption{Mean divergence between platforms on the common cells; the diagonal is the within-platform floor.}
\label{fig:divergence}
\end{figure}

\paragraph{Stylometric distance.}
\begin{table}[t]
\centering\footnotesize
\resizebox{\columnwidth}{!}{%
\begin{tabular}{lcccc}
\toprule
Pair & Burrows' Delta [95\% CI] & All features & Topics: cross $>$ both & Profession $r$ \\
\midrule
\pLR & \burLR{} [\burLoLR, \burHiLR] & \alldLR & \topicsGtLR & \profRLR \\
\pLQ & \burLQ{} [\burLoLQ, \burHiLQ] & \alldLQ & \topicsGtLQ & \profRLQ \\
\pQX & \burQX{} [\burLoQX, \burHiQX] & \alldQX & \topicsGtQX & \profRQX \\
\pRX & \burRX{} [\burLoRX, \burHiRX] & \alldRX & \topicsGtRX & \profRRX \\
\pRQ & \burRQ{} [\burLoRQ, \burHiRQ] & \alldRQ & \topicsGtRQ & \profRRQ \\
\pLX & \burLX{} [\burLoLX, \burHiLX] & \alldLX & \topicsGtLX & \profRLX \\
\bottomrule
\end{tabular}}
\caption{Stylistic distance between platforms, averaged over \nProf{} professions. ``Topics'' is the share of topics where the cross-platform distance exceeds the distance between halves of each platform (about \topicsChance{} if platforms were exchangeable). ``Profession $r$'' is the mean correlation of the platform shift across professions.}
\label{tab:style}
\end{table}

\begin{table}[t]
\centering\footnotesize
\begin{tabular}{lccc}
\toprule
Variance share ($\varepsilon^2$) & Platform & Profession & Topic \\
\midrule
Cell profiles & \epsCellPlat & \epsCellProf & \epsCellTopic \\
Single posts & \epsPostPlat & \epsPostProf & \epsPostTopic \\
\bottomrule
\end{tabular}
\caption{Share of style variance explained by each factor, averaged over feature families.}
\label{tab:stylevar}
\end{table}

\begin{figure*}[t]
\centering
\includegraphics[width=\textwidth]{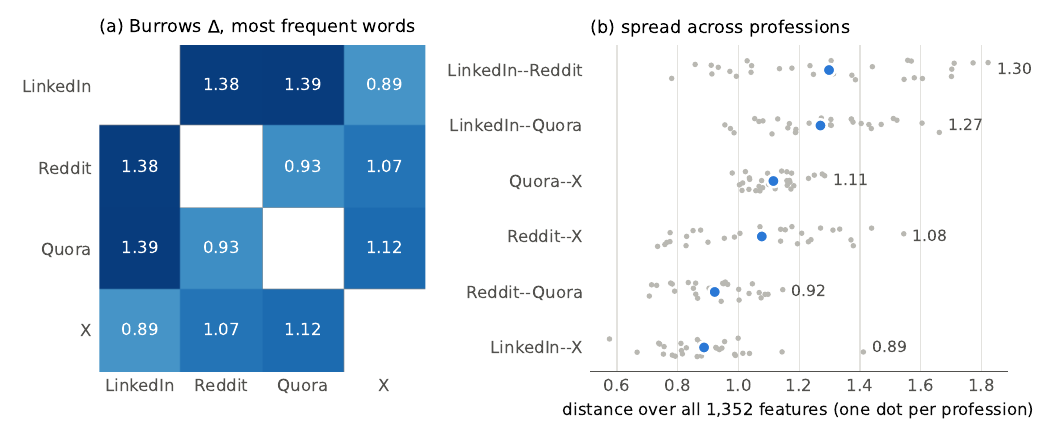}
\caption{Stylistic distance between platforms over all \nFeat{} features: (a) Burrows' Delta over the most frequent words, mean over \nProf{} professions; (b) spread across professions for each pair.}
\label{fig:style}
\end{figure*}
At the level of individual authors, profession effects within a platform ($\omega^2$ from \omAudMin{} to \omAudMax{}) are of the same order as the platform effect (\omPlat{}), and profession is only weakly recoverable once topic is fixed (top-1 identification \idTopAll{} against \idChance{} chance). Distance and recoverability need not agree: \pLX{} is the closest pair in style, yet style features alone still separate it at \accLXSty{} (\autoref{tab:c2st}).

\paragraph{Behavioral divergence, all dimensions.}
\autoref{fig:behavior_all}, in the body, reports every behavior of the
codebook on the four platforms. Six of the seven front-stage moves peak on
LinkedIn; the exception is citing one's own credentials, which peaks on
Reddit. Five of the eight back-stage moves peak on Reddit and one, talking
about one's own feelings, is tied between Reddit and Quora; the remaining
two, correcting another writer and swearing, peak on Quora. The behaviors
that hold across platforms, within ten points on all four, are the rare ones
(admitting a mistake, criticizing one's own employer, talking about
feelings, joking, arguing against the mainstream) and first-person
storytelling. The twelve behaviors with the largest gaps form the shift
profile whose cross-profession agreement is the last column of
\autoref{tab:robust}; the mean total variation between each pair of
platforms over the seventeen dimensions is its first column.

\subsection{Two Cases: Physicians}
\label{app:cases}
The aggregate numbers of \autoref{sec:measurement} say a profession keeps its concerns and changes everything around them. Two cases show what that looks like: physicians across the four platforms, and physicians on one topic (\autoref{tab:cell}).

\paragraph{One subpopulation across four platforms.} Physicians put
patient outcomes first, anchor decisions in evidence and resent
administrative burden on every platform; all three themes appear in each
of their four trait profiles with verbatim evidence. Around that core,
what they write about and how they present themselves moves with the
platform (\autoref{tab:physician}). On LinkedIn physicians write about
milestones and conferences, and sound enthusiastic and name their
hospital at more than twice their own average. On X they debate AI's
impact and FDA decisions, speak in absolutes and frame the field's news
by what breaks. On Reddit they write about exams, fellowships and fees in
casual language and disclose failure at twice their average. On Quora
they answer lay questions about entering medicine and paying for care,
demonstrate expertise and correct the questioner. The same pattern holds
for the other six professions in \autoref{tab:subpops}, one per
occupational domain.
\begin{table}[t]
\centering\footnotesize
\renewcommand{\arraystretch}{1.1}
\resizebox{\linewidth}{!}{%
\begin{tabular}{@{}p{1.2cm}p{2.6cm}p{3.4cm}@{}}
\toprule
Platform & Subjects raised most & Does more than its own average (\%) \\
\midrule
LinkedIn & hospital milestones; oncology conference participation & expresses enthusiasm (78 vs 31); names own employer (79 vs 33) \\
X & ai impact debate; fda approval decisions & speaks in absolutes (48 vs 34); frames by what breaks (50 vs 38) \\
Reddit & usmle exam preparation experiences; pediatrics specialty and fellowship decisions & writes casually (74 vs 37); discloses failure or struggle (32 vs 14) \\
Quora & pursuing medical school decision; us healthcare insurance costs & demonstrates expertise (73 vs 44); corrects someone (40 vs 26) \\
\bottomrule
\end{tabular}%
}
\caption{Physicians on four platforms. \emph{Subjects}: the two topics the physician platform-specific sample over-indexes on most relative to the other platforms. \emph{Does more}: the share of the platform-specific sample\textquotesingle s posts carrying the behavior, against the physicians\textquotesingle{} own four-platform average. On every platform the trait profiles express patient outcomes drive professional choices; evidence anchors important decisions; administrative burden causes frustration (\autoref{tab:subpops}).}
\label{tab:physician}
\end{table}

\paragraph{One subpopulation on one topic.} Holding the subject fixed
removes the last alternative explanation. \autoref{tab:cell} takes
every post physicians wrote on \emph{AI in clinical care}: \clNtotal{}
posts after the filters of \autoref{app:filters} (\clNL{} on LinkedIn,
\clNX{} on X, \clNR{} on Reddit, \clNQ{} on Quora). The pattern holds: clinical effectiveness, real-world evidence, human oversight,
workflow integration, administrative efficiency, health-data privacy and
clinical autonomy are the terms in which all four platforms discuss the
subject. What varies is what physicians do with it. On LinkedIn most
posts endorse AI, most name the author's hospital, and almost none
points out a problem. On Reddit a minority endorse, half point out a
problem, a third hedge, and half write casually. On Quora most posts
demonstrate expertise and half correct another writer, while only a few
name an employer. Individual posts read as the rows predict
(\autoref{fig:teaser} shows four more from the same cell, tagged
against the codebook):
\begin{itemize}\setlength{\itemsep}{1pt}
  \item \emph{LinkedIn:} ``Proud of the work we're doing in AI at
  [hospital]. Transforming healthcare requires careful and thoughtful
  approaches to innovation.''
  \item \emph{X:} ``The best near-term AI opportunity in healthcare is
  the unglamorous admin layer: prior auth, eligibility, claim edits, and
  denial follow-up. ROI is measurable, clinical risk is lower.''
  \item \emph{Reddit:} ``Serious question, outside of note-writing
  tools, are people actually using AI in their day-to-day clinical
  work?''
  \item \emph{Quora:} ``I assume AI is going to increase claim denials,
  being better at finding new ways to deny patients care.''
\end{itemize}
\begin{table}[t]
\centering\footnotesize
\setlength{\tabcolsep}{3pt}
\begin{tabular}{@{}lrrrr@{}}
\toprule
Behavior (\% of posts) & LI & X & RD & QU \\
\midrule
Endorses the subject & \textbf{\clEndorseL} & \clEndorseX & \clEndorseR & \clEndorseQ \\
Points out problems & \clSkepL & \clSkepX & \textbf{\clSkepR} & \clSkepQ \\
Frames by what breaks & \clProbL & \clProbX & \textbf{\clProbR} & \clProbQ \\
Hedges & \clHedgeL & \clHedgeX & \textbf{\clHedgeR} & \clHedgeQ \\
Corrects someone & \clPushL & \clPushX & \textbf{\clPushR} & \textbf{\clPushQ} \\
Demonstrates expertise & \clExerL & \clExerX & \clExerR & \textbf{\clExerQ} \\
Announces own achievements & \textbf{\clAchL} & \clAchX & \clAchR & \clAchQ \\
Names own employer & \textbf{\clIdentL} & \clIdentX & \clIdentR & \clIdentQ \\
Calls readers to act & \textbf{\clCtaL} & \clCtaX & \clCtaR & \clCtaQ \\
Discloses failure or struggle & \clNegDisL & \clNegDisX & \textbf{\clNegDisR} & \clNegDisQ \\
Expresses enthusiasm & \textbf{\clEnthL} & \clEnthX & \clEnthR & \clEnthQ \\
Writes casually & \clCasualL & \clCasualX & \textbf{\clCasualR} & \clCasualQ \\
\midrule
Posts & \clNL & \clNX & \clNR & \clNQ \\
\bottomrule
\end{tabular}
\caption{Physicians on \emph{AI in clinical care}: posts of the cell after row filters/5 author cap (\clNtotal{} posts).}
\label{tab:cell}
\end{table}

In this one cell the platform selects the subject, the profession and
the subject together set the lens, and the platform alone sets the
behavior. A simulator trained on the LinkedIn physicians knows the
concern, and on Reddit it would voice that concern in the wrong
register: endorsing where physicians question, announcing where they
ask. That is the failure a single-platform evaluation cannot see, and
the one \autoref{sec:transfer} is built to detect.

\paragraph{Is the divergence the platform's?}
\autoref{tab:robust} collects the three checks of \autoref{sec:divergence}: the behavioral distance between platforms, the same distance inside matched cells, and the agreement of shift profiles across subpopulations.
\begin{table}[t]
\centering\footnotesize
\setlength{\tabcolsep}{4pt}
\begin{tabular}{@{}lccc@{}}
\toprule
Pair & \shortstack{Between\\platforms} & \shortstack{Inside one\\cell ($k$)} & \shortstack{Shift\\agreement ($r$)} \\
\midrule
LinkedIn / Reddit & \tvMeanLR & \tvCellLR (\tvCellsLR) & \shiftCorrLR \\
LinkedIn / Quora & \tvMeanLQ & \tvCellLQ (\tvCellsLQ) & \shiftCorrLQ \\
LinkedIn / X & \tvMeanLX & \tvCellLX (\tvCellsLX) & \shiftCorrLX \\
Reddit / Quora & \tvMeanRQ & \tvCellRQ (\tvCellsRQ) & \shiftCorrRQ \\
Reddit / X & \tvMeanRX & \tvCellRX (\tvCellsRX) & \shiftCorrRX \\
Quora / X & \tvMeanQX & \tvCellQX (\tvCellsQX) & \shiftCorrQX \\
\bottomrule
\end{tabular}
\caption{Is the behavioral difference the platform\textquotesingle s? \emph{Between platforms}: mean total variation over the seventeen behavioral dimensions, equal weight per subpopulation. \emph{Inside one cell}: the same measure inside matched (subpopulation, topic) cells with at least ten labeled posts on both sides, over $k$ cells; a value as large as the first column means neither profession nor subject explains the gap. \emph{Shift agreement}: Pearson correlation between subpopulations of their twelve-behavior shift profiles; near 1 means every profession makes the same adjustment. The LinkedIn-to-Reddit shift has the same sign in all 29 subpopulations for \shiftSameSignLR{} of the twelve behaviors.}
\label{tab:robust}
\end{table}

\paragraph{Two populations up close.}
\autoref{tab:twopops} reads two further subpopulations, full-stack engineers and instructional designers, from their LinkedIn and Reddit trait profiles alone, in the same form as the physician case above.
\begin{table}[t]
\centering\scriptsize
\renewcommand{\arraystretch}{1.12}
\resizebox{\linewidth}{!}{%
\begin{tabular}{p{2.3cm}p{2.3cm}p{2.3cm}}
\toprule
Common to both & Only on LinkedIn & Only on Reddit \\
\midrule
\multicolumn{3}{l}{\textbf{Full-stack engineers}} \\
evidence before trusting claims; AI output requires human verification; staged iteration over big-bang delivery; maintainability and reliability over speed & shared ownership and psychological safety & solo delivery creates workload strain \\
\addlinespace[3pt]
\multicolumn{3}{l}{\textbf{Instructional designers}} \\
learning impact over completion activity; practical fit over feature breadth; staged experimentation before commitment; skeptical, human-verified technology adoption & L\&D as a strategic business partner & burnout and workload strain awareness \\
\addlinespace[3pt]
\bottomrule
\end{tabular}%
}
\caption{Two subpopulations on LinkedIn and Reddit: dispositions their trait profiles express on both platforms, and those expressed on only one. LinkedIn profiles are self-declared and Reddit profiles are activity-inferred, so a trait absent from one profile may be unobserved rather than absent in the population; the contrast is read together with the post-level behaviors of \autoref{sec:platforms}.}
\label{tab:twopops}
\end{table}

\paragraph{Subjects by platform.}
\autoref{tab:discourse} gives the share of each subpopulation's posts in each discourse category by platform, averaged over the 29 subpopulations.
\begin{table}[t]
\centering\footnotesize
\begin{tabular}{@{}lrrrr@{}}
\toprule
Discourse category & LI & X & RD & QU \\
\midrule
news and current events & \textbf{\bhCatNewsL} & \bhCatNewsX & \bhCatNewsR & \bhCatNewsQ \\
career and hiring & \textbf{\bhCatCareerL} & \bhCatCareerX & \bhCatCareerR & \bhCatCareerQ \\
advice and how-to & \bhCatAdviceL & \bhCatAdviceX & \bhCatAdviceR & \textbf{\bhCatAdviceQ} \\
craft and tools & \bhCatCraftL & \bhCatCraftX & \textbf{\bhCatCraftR} & \bhCatCraftQ \\
workplace experience & \bhCatWorkL & \bhCatWorkX & \textbf{\bhCatWorkR} & \bhCatWorkQ \\
industry commentary & \bhCatIndustryL & \textbf{\bhCatIndustryX} & \bhCatIndustryR & \bhCatIndustryQ \\
other & \bhCatOtherL & \bhCatOtherX & \textbf{\bhCatOtherR} & \bhCatOtherQ \\
\bottomrule
\end{tabular}
\caption{Share of a subpopulation\textquotesingle s posts in each discourse category by platform (\%), averaged over the 29 subpopulations (\bhN{} labeled posts); 95\% author-bootstrap intervals are within one point. Bold marks the row maximum.}
\label{tab:discourse}
\end{table}

\begin{table*}[t]
\centering\scriptsize
\renewcommand{\arraystretch}{1.15}
\resizebox{\linewidth}{!}{%
\begin{tabular}{p{1.5cm}p{3.4cm}p{3.4cm}p{3.4cm}p{3.4cm}}
\toprule
 & \textbf{LinkedIn} & \textbf{X} & \textbf{Reddit} & \textbf{Quora} \\
\midrule
\textbf{LinkedIn} & \cellcolor{gray!12}\emph{Signature:} praises or congratulates others (14\%); calls readers to act (47\%); expresses enthusiasm (77\%). \emph{Subjects:} news and current events (28\%), career and hiring (23\%). \emph{Lens:} career development opportunities, equity and inclusion, multidisciplinary collaboration. & \emph{Common:} tells a first-person story, speaks in absolutes. \emph{LinkedIn:} expresses enthusiasm (77 vs 32); names own employer (71 vs 29). \emph{X:} frames by what breaks (38 vs 10); writes casually (46 vs 19). TV 0.25. & \emph{Common:} cites own credentials, demonstrates expertise. \emph{LinkedIn:} expresses enthusiasm (77 vs 14); endorses the subject (87 vs 30). \emph{Reddit:} writes casually (70 vs 19); frames by what breaks (49 vs 10). TV 0.35. & \emph{Common:} tells a first-person story, speaks in absolutes. \emph{LinkedIn:} expresses enthusiasm (77 vs 14); names own employer (71 vs 19). \emph{Quora:} demonstrates expertise (80 vs 35); frames by what breaks (37 vs 10). TV 0.34. \\
\addlinespace[2pt]
\textbf{X} & \emph{Subjects, LinkedIn vs X:} news and current events (28\%), career and hiring (23\%) vs news and current events (25\%), industry commentary (19\%). \emph{Lens:} career development opportunities, equity and inclusion vs economic sustainability, production readiness. & \cellcolor{gray!12}\emph{Signature:} vents frustration (13\%); speaks in absolutes (42\%); writes casually (46\%). \emph{Subjects:} news and current events (25\%), industry commentary (19\%). \emph{Lens:} economic sustainability, production readiness, resource efficiency. & \emph{Common:} corrects someone, vents frustration. \emph{X:} speaks in absolutes (42 vs 17); endorses the subject (49 vs 30). \emph{Reddit:} discloses failure or struggle (40 vs 11); hedges (38 vs 9). TV 0.19. & \emph{Common:} frames by what breaks, tells a first-person story. \emph{X:} writes casually (46 vs 26); expresses enthusiasm (32 vs 14). \emph{Quora:} demonstrates expertise (80 vs 43); tells the reader what to do (54 vs 32). TV 0.16. \\
\addlinespace[2pt]
\textbf{Reddit} & \emph{Subjects, LinkedIn vs Reddit:} news and current events (28\%), career and hiring (23\%) vs advice and how-to (28\%), craft and tools (19\%). \emph{Lens:} career development opportunities, equity and inclusion vs workload sustainability, career flexibility. & \emph{Subjects, X vs Reddit:} news and current events (25\%), industry commentary (19\%) vs advice and how-to (28\%), craft and tools (19\%). \emph{Lens:} economic sustainability, production readiness vs workload sustainability, career flexibility. & \cellcolor{gray!12}\emph{Signature:} asks for help (23\%); discloses failure or struggle (40\%); talks with specific others (33\%). \emph{Subjects:} advice and how-to (28\%), craft and tools (19\%). \emph{Lens:} workload sustainability, career flexibility, work life balance. & \emph{Common:} expresses enthusiasm, shares a personal success. \emph{Reddit:} writes casually (70 vs 26); discloses failure or struggle (40 vs 15). \emph{Quora:} demonstrates expertise (80 vs 40); endorses the subject (51 vs 30). TV 0.21. \\
\addlinespace[2pt]
\textbf{Quora} & \emph{Subjects, LinkedIn vs Quora:} news and current events (28\%), career and hiring (23\%) vs advice and how-to (57\%), industry commentary (14\%). \emph{Lens:} career development opportunities, equity and inclusion vs economic impact, evidence quality. & \emph{Subjects, X vs Quora:} news and current events (25\%), industry commentary (19\%) vs advice and how-to (57\%), industry commentary (14\%). \emph{Lens:} economic sustainability, production readiness vs economic impact, evidence quality. & \emph{Subjects, Reddit vs Quora:} advice and how-to (28\%), craft and tools (19\%) vs advice and how-to (57\%), industry commentary (14\%). \emph{Lens:} workload sustainability, career flexibility vs economic impact, evidence quality. & \cellcolor{gray!12}\emph{Signature:} argues against the mainstream (11\%); demonstrates expertise (80\%); corrects someone (33\%). \emph{Subjects:} advice and how-to (57\%), industry commentary (14\%). \emph{Lens:} economic impact, evidence quality, practical feasibility. \\
\bottomrule
\end{tabular}%
}
\caption{Platform by platform. Diagonal: each platform's signature, the three behaviors it over-represents most relative to the four-platform mean (share of a subpopulation's posts, equal weight per subpopulation), its two largest discourse categories, and its top aspects by exposure lift. Above the diagonal: behaviors common to the pair (smallest gap among those above 10\% on both) and the behaviors that diverge toward each platform (shares in \%), with the mean total variation distance over the seventeen behavioral dimensions. Below the diagonal: the discourse categories each platform draws from the same subpopulations (share of posts, equal weight per subpopulation) and the lens it brings by aspect exposure lift.}
\label{tab:platforms}
\end{table*}

\begin{table*}[t]
\centering\scriptsize
\renewcommand{\arraystretch}{1.12}
\resizebox{\linewidth}{!}{%
\begin{tabular}{p{1.6cm}p{2.6cm}p{2.9cm}p{2.9cm}p{2.9cm}p{2.9cm}}
\toprule
Subpopulation & Common on all four & \textbf{LinkedIn} & \textbf{X} & \textbf{Reddit} & \textbf{Quora} \\
\midrule
\textbf{Physicians}\newline\emph{Healthcare} & patient outcomes drive professional choices; evidence anchors important decisions; administrative burden causes frustration & \emph{Subjects:} mayo clinic professional milestones, oncology conference participation. \emph{Lens:} career development opportunities, equity and inclusion. \emph{Does more:} expresses enthusiasm (78 vs 31); names own employer (79 vs 33). \emph{Only here:} broad multidisciplinary technical fluency. & \emph{Subjects:} ai impact debate, fda approval decisions. \emph{Lens:} equitable access, workflow integration. \emph{Does more:} speaks in absolutes (48 vs 34); frames by what breaks (50 vs 38). \emph{Only here:} regulatory pathways shape technology judgments. & \emph{Subjects:} usmle exam preparation experiences, pediatrics specialty and fellowship decisions. \emph{Lens:} workload sustainability, return on investment. \emph{Does more:} writes casually (74 vs 37); discloses failure or struggle (32 vs 14). \emph{Only here:} dark humor helps process strain. & \emph{Subjects:} pursuing medical school decision, us healthcare insurance costs. \emph{Lens:} quality of evidence, emotional impact. \emph{Does more:} demonstrates expertise (73 vs 44); corrects someone (40 vs 26). \emph{Only here:} detailed explanations are preferred. \\
\addlinespace[2pt]
\textbf{Lawyers}\newline\emph{Professional services} & translating complexity into practical guidance; evidence-grounded credibility over generic claims; complexity and precision over simple answers & \emph{Subjects:} law firm finance practice news, professional awards and recognition. \emph{Lens:} confidentiality protection, regulatory compliance. \emph{Does more:} names own employer (82 vs 37); expresses enthusiasm (72 vs 30). \emph{Only here:} collaborative institution-building leadership. & \emph{Subjects:} supreme court and judiciary, legal industry ai adoption. \emph{Lens:} audit trail completeness, legal compliance. \emph{Does more:} speaks in absolutes (41 vs 31); corrects someone (31 vs 25). \emph{Only here:} human oversight for consequential automation. & \emph{Subjects:} law school admissions advice, bar exam results experiences. \emph{Lens:} work life balance, workload sustainability. \emph{Does more:} writes casually (67 vs 34); discloses failure or struggle (46 vs 18). \emph{Only here:} burnout-driven quality-of-life reassessment. & \emph{Subjects:} law school admissions advice, lawyer client relationship dynamics. \emph{Lens:} evidentiary support, rule of law. \emph{Does more:} demonstrates expertise (75 vs 40); corrects someone (44 vs 25). \emph{Only here:} premise correction before substantive advice. \\
\addlinespace[2pt]
\textbf{CTOs}\newline\emph{Technology} & evidence before broad adoption; business outcomes over activity metrics; explicit tradeoffs and total costs & \emph{Subjects:} ai events and conferences, job seeking and hiring announcements. \emph{Lens:} cross functional collaboration, practical applicability. \emph{Does more:} expresses enthusiasm (80 vs 34); names own employer (75 vs 40). \emph{Only here:} cross-functional ownership through production. & \emph{Subjects:} general ai commentary, agentic ai engineering. \emph{Lens:} production readiness, resource efficiency. \emph{Does more:} speaks in absolutes (43 vs 37); writes casually (38 vs 33). \emph{Only here:} bounded autonomy with permission controls. & \emph{Subjects:} general ai commentary, leadership behaviors and team trust. \emph{Lens:} performance efficiency, value for money. \emph{Does more:} discloses failure or struggle (39 vs 15); frames by what breaks (56 vs 35). \emph{Only here:} invisible overwork as a leadership concern. & \emph{Subjects:} startup founder lessons, programming language comparison. \emph{Lens:} operational effectiveness, return on investment. \emph{Does more:} demonstrates expertise (86 vs 63); corrects someone (38 vs 23). \emph{Only here:} context-dependent recommendations by stage. \\
\addlinespace[2pt]
\textbf{Financial advisors}\newline\emph{Finance} & conditional personalized recommendations; educational explanations of complexity; ongoing plan review and adaptation & \emph{Subjects:} workplace milestones and team gratitude, financial advisor promotional posts. \emph{Lens:} portfolio diversification, investment suitability. \emph{Does more:} calls readers to act (49 vs 20); endorses the subject (79 vs 52). \emph{Only here:} community service beyond client work. & \emph{Subjects:} crypto market news recaps, long-term investing principles. \emph{Lens:} valuation attractiveness, investor suitability. \emph{Does more:} speaks in absolutes (40 vs 30); frames by what breaks (41 vs 34). \emph{Only here:} tax-deadline urgency. & \emph{Subjects:} starting or joining an RIA, financial advisor fees and selection. \emph{Lens:} cost effectiveness, value for money. \emph{Does more:} writes casually (69 vs 35); talks with specific others (39 vs 18). \emph{Only here:} operational autonomy and workflow control. & \emph{Subjects:} trader psychology and discipline, mba and commerce career paths. \emph{Lens:} economic impact, factual accuracy. \emph{Does more:} demonstrates expertise (74 vs 54); corrects someone (36 vs 21). \emph{Only here:} downside-first risk caution. \\
\addlinespace[2pt]
\textbf{Instructional designers}\newline\emph{Education} & learning impact over completion activity; practical fit over feature breadth; staged experimentation before commitment & \emph{Subjects:} learning and development events, leadership qualities and traits. \emph{Lens:} networking opportunities, psychological safety. \emph{Does more:} expresses enthusiasm (77 vs 39); names own employer (64 vs 37). \emph{Only here:} L\&D as a strategic business partner. & \emph{Subjects:} corporate learning and development, conference event announcements. \emph{Lens:} accessibility and inclusion, practical applicability. \emph{Does more:} calls readers to act (29 vs 21); expresses enthusiasm (43 vs 39). \emph{Only here:} research-grounded claims evaluation. & \emph{Subjects:} corporate learning and development, learning management system selection. \emph{Lens:} ease of use, inclusive accessibility. \emph{Does more:} writes casually (68 vs 37); talks with specific others (41 vs 15). \emph{Only here:} burnout and workload strain awareness. & \emph{Subjects:} customer acquisition marketing strategies, starting a freelance career. \emph{Lens:} transferable skills development, evidence quality. \emph{Does more:} demonstrates expertise (82 vs 48); tells the reader what to do (63 vs 45). \emph{Only here:} framework-anchored instructional evaluation. \\
\addlinespace[2pt]
\textbf{Startup founders}\newline\emph{Business} & trusted relationships drive execution; community serves as operating infrastructure; skepticism toward weak or polished signals & \emph{Subjects:} startup accelerator cohorts, healthcare AI innovation ecosystem. \emph{Lens:} relationship building, financial sustainability. \emph{Does more:} expresses enthusiasm (73 vs 38); praises or congratulates others (28 vs 9). \emph{Only here:} inclusive access as a moral priority. & \emph{Subjects:} building in public follower growth, ai business adoption commentary. \emph{Lens:} conversion effectiveness, audience relevance. \emph{Does more:} speaks in absolutes (47 vs 37); writes casually (54 vs 46). \emph{Only here:} AI-assisted workflows are worth adopting. & \emph{Subjects:} indie mobile app launches, saas founder growth advice. \emph{Lens:} ease of use, time to value. \emph{Does more:} writes casually (66 vs 46); discloses failure or struggle (30 vs 15). \emph{Only here:} tactical specificity over broad strategy. & \emph{Subjects:} venture capital fundraising, entrepreneurship mindset and traits. \emph{Lens:} evidence quality, return on investment. \emph{Does more:} demonstrates expertise (81 vs 55); tells the reader what to do (56 vs 44). \emph{Only here:} co-founder structure protects trust. \\
\addlinespace[2pt]
\textbf{Marketing managers}\newline\emph{Marketing} & business outcomes over surface metrics; measurement integrity before decisions; proof before scaling investment & \emph{Subjects:} agentforce events and adoption, work anniversary and promotion announcements. \emph{Lens:} time to value, workflow integration. \emph{Does more:} expresses enthusiasm (90 vs 41); names own employer (84 vs 42). \emph{Only here:} community and ecosystem activation. & \emph{Subjects:} general ai discourse, paid social ad performance. \emph{Lens:} incentive alignment, ease of use. \emph{Does more:} speaks in absolutes (53 vs 41); writes casually (46 vs 38). \emph{Only here:} profit contribution over reported ROAS. & \emph{Subjects:} paid social ad performance, email marketing strategy. \emph{Lens:} attribution accuracy, value for money. \emph{Does more:} writes casually (68 vs 38); talks with specific others (35 vs 13). \emph{Only here:} open failure analysis after campaigns. & \emph{Subjects:} startup venture capital fundraising, startup success and failure factors. \emph{Lens:} adaptability to change, strategic alignment. \emph{Does more:} demonstrates expertise (86 vs 59); tells the reader what to do (66 vs 51). \emph{Only here:} repeatable workflows over ad hoc execution. \\
\addlinespace[2pt]
\bottomrule
\end{tabular}%
}
\caption{Each row follows one subpopulation across the four platforms: the dispositions its trait profiles express on all four platforms, and on each platform the professional subjects it over-indexes on, the aspects it brings by exposure lift, the behaviors it shows most above its own four-platform mean (share of its posts, platform vs own mean, \%), and the trait its profile expresses only there. Seven subpopulations, one per domain. Trait profiles are self-declared on LinkedIn (five sections) and activity-inferred on the other three (seven sections); alignment across that boundary is semantic (\autoref{app:traits}).}
\label{tab:subpops}
\end{table*}

\begin{table}[t]
\centering\footnotesize
\begin{tabular}{@{}lrrrr@{}}
\toprule
 & \multicolumn{2}{c}{LinkedIn} & \multicolumn{2}{c}{Reddit} \\
Behavior (\% of posts) & all & opinion & all & opinion \\
\midrule
announces own achievement & \bhAchL & \boAchL & \bhAchR & \boAchR \\
discloses failure or struggle & \bhNegDisL & \boNegDisL & \bhNegDisR & \boNegDisR \\
hedges & \bhHedgeL & \boHedgeL & \bhHedgeR & \boHedgeR \\
expresses enthusiasm & \bhEnthL & \boEnthL & \bhEnthR & \boEnthR \\
endorses the subject & \bhEndorseL & \boEndorseL & \bhEndorseR & \boEndorseR \\
\bottomrule
\end{tabular}
\caption{The contrasts restricted to opinion posts (\nOpinionPosts{} posts across the four platforms, where every platform has a substantial share), beside the all-post shares of \autoref{fig:behavior_all}.}
\label{tab:opinion}
\end{table}

\begin{figure}[t]
\centering
\includegraphics[width=\columnwidth]{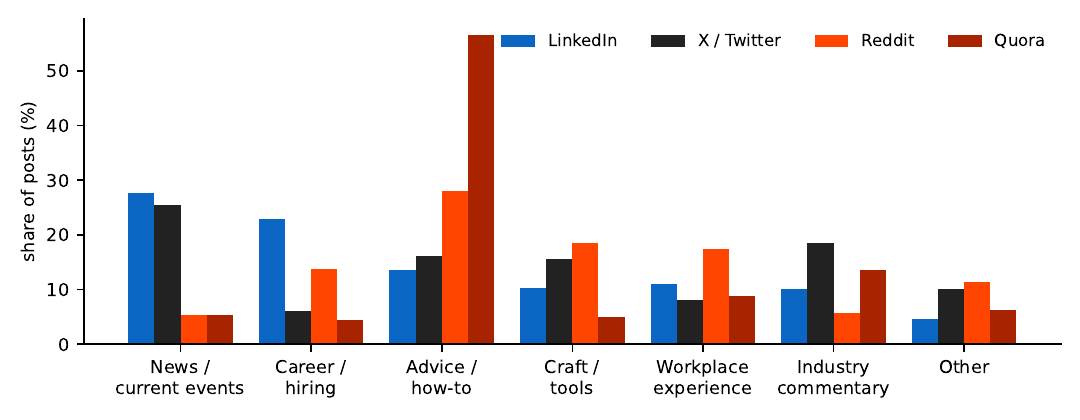}
\caption{Share of a subpopulation's posts by discourse category on each platform, averaged over the 29 subpopulations (\bhN{} posts; 95\% author-bootstrap intervals are narrower than the bars). The values are those of \autoref{tab:discourse}.}
\label{fig:discourse}
\end{figure}

\subsection{Behavioral Codebook}
\label{app:codebook}
Posts were labeled against a written codebook of seventeen dimensions (discourse category; impression-management move; expertise stated or demonstrated; identity disclosure; disclosure valence and domain; admission of failure; criticism of one's own institution; framing; problem versus outcome framing; epistemic stance; pushback; address; call to action; register; profanity; formality), each with a decision rule and examples, by \texttt{gpt-5.6-luna} with no reasoning, a strict JSON schema and the platform withheld, on \bhN{} posts (500 per subpopulation and platform, drawn author round-robin). A 200-post audit before the full run tightened four rules (questions are not calls to action; profanity counts only the author's own swearing or name-calling; stated expertise requires an explicit credential; supplication requires an explicit expression of need). The codebook, schema and labeling scripts are released with the dataset.

\subsection{Label Agreement and Human Validation}
\label{app:validation}
On the post-type labels of the same sample, two configurations of \texttt{gpt-5.6-luna} (codebook label order and per-item permuted order) agree at $\kappa=\pv{0.91}$, and each agrees with \texttt{claude-sonnet-4-6} at $\kappa=\pv{0.78}$ and \pv{0.79}; all three agree on \pv{79.4}\% of posts.

\subsection{Trait Profiles and Their Alignment}
\label{app:traits}
\begin{table}[t]
\centering\footnotesize
\setlength{\tabcolsep}{5pt}
\begin{tabular}{@{}lcc@{}}
\toprule
Platform pair & \shortstack{Population\\recovered} & \shortstack{Trait units\\carried over} \\
\midrule
LinkedIn/X & \trPopAccLX\% & 28\% \\
LinkedIn/Reddit & \trPopAccLR\% & 28\% \\
LinkedIn/Quora & \trPopAccLQ\% & 29\% \\
X/Reddit & \trPopAccXR\% & 33\% \\
X/Quora & \trPopAccXQ\% & 37\% \\
Reddit/Quora & \trPopAccRQ\% & 32\% \\
\midrule
All pairs & \trPopAcc\% & \trCarried\% \\
Chance or floor & \trPopChance\% & 5\% \\
\midrule
\multicolumn{3}{@{}l}{Platform recovered, other professions: \trPlatAcc\% (chance 25\%)} \\
\bottomrule
\end{tabular}
\caption{Traits across platforms, from the \trNprofiles{} released profiles (one per subpopulation and platform; LinkedIn profiles self-declared in five sections, the others activity-inferred in seven). \emph{Population recovered}: a subpopulation\textquotesingle s profile on one platform is matched to the 29 profiles on the other by embedded trait similarity; share of subpopulations whose own profile ranks first (shuffled-label control \trPopShuffled\%). \emph{Trait units carried over}: share of a profile\textquotesingle s trait units whose best match in the same subpopulation\textquotesingle s profile on the other platform exceeds the 95th percentile of its matches to other subpopulations there. \emph{Platform recovered}: the nearest profile from any other subpopulation is on the same platform (\trPlatAccInferred\% among the three activity-inferred platforms).}
\label{tab:traits}
\end{table}

Each platform-specific sample has a trait profile (\autoref{sec:dataset}). LinkedIn profiles are derived from self-described profile data in five sections (skills and expertise, working style, motivations and values, pain points and needs, organizational leadership); Reddit, Quora and X profiles are inferred from posting activity in seven (situational triggers, decision drivers, risk and trust, information-seeking style, emotional state, platform and guidance preference, commitment and switching). Because the sections differ, the four profiles of a subpopulation are aligned by meaning: a single model call sees all four profiles' section titles, keyword tags and behavioral descriptions and returns themes, the platforms whose profile expresses each theme, and the verbatim tags that are the evidence; a platform counts for a theme only with cited evidence. A theme on all four platforms is a common disposition; a theme on one is that platform's divergent trait. Over the 29 subpopulations, 4 to 9 themes per subpopulation (mean 6.6) are common to all four platforms; the alignment also names, for each platform, one theme expressed only there, which is an example rather than a count because the prompt asked for one per platform. The alignment file is released with the dataset. The constancy measurement of \autoref{tab:traits} is independent of the alignment: it embeds every tag with its description (sentence encoder; replicated with a second encoder, which gives \pv{60}\% population recovery and \pv{38}\% carried share) and compares profiles by best-match similarity in both directions; the LinkedIn sections map onto the inferred sections by meaning (Motivations and Values mostly to Decision Drivers and Emotional State; Pain Points to Situational Triggers; Skills and Expertise to Information-Seeking; Working Style to Commitment and Switching; Organizational Leadership to Emotional State and Platform Control), which is why alignment is by meaning rather than by section.

\subsection{Aspect Vocabulary}
\label{app:aspects}
Aspects are induced per unit (domain, audience, topic, audience-by-topic) by an LLM that sees up to 300 of the unit's posts with platform identifiers withheld and returns evaluative dimensions as full sentences, then atomic labels; 12,532 audience-by-topic cells with at least ten posts have vocabularies, and 99.7\% of their aspects do not appear in the parent audience vocabulary (\autoref{sec:layers}). Vocabularies at all four levels (7 domain, 29 subpopulation, 4,536 topic, 12,532 cell) are induced with gpt-5.6-terra.

\section{Robustness and Supplementary Results for \autoref{sec:measurement}}
\label{app:robust}

\paragraph{Classifier re-run.}
We re-derived the platform-recoverability result from the raw data with a new seed, a different author-split hash and a fresh sample of cells, and evaluated with 5-fold author-grouped cross-validation. Accuracy on cleaned text differs from \autoref{tab:c2st} by at most \auditAccDiffMax{} for every pair, and the cross-validation estimate by at most \auditCvDiffMax{}. No author appears in both splits and no author identifier appears on more than one platform. The shuffled-label null, averaged over \auditNShuffles{} shuffles, lies between \auditNullLo{} and \auditNullHi{}. Exact duplicate texts are at most \auditDupMax\% of any test set, and removing them changes accuracy by at most \auditNoDupDiff{}.

\paragraph{Divergence floor.}
An earlier version of the divergence analysis computed the floor from random halves of posts, which can place one author on both sides. An independent recomputation showed that this lowered the floor and inflated the excess, so all results here use author-disjoint halves. The ordering of pairs did not change.

\paragraph{Row filters.}
The stylometric analysis excludes retweets (\nRt), templated posts (\nTemplate) and posts whose majority-vote language label is non-English (\nNonEn). The classifier and divergence analyses also exclude the \nUnd{} posts with no majority label. Because the excluded share differs by platform (most for X), the results describe filtered text, not every post on a platform.

\begin{table}[ht]
\centering\footnotesize
\begin{tabular}{rrrrrr}
\toprule
$m$ & $\geq2$ & $\geq3$ & 4 & Posts ($\geq2$) & Posts (4) \\
\midrule
10 & \covTwoTen & \covThreeTen & \covFourTen & \covPostsTwoTen M & \covPostsFourTen M \\
\mMin & \covTwoTwentyFive & \covThreeTwentyFive & \covFourTwentyFive & \covPostsTwoTwentyFive M & \covPostsFourTwentyFive M \\
50 & \covTwoFifty & \covThreeFifty & \covFourFifty & \covPostsTwoFifty M & \covPostsFourFifty M \\
100 & \covTwoHundred & \covThreeHundred & \covFourHundred & \covPostsTwoHundred M & \covPostsFourHundred M \\
\bottomrule
\end{tabular}
\caption{Cells with at least $m$ posts on the indicated number of platforms, and the posts they contain.}
\label{tab:coveragem}
\end{table}

\section{Use of AI Assistance}
\label{app:ai}

The authors used AI assistants for language polishing, paper editing assistance, and brainstorming presentation of results, particularly in the production of the appendix and review code release, which provides detailed information for detail-oriented reviewers. AI assistants were also used to develop code under the direction of the authors. All scientific claims, experiments, analyses, and final manuscript content were verified and revised by the authors.

\section{Artifact Release, Licenses, and Intended Use}
\label{app:artifact-use}

\subsection{Release and Access}
\label{app:artifact-release}

\DATANAME{} is released and is available subject to data use agreement at
\url{\WEBPAGE}.

\paragraph{Open artifacts.} The code and all author-created and derived
artifacts are available without request at \url{\CODEURL}. These comprise the
canonical topic map, the subpopulation trait profiles and their alignment
tables, the aspect vocabularies at all four levels, the stylometric delta
tables, the behavioral codebook and its schema, and the post-type label
tables. None of these contain post text or platform identifiers. The
post-type label tables join on an internal sample identifier only, so they
support distributional analysis while remaining unlinkable to any individual
post.

\paragraph{Gated corpus.} The post corpus is released on request under a data
use agreement, through the form at \url{\DATAURL}. This covers the artifacts
that carry post text or the identifiers that resolve to it: the full post
table, the per-post aspect attributions, and the key mapping sample
identifiers to post identifiers. The gating reflects the conditions under
which the material was retrieved. LinkedIn, Reddit, Quora, and X each
restrict redistribution of user-authored content, and none of the four
currently offers a rehydration path that would allow identifiers alone to be
distributed for research use, so the agreement is the instrument through
which access is granted and bounded.

\paragraph{Restricted fields.} Fields that resolve directly to an individual,
including post URLs, raw profile identifiers, and unredacted job titles, are
removed from the released artifacts. Requests for them are considered
individually and are not granted by default.

\subsection{Licenses and Terms of Use}
\label{app:artifact-licenses}

The code and author-created artifacts described above are released under the
MIT License. That license covers our own work only. It grants no rights over
the platform-authored content from which the corpus is derived, which remains
subject to the terms described below, and it does not extend the permissions
associated with any third-party component. Third-party content, software, and
model weights remain subject to their respective licenses and applicable
access conditions.

The transfer experiments use Llama 3.1 8B Instruct, governed by the
\href{https://github.com/meta-llama/llama-models/blob/main/models/llama3_1/LICENSE}{Llama 3.1 Community License},
and EmbeddingGemma-300M, governed by the
\href{https://ai.google.dev/gemma/terms}{Gemma Terms of Use}.
Topic construction uses
\href{https://huggingface.co/sentence-transformers/all-MiniLM-L6-v2}{all-MiniLM-L6-v2}
(Apache 2.0) and
\href{https://github.com/MaartenGr/BERTopic/blob/master/LICENSE}{BERTopic}
(MIT). The stylometric pipeline uses
\href{https://huggingface.co/spacy/en_core_web_sm/blob/main/LICENSE}{spaCy's English model}
(MIT),
\href{https://github.com/davidjurgens/biberplus/blob/main/LICENSE}{BiberPlus resources}
(MIT), and
\href{https://fasttext.cc/docs/en/language-identification.html}{fastText language-identification models}
(CC BY-SA 3.0). O*NET occupational information is available under
\href{https://www.onetcenter.org/license_db.html}{CC BY 4.0}; our grouping
of occupations into domains is described in \autoref{app:subpop-list}.
Upstream attribution, notice, redistribution, and use requirements continue
to apply to the corresponding components.

Posts and profile information originate from LinkedIn, Reddit, Quora,
and X; retrieval and annotation also use third-party services
(\autoref{app:identification}). Use and distribution of this material
remain subject to the relevant platform, provider, and content-owner
terms.\footnote{See
\href{https://www.linkedin.com/legal/user-agreement}{LinkedIn},
\href{https://redditinc.com/policies/user-agreement}{Reddit},
\href{https://www.quora.com/about/tos}{Quora},
\href{https://x.com/en/tos}{X}, and
\href{https://parallel.ai/customer-terms}{Parallel.ai}.}
Hosted retrieval and annotation services are governed by the applicable
provider agreements, independently of the license on our own work.

\subsection{Intended Use and Source Conditions}
\label{app:artifact-intended-use}

\DATANAME{} is intended for research on aggregate professional discourse,
cross-platform variation, and population-level simulation. The code
supports corpus construction, analysis, and controlled evaluation of
transfer methods. Existing models are used for text generation, adaptation,
and linguistic analysis: the
\href{https://huggingface.co/meta-llama/Llama-3.1-8B-Instruct}{Llama model card}
describes research applications, while the
\href{https://ai.google.dev/gemma/docs/embeddinggemma/model_card}{EmbeddingGemma model card}
identifies semantic similarity and clustering among its intended uses.
Our experiments apply these capabilities to the research tasks described
in \autoref{sec:dataset} and \autoref{sec:transfer}.

The data and data-derived artifacts are intended for research use in
accordance with the original access conditions. Where those conditions
limit use to research, downstream derivatives must remain within that
scope. An open license on author-created components does not extend the
permissions associated with underlying third-party content.
\section{Potential Risks}
\label{app:risks}

The aggregation of public posts and inferred professional attributes may
increase privacy risks for the practitioners represented in \DATANAME{}.
Distinctive wording, employer references, or unusual experiences can make
source authors identifiable through search or linkage. Republishing such
material in a research corpus may expose disclosures to new audiences and
enable unwanted monitoring or reputational harm.

The dataset and its derived profiles may also be used to overgeneralize
about professions. Selective participation, differences in
self-presentation, and errors in inferred attributes can yield
representations that understate variation within a group. Treating these
representations or simulated responses as evidence about individual
competence, preferences, or conduct could reinforce stereotypes and
disadvantage practitioners in employment or organizational decisions.

Cross-platform generation presents additional misuse risks. Conditioning
on profession, topic, and platform could be repurposed to create misleading
professional personas or tailor deceptive messages to specific
communities. Coordinated use of these outputs could give audiences a false
impression of independent support or professional consensus. Generated
posts may also reproduce identifying source phrases or introduce false
claims, insults, or sensitive disclosures; stronger target-distribution
matching does not establish factual accuracy or safe generation.

\end{document}